\documentclass[aps,prl,twocolumn,superscriptaddress,amsmath,amssymb,nofootinbib]{revtex4-2}
\usepackage{etoolbox}
\makeatletter
\newcommand{\PrintAuthorNotes}[1]{\PrintAuthorNotesAux#1}
\def\PrintAuthorNotesAux\@join#1#2#3{%
  \@if@empty{#2}{}{\PrintAuthorNotes{#2}\comma@space}%
  \frontmatter@footnote{#3}%
}
\patchcmd{\doauthor}{\frontmatter@footnote}{\PrintAuthorNotes}{}{%
  \PackageError{authornotes}{Could not patch REVTeX author notes}{}%
}
\makeatother

\usepackage{amsthm}
\usepackage{xcolor}
\usepackage[colorlinks=true,allcolors=blue]{hyperref}

\newtheorem{theorem}{Theorem}
\newtheorem{corollary}[theorem]{Corollary}

\newcommand{\A}{\mathcal A}
\newcommand{\B}{\mathcal B}
\newcommand{\N}{\mathcal N}
\newcommand{\Petz}{\mathcal P}
\newcommand{\dnorm}[1]{\big\|#1\big\|_\diamond}

\theoremstyle{plain}
\newtheorem{proposition}{Proposition}
\newtheorem{lemma}{Lemma}
\theoremstyle{remark}
\newtheorem{remark}{Remark}
\providecommand{\R}{\mathcal R}
\providecommand{\T}{\mathcal T}
\providecommand{\Tr}{\operatorname{Tr}}
\providecommand{\tr}{\operatorname{tr}}

\begin{document}

\title{The price of reversing unknown quantum noise}
\author{Chenxu Li}
\thanks{These authors contribute equally to this work.}
\email{lichenxu23@mails.tsinghua.edu.cn}
\affiliation{Center for Quantum Information, Institute for Interdisciplinary Information Sciences (IIIS), Tsinghua University, Beijing 100084, China}
\author{Caisheng Cheng}
\thanks{These authors contribute equally to this work.}
\affiliation{Hefei National Laboratory for Physical Sciences at Microscale and Department of Modern Physics, University of Science and Technology of China, Hefei, Anhui, China}
\affiliation{Shanghai Branch, CAS Centre for Excellence and Synergetic Innovation Centre in Quantum Information and Quantum Physics, University of Science and Technology of China, Shanghai 201315, China}
\affiliation{Shanghai Research Center for Quantum Sciences, Shanghai 201315, China}
\date{\today}

\begin{abstract}
An unknown unitary can be inverted exactly with finitely many black-box queries.
For noisy channels the canonical reversal is the Petz recovery map, the quantum analogue of Bayes' rule, and one may expect that it, too, can be implemented exactly from finitely many queries to the unknown channel.
We show that this fails already for unital noise, even with the aid from indefinite causal order.
At the uniform prior, the worst-case cost for unital channels in dimension $d$ of Kraus rank at most $r$ is $\Theta(d^2r/\varepsilon)$ ordinary queries for half-diamond error $0<\varepsilon\le1/4$ and $2\le r\le d^2$. Raising the rank cap from one to two thus changes an exact task of cost $\Theta(d^2)$ into one whose cost diverges with the precision.
The transpose-channel decoder of quantum error correction inherits the exact impossibility and the ordinary-query lower bounds.
Access to the environment output of a forward dilation suffices for the quantum switch but does not suffice for universal exact Petz recovery with finitely many calls. For unital channels at the uniform prior, a unitary extension suffices.
\end{abstract}

\maketitle

Reversing a physical process is one of the basic tasks of quantum information.
A nonunitary channel on a fixed finite-dimensional system has no physical inverse on the full state space. Its canonical reversal is the Petz recovery map~\cite{Petz1986}, the quantum counterpart of Bayes' rule~\cite{LeiferSpekkens2013,BuscemiScarani2021}. Among retrodiction rules defined consistently for all channels and priors on the relevant supports and returning the posterior to the prior, it is the only one that is involutive and compatible with sequential and parallel composition and with unitary inversion~\cite{SuraceLiBuscemi2026}.
As the transpose channel, it is a near-optimal decoder for quantum error correction in entanglement fidelity~\cite{BarnumKnill2002,BarnumKnill2002Erratum}. See also Ref.~\cite{NgMandayam2010} for worst-case fidelity.
Uniqueness fixes which map to implement, but says nothing about how to implement it when the channel itself is unknown.

For unitary processes, reversal is well understood even when the process is unknown.
Given only black-box access to an unknown unitary, a quantum circuit can implement its inverse exactly and deterministically with finitely many queries~\cite{ChenMo2024}, and $\Theta(d^2)$ queries are necessary and sufficient in dimension $d$~\cite{OdakeYoshidaMurao2025,ChenYuZhang2025}.
Such results belong to a broader program of transforming unknown operations with quantum combs and other higher-order maps~\cite{CDP2009}.

It is natural to extend this success from unitaries to noise, and several routes to Petz recovery of an unknown channel exist.
The algorithm of Gily\'en \textit{et al.} approximates it with quantum singular value transformation given suitable access to the prior, a unitary dilation of the channel and its inverse~\cite{Gilyen2022}.
With a known prior, fixed dimension and a fixed positive lower bound on the nonzero posterior eigenvalues, $\tilde O(1/\varepsilon)$ ordinary queries suffice for error $\varepsilon$~\cite{Utsumi2025}. Ordinary queries also suffice for estimating expectation values of the recovered state~\cite{Zhu2026}.
It is tempting to expect that, as for unitaries, ordinary queries suffice for an exact implementation, or at least for one whose cost does not grow with the precision.

Each of these routes, however, either assumes access beyond ordinary queries or pays a price whose necessity is unknown.
For general channels, ordinary queries cannot simulate two successive uses of the same forward Stinespring dilation exactly. Even allowing a common random dilation, simulation at fixed high accuracy costs $\Theta(d^2)$ queries~\cite{Cheng2026}.
Over all channels, the adjoint, a key ingredient of Petz recovery, cannot be implemented even probabilistically~\cite{Zhu2026}. The proof uses state-preparation channels to reduce the task to transposing an unknown state and leaves the unital case open.
The key question is therefore whether Petz recovery can be implemented from ordinary queries in the most favorable case, unital noise, and if not, what it costs.

In this Letter, we show that the answer is negative even in this case, and we determine the price.
Petz recovery of unknown unital noise cannot be implemented exactly with finitely many queries, even with indefinite causal order.
At the uniform prior, the worst-case cost is $\Theta(d^2r/\varepsilon)$ ordinary queries for half-diamond error $0<\varepsilon\le1/4$ and Kraus rank at most $r$, where $2\le r\le d^2$. 
Raising the rank cap from one to two thus turns a finite, exact task into one whose cost diverges with the precision.
We trace the divergence to a mismatch between the squared weight of the unknown part of a query and the coherence amplitude that recovery must restore, a mismatch that classical Bayesian inversion does not have.
For error correction, the transpose-channel decoder of unknown unital noise inherits both the exact impossibility and the ordinary-query lower bounds, with $d=2^k$ for $k$ logical qubits.
Finally, we compare our no-go with that for the quantum switch. Keeping the environment output of a forward dilation suffices for the switch but leaves the exact obstruction for Petz recovery intact. For unital channels at the uniform prior, a unitary extension suffices.

\textit{Setting and results.}---%
Let $\A(X)=\sum_jK_jXK_j^\dagger$ be a quantum channel on $\mathbb C^d$ and $\sigma$ a full-rank prior. The Petz recovery map
\begin{equation}
  \Petz^{\sigma,\A}(Y)=\sigma^{1/2}\,\A^\dagger\!\big(\tau^{-1/2}Y\tau^{-1/2}\big)\,\sigma^{1/2},
  \qquad \tau=\A(\sigma),
  \label{eq:petz}
\end{equation}
where $\A^\dagger(Y)=\sum_jK_j^\dagger YK_j$, is the quantum Bayesian inverse of $\A$ with respect to $\sigma$~\cite{Petz1986,LeiferSpekkens2013,BuscemiScarani2021,SuraceLiBuscemi2026}.
It is a channel when the posterior $\tau$ has full rank; otherwise the inverse is taken on the support of $\tau$, and the map is defined on that support.
For a unitary channel it is the inverse, whatever the prior.

We ask how well Petz recovery can be implemented when $\A$ is unknown and available only as a black box.
A protocol receives one input state, possibly entangled with an inaccessible reference, and may query $\A$ a total of $q$ times.
Between queries it may apply any known operations, keep quantum memory, measure and adapt; such protocols are quantum combs~\cite{CDP2009}.
It has no description of $\A$ and no other oracle: no inverse, no controlled version, no Stinespring dilation and no access to the environment.
It must output a channel $\B_\A$ deterministically.
The protocol is fixed before $\A$ is supplied, and must work for every channel in the class considered; its error is
\begin{equation}
  \varepsilon=\sup_{\A}\ \tfrac12\dnorm{\B_\A-\Petz^{\sigma,\A}} .
  \label{eq:error}
\end{equation}
If $\tau$ is singular, both maps in Eq.~\eqref{eq:error} are first restricted to inputs on its support. For a single known channel the question is empty: Petz recovery is then itself a known channel on this support and needs no queries at all.

We take the uniform prior $\sigma=I/d$, the standard choice in error correction, where the Petz map is the transpose channel~\cite{BarnumKnill2002,BarnumKnill2002Erratum}.
Even then, for $d\ge2$ no finite number of queries suffices for error at most $1/4$ over all channels: the posterior can be arbitrarily close to singular, and Petz recovery must invert it~\cite[Sec.~S8]{SM}, much as classical Bayesian inversion needs many samples to observe a rare output.
For unital channels, $\A(I)=I$, the posterior is flat, $\tau=I/d$, the Petz map is the adjoint, and the state-preparation argument of Ref.~\cite{Zhu2026} does not apply.
We therefore restrict to unital channels, and write $Q(d,r,\varepsilon)$ for the least number of ordinary queries that achieves error at most $\varepsilon$ over all unital channels on $\mathbb C^d$ of Kraus rank at most $r$.

\begin{theorem}\label{thm:law}
For $2\le r\le d^2$ and $0<\varepsilon\le 1/4$,
\begin{equation}
  \frac{d^2}{576\,\varepsilon}\ \le\ Q(d,r,\varepsilon)\ \le\ \left\lceil\frac{2d^2(r+1)}{\varepsilon}\right\rceil ,
  \label{eq:sandwich}
\end{equation}
and $Q(d,r,\varepsilon)=\Theta(d^2r/\varepsilon)$ with absolute constants.
\end{theorem}

For unitary channels, Petz recovery is unitary inversion, which can be performed exactly at a cost of $\Theta(d^2)$ ordinary queries~\cite{ChenMo2024,OdakeYoshidaMurao2025,ChenYuZhang2025}.
Theorem~\ref{thm:law} shows that noise changes this qualitatively: raising the rank cap from one to two makes the worst-case cost diverge as $1/\varepsilon$.
A parallel protocol achieves the upper bound in Eq.~\eqref{eq:sandwich}, improving the $\tilde O(d^3r/\varepsilon)$ upper bound of Ref.~\cite{Utsumi2025} in this setting by a factor of $d$ up to logarithmic factors. The explicit lower bound in Eq.~\eqref{eq:sandwich} already holds for Kraus rank exactly two.
The constants in the $\Theta$ statement are shown to exist but are not computed~\cite[Sec.~S4]{SM}.

\begin{theorem}\label{thm:exact}
For every $d\ge2$ and every full-rank prior, no protocol implements Petz recovery exactly on all unital channels, even if it may use indefinite causal order. With $q$ queries its error is at least $1/[4\mathrm e(q+1)]$.
\end{theorem}
Here we allow any multilinear supermap with a positive semidefinite process matrix that returns a channel for every independently chosen tuple of channels in its slots~\cite[Sec.~S1]{SM}. The proof is in Ref.~\cite[Sec.~S5]{SM}.

\textit{Origin of the $1/\varepsilon$.}---%
Why does allowing Kraus rank two change the precision dependence so drastically?
The lower bound in Eq.~\eqref{eq:sandwich} comes from a family of unital channels of Kraus rank two.
For $d\ge3$, split $\mathbb C^d$ into two $m$-dimensional subspaces $L$ and $H$, with $m=\lfloor(d-1)/2\rfloor$, and a remainder that contains a flag vector $f$.
On inputs supported in $L\oplus H$, the channel swaps $L$ and $H$ with probability $1-p$, where $p=9\varepsilon^2$.
With probability $p$ on those inputs, it applies an unknown unitary $U$ on $L$ and the identity on $H$. The same Kraus operator transmits the flag with unit amplitude.
At the uniform prior, Petz recovery uses the adjoints of both Kraus operators.
In particular, it turns a coherence between $U|v\rangle$ and the flag, for any unit vector $v\in L$, into a coherence of amplitude $\sqrt p=3\varepsilon$ between $|v\rangle$ and the flag.
This exceeds the $2\varepsilon$ that a protocol with error $\varepsilon$ may lose, so the protocol must reproduce a nonzero part of the coherence.

The cost comes from a mismatch between probability and amplitude.
For a query with reduced input state $\rho$, the squared weight of the $U$-dependent component is $p\,\mathrm{Tr}(P_L\rho)\le p$, where $P_L$ projects onto $L$. The required coherence has amplitude $\sqrt p=3\varepsilon$.
Using the flag coherence alone, the argument below gives only a bound $\Omega(m^2)$, independent of $\varepsilon$.
A single protocol, however, must also reproduce the ideal success probability $1-p$ of the projection onto the swapped maximally entangled state to within $\varepsilon$.
Consider two fixed inputs, a maximally entangled state of $L$ and a reference, and the flag $f$. For at least one of them, the sum of these squared weights over all queries, averaged over Haar-random $U$, must exceed $m^2\varepsilon/4$. This takes $q>m^2/(36\,\varepsilon)$ queries.
The proof follows the protocol query by query: its dependence on $U$ is polynomial, and a positivity condition on this dependence survives every query, adaptive or not.

Classical Bayesian inversion has no such mismatch: it needs only probabilities, and for a flat posterior it needs at most $O(d\log(1/\varepsilon))$ samples~\cite[Sec.~S9]{SM}.

\textit{Error correction.}---%
Petz recovery is the standard noise-adapted decoder.
For a code with encoding isometry $E$, code projector $\Pi=EE^\dagger$ and noise $\N$ on the physical qubits, the transpose channel~\cite{BarnumKnill2002,NgMandayam2010} is the Petz recovery of the encoded noise $\N(E\,\cdot\,E^\dagger)$ at the uniform logical prior.
It is near optimal in entanglement fidelity~\cite{BarnumKnill2002,BarnumKnill2002Erratum}, and it can be compiled into circuits when the noise is known~\cite{Biswas2024}, or approximated with QSVT given a unitary dilation of the noise and its inverse~\cite{Gilyen2022}.
Often, however, the only access to the noise is to run the noisy hardware.
Theorems~\ref{thm:law} and~\ref{thm:exact} give lower bounds for implementing the decoder itself on the support of the posterior.

\begin{corollary}\label{cor:qec}
For every code with $k\ge1$ logical qubits, no finite-query protocol implements the transpose-channel decoder exactly for all unital physical noise, even with indefinite causal order. For ordinary quantum combs, achieving error $0<\varepsilon\le1/4$ requires at least $4^k/(576\,\varepsilon)$ queries in the worst case.
\end{corollary}

Both conclusions hold already for the code-preserving noise family
\begin{equation}
  \N(X)=E\,\A(E^\dagger XE)\,E^\dagger+(I-\Pi)X(I-\Pi),
  \label{eq:logicalnoise}
\end{equation}
with $\A$ an unknown unital channel on $k$ qubits. If $\Pi\ne I$, the Kraus rank of $\N$ is one more than that of $\A$.
As in Theorem~\ref{thm:law}, the posterior $\Pi/2^k$ is flat on its support, so the decoder never has to amplify a rare outcome.
On the code space the decoder is $X\mapsto\A^\dagger(E^\dagger XE)$, and since $\N$ dephases the code space against its complement, each query to $\N$ amounts to one query to $\A$.
Theorems~\ref{thm:law} and~\ref{thm:exact} therefore apply with $d=2^k$. For logical noise of Kraus rank at most $r$, $2\le r\le4^k$, the worst-case lower bound for ordinary combs is $\Omega(4^kr/\varepsilon)$ for $0<\varepsilon\le1/4$.
The factor $4^k$ is already present for exact inversion of unknown unitary logical errors by ordinary queries~\cite{ChenMo2024,OdakeYoshidaMurao2025,ChenYuZhang2025}.
Allowing rank two adds the divergence $1/\varepsilon$ and rules out exactness.

\textit{What access would suffice.}---%
Cheng's no-go for the quantum switch~\cite{Cheng2026} also concerns ordinary queries, but it is lifted by a different kind of access.
In a circuit that routes the data through different calls in the two orders, inaccessible environment records can destroy interference between them.
Two calls to the same forward Stinespring isometry of one channel, with a call to the other channel between them and a controlled swap of the environment outputs, implement the switch exactly~\cite{Cheng2026}.
For Petz recovery at the uniform prior, the lower bound of Theorem~\ref{thm:exact} survives even when each query returns the full output of the same minimal Stinespring isometry and the protocol must work for every such isometry~\cite[Sec.~S5]{SM}.

For unital $\A$ at the uniform prior, control of the environment input via a unitary extension suffices.
If $\A(X)=\mathrm{Tr}_E\,W(X\otimes|0\rangle\langle0|_E)W^\dagger$ for a unitary $W$ with a $d_E$-dimensional environment $E$ whose input can be prepared and output measured, then
\begin{equation}
  \A^\dagger(X)=(I\otimes\langle0|_E)\,W^\dagger(X\otimes I_E)\,W\,(I\otimes|0\rangle_E).
  \label{eq:dilationadjoint}
\end{equation}
Applying $W^\dagger$ to the data and half of a maximally entangled pair on $E$, and postselecting $|0\rangle_E$, therefore implements $\A^\dagger$ with success probability exactly $1/d_E$ for every input, by unitality.
Exact oblivious amplitude amplification makes this deterministic with $O(\sqrt{d_E})$ calls to $W$ and $W^\dagger$. For minimal dilations of channels of Kraus rank $3\le r\le d$, the optimal worst-case cost is $\Theta(\sqrt r)$ for ordinary circuits required to work for every compatible dilation~\cite[Sec.~S7]{SM}.
Even with only forward calls to $W$, exact inversion of $W$ supplies $W^\dagger$ with finitely many calls~\cite{ChenMo2024}.
The QSVT algorithm uses both $W$ and $W^\dagger$~\cite{Gilyen2022}.
For general channels, even simulating two forward uses of a common dilation from ordinary queries is impossible exactly and costs $\Omega(d^2)$ queries at fixed high accuracy~\cite{Cheng2026}.
Thus access to the environment output alone separates the two exact tasks.

\textit{Discussion.}---%
Petz recovery of unknown noise cannot be implemented exactly from finitely many ordinary queries. At the uniform prior on unital channels of Kraus rank at most $r$, the worst-case cost is $\Theta(d^2r/\varepsilon)$ ordinary queries for $2\le r\le d^2$ and $0<\varepsilon\le1/4$.

Exact obstructions to reversing the direction of an unknown channel have appeared before: Agrawal \textit{et al.} derived one for the Kraus transpose and the quantum time flip from noisy metrology, for combs and causal superpositions~\cite{Agrawal2026}.
On the real Kraus family in Ref.~\cite[Sec.~S5~B]{SM}, the Kraus transpose coincides with the adjoint, and fixing the time-flip control to the reverse direction yields the transpose. The uniform-prior bound of Theorem~\ref{thm:exact} thus applies to both tasks for general physical supermaps, even with forward isometry access~\cite[Theorem~S3]{SM}.

Two problems remain open.
First, the optimal query cost for indefinite causal order is open. For general physical supermaps at the uniform prior over all unital channels, our lower bound is $\Omega(d/\varepsilon)$ for $0<\varepsilon<1/16$~\cite[Sec.~S6]{SM}, against the upper bound $O(d^4/\varepsilon)$ from Theorem~\ref{thm:law} with $r=d^2$.
For the related task of complex conjugation of general channels with Kraus rank cap at least two, a lower bound $\Omega(d^2/\varepsilon)$ that holds for indefinite causal order is known~\cite{YoshidaMurao2026}.
Second, the rank-dependent lower bound in Theorem~\ref{thm:law} has an unspecified absolute constant. Computing an explicit one would sharpen the law.

For error correction, these results give lower bounds on the cost of implementing the transpose-channel decoder of unknown noise. For the family in Eq.~\eqref{eq:logicalnoise}, access to a unitary dilation of the logical channel suffices for exact decoding on the code space.

\begin{acknowledgments}
C. C. is supported by the National Natural Science Foundation of China (Grant No. 124B1017). C. L. is supported by the National Natural Science Foundation of China Grants No. 12575023, the Innovation Program for Quantum Science and Technology Grant No. 2021ZD0300804 and No. 2021ZD0300702.

The authors conceived the problem, and use generative AI tools to develop proof strategies and the manuscript. The authors independently verified all derivations and take full responsibility for the results. 
\end{acknowledgments}


\bibliography{Refs}

\section*{End Matter}

\textit{Proof of the explicit lower bound in Eq.~\eqref{eq:sandwich}.}---%
Every rank cap $r\ge2$ includes all unital channels of Kraus rank exactly two, so it suffices to prove this bound for that family.
For $d=2$ the family of Theorem~\ref{thm:exact} gives $q\ge1/(144\,\varepsilon)$~\cite[Sec.~S3]{SM}.
Let $d\ge3$ and $m=\lfloor(d-1)/2\rfloor\ge d/4$.

\textit{Family.} Choose orthogonal $m$-dimensional subspaces $L,H\subset\mathbb C^d$, let $Q$ project onto their complement, of dimension $d-2m\ge1$, and fix a unit vector $f\in Q$.
We use the same letter for a subspace and its projector.
Fix an isometry $J:L\to H$, let $U\in U(L)$ be unknown, and extend both by zero.
With $t=3\varepsilon$ and $p=t^2$, set
\begin{equation}
  K_0=\sqrt{1-p}\,(J+J^\dagger),\qquad K_1=Q+t\,(U+H).
  \label{eq:family}
\end{equation}
Since $J+J^\dagger$ and $U+H$ are unitary on $L\oplus H$, both $\sum_iK_i^\dagger K_i$ and $\sum_iK_iK_i^\dagger$ equal $I$, so $\A_U$ is unital of Kraus rank two.
For $Z$ supported on $L$ and a unit vector $v\in L$,
\begin{align}
  \A_U^\dagger(Z)&=(1-p)\,JZJ^\dagger+p\,U^\dagger ZU,\nonumber\\
  \A_U^\dagger\big(|Uv\rangle\langle f|\big)&=t\,|v\rangle\langle f| .
  \label{eq:adjointfamily}
\end{align}

\textit{Two tests.} Pad the protocol to exactly $q$ queries, purify every known operation, and dilate each query by $T=K_0\otimes|0\rangle+K_1\otimes|1\rangle$ with a fresh inaccessible label.
The protocol becomes an isometry $W$ from the data to the output and an environment $E$.
Its matrix elements are polynomials of degree at most $q$ in the entries of $U$, since each query is affine in $U$ and nothing is renormalized.
Let $R\simeq\mathbb C^m$, $\Phi=m^{-1/2}\sum_i|i\rangle_R|i\rangle_L$ and $\Phi_J=(I_R\otimes J)\Phi$, and define
\begin{align}
  \gamma&=(\langle\Phi_J|\otimes I_E)(I_R\otimes W)\Phi, & \eta&=(\langle f|\otimes I_E)\,Wf,\nonumber\\
  y&=(I_R\otimes WU)\Phi, & b&=\Phi\otimes\eta,\nonumber\\
  a&=[(I_R\otimes JU)\Phi]\otimes\gamma . &&
\end{align}
Inner products below include the Haar average over $U$.
\emph{Test 1:} send $\Phi$ and project the output and $R$ onto $\Phi_J$. By Eq.~\eqref{eq:adjointfamily} the ideal success probability is $1-p$. The Haar-averaged actual probability is $u:=\|\gamma\|^2\ge1-p-\varepsilon$. For each $U$, changing the contraction basis from $\{|i\rangle\}$ to $\{U|i\rangle\}$ leaves $\gamma$ unchanged, giving $\langle a,y\rangle=u$ after averaging~\cite[Lemma~S5]{SM}.
\emph{Test 2:} send $(|0\rangle|Uv\rangle+|1\rangle|f\rangle)/\sqrt2$ with a tag qubit and measure the norm-one observable $|1,f\rangle\langle0,v|+|0,v\rangle\langle1,f|$. Its ideal mean is $t$. The actual mean averaged over $U$ is $\mathrm{Re}\,\langle v\otimes\eta,\,WUv\rangle$. Averaging also over an orthonormal basis $\{v\}$ of $L$ gives $\mathrm{Re}\,\langle b,y\rangle\ge t-2\varepsilon=\varepsilon$.
The instance-dependent input in Test~2 is allowed because the guarantee holds for all inputs of every instance.

\textit{A positive operator.} On polynomials in the entries of $U\in U(L)$ (vector valued, with the Haar inner product), let $D_{ij}g(U)=\tfrac{d}{ds}g\big(U(I+sE_{ij})\big)|_{s=0}$ for the matrix units $E_{ij}$ of $L$, and set $N=\sum_iD_{ii}$, which multiplies a homogeneous polynomial by its degree, and $S=\sum_{ij}|i\rangle\langle j|_R\otimes D_{ij}$.
Then $D_{ij}^\dagger=D_{ji}$ and $S\succeq0$~\cite[Sec.~S3]{SM}.
A query satisfies
\begin{equation}
  S'\succeq T\,S\,T^\dagger,\qquad T^\dagger N'\,T=N+p\,L ,
  \label{eq:propagation}
\end{equation}
where primes denote the operators after the query and $L$ acts on the query input.
To see this, write $T=GF$, where $F$ splits the input isometrically into the parts $\sqrt{1-p}(L+H)$, $Q$ and $t(L+H)$, and $G$ applies $J+J^\dagger$, $I_Q$ and $U+H$ to them with mutually orthogonal ranges. The product rule and $D_{ij}(U+H)=(U+H)E_{ij}$ give $S'G=G[S_\oplus+(0\oplus0\oplus|\Omega\rangle\langle\Omega|)]$ with $\Omega=\sum_i|i\rangle_R|i\rangle_L$, and similarly for $N$. Known operations commute with $S$ and $N$.

\textit{Closing.} The vector $y$ starts from $(I_R\otimes U)\Phi$, an eigenvector of $S$ with eigenvalue $m$, so Eq.~\eqref{eq:propagation} gives $C:=S/m\succeq|y\rangle\langle y|$.
The runs defining $\gamma$ and $\eta$ start from fixed inputs of degree zero. By Eq.~\eqref{eq:propagation}, before the final contraction the mean degree equals the Haar average of the sum of $p\,\mathrm{Tr}(L\rho)$ over the queries, with $\rho$ the reduced input of each query. The contraction cannot increase it~\cite[Lemma~S4]{SM}. Thus $n_\gamma:=\langle\gamma,N\gamma\rangle\le qp$ and $n_\eta:=\langle\eta,N\eta\rangle\le qp$, without any independence assumption.
A direct contraction gives $\langle a,Ca\rangle=u+n_\gamma/m^2$, $\langle b,Cb\rangle=n_\eta/m^2$ and $\langle b,Ca\rangle=0$.
Since $\left(\begin{smallmatrix}1&\langle y|\\ |y\rangle&C\end{smallmatrix}\right)\succeq0$, the Cauchy--Schwarz inequality for the vectors $(1,-a)$ and $(0,b)$ gives, with $x=\max\{n_\gamma,n_\eta\}/m^2\le qp/m^2$,
\begin{align}
  \varepsilon^2\le|\langle b,y\rangle|^2
  &\le\langle b,Cb\rangle\big(1-2\,\mathrm{Re}\langle a,y\rangle+\langle a,Ca\rangle\big)\nonumber\\
  &\le x\,(p+\varepsilon+x).
\end{align}
Because $p=9\varepsilon^2\le9\varepsilon/4$, the choice $x\le\varepsilon/4$ would make the right-hand side at most $7\varepsilon^2/8$. Hence $qp/m^2\ge x>\varepsilon/4$, giving
\begingroup
\abovedisplayskip=8pt\relax
\belowdisplayskip=8pt\relax
\abovedisplayshortskip=4pt\relax
\belowdisplayshortskip=6pt\relax
\begin{equation}
  q>\frac{m^2}{36\,\varepsilon}\ge\frac{d^2}{576\,\varepsilon}.
\end{equation}
\endgroup
The factor $1/\varepsilon$ enters through Test 1, $1-u\le p+\varepsilon$; with the trivial bound $1-u\le1$ the same argument gives only $q=\Omega(m^2)$. \hfill$\square$

\clearpage
\onecolumngrid
\begingroup
\def\IncludeSupplement{}
\setcounter{section}{0}
\setcounter{equation}{0}
\setcounter{theorem}{0}
\setcounter{secnumdepth}{3}
\renewcommand{\thesection}{S\arabic{section}}
\renewcommand{\theequation}{S\arabic{equation}}
\renewcommand{\thetheorem}{S\arabic{theorem}}
\renewcommand{\theproposition}{S\arabic{proposition}}
\renewcommand{\thelemma}{S\arabic{lemma}}
\def\theHsection{SM.\arabic{section}}
\def\theHequation{SM.\arabic{equation}}
\def\theHtheorem{SM.\arabic{theorem}}
\section*{Supplemental Material}
\makeatletter
\newcommand*\l@smsection{\@dottedtocline{1}{0em}{3em}}
\par\noindent\textbf{Contents}\par\smallskip
\begingroup
  \small
  \setcounter{tocdepth}{1}
  \@starttoc{smc}
\endgroup
\medskip
\let\SM@original@addcontentsline\addcontentsline
\def\addcontentsline#1#2#3{%
  \SM@original@addcontentsline{#1}{#2}{#3}%
  \ifstrequal{#1}{toc}{%
    \ifstrequal{#2}{section}{\SM@original@addcontentsline{smc}{smsection}{#3}}{}%
  }{}%
}
\makeatother
\ifdefined\IncludeSupplement\else
\documentclass[aps,prl,onecolumn,superscriptaddress,amsmath,amssymb,nofootinbib]{revtex4-2}
\usepackage{etoolbox}
\makeatletter
\newcommand{\PrintAuthorNotes}[1]{\PrintAuthorNotesAux#1}
\def\PrintAuthorNotesAux\@join#1#2#3{%
  \@if@empty{#2}{}{\PrintAuthorNotes{#2}\comma@space}%
  \frontmatter@footnote{#3}%
}
\patchcmd{\doauthor}{\frontmatter@footnote}{\PrintAuthorNotes}{}{%
  \PackageError{authornotes}{Could not patch REVTeX author notes}{}%
}
\makeatother
\usepackage{amsthm}
\usepackage{xcolor}
\usepackage[colorlinks=true,allcolors=blue]{hyperref}

\theoremstyle{plain}
\newtheorem{theorem}{Theorem}
\newtheorem{proposition}{Proposition}
\newtheorem{lemma}{Lemma}
\newtheorem{corollary}{Corollary}
\theoremstyle{remark}
\newtheorem{remark}{Remark}
\renewcommand{\thetheorem}{S\arabic{theorem}}
\renewcommand{\theproposition}{S\arabic{proposition}}
\renewcommand{\thelemma}{S\arabic{lemma}}
\renewcommand{\thecorollary}{S\arabic{corollary}}
\renewcommand{\theequation}{S\arabic{equation}}
\setcounter{secnumdepth}{3}
\renewcommand{\thesection}{S\arabic{section}}

\newcommand{\A}{\mathcal A}
\newcommand{\B}{\mathcal B}
\newcommand{\N}{\mathcal N}
\newcommand{\Petz}{\mathcal P}
\newcommand{\R}{\mathcal R}
\newcommand{\T}{\mathcal T}
\newcommand{\dnorm}[1]{\big\|#1\big\|_\diamond}
\newcommand{\Tr}{\operatorname{Tr}}
\newcommand{\tr}{\operatorname{tr}}

\begin{document}

\title{Supplemental Material: The price of reversing unknown quantum noise}
\author{Chenxu Li}
\thanks{These authors contribute equally to this work.}
\email{lichenxu23@mails.tsinghua.edu.cn}
\affiliation{Center for Quantum Information, Institute for Interdisciplinary Information Sciences (IIIS), Tsinghua University, Beijing 100084, China}
\author{Caisheng Cheng}
\thanks{These authors contribute equally to this work.}
\affiliation{Hefei National Laboratory for Physical Sciences at Microscale and Department of Modern Physics, University of Science and Technology of China, Hefei, Anhui, China}
\affiliation{Shanghai Branch, CAS Centre for Excellence and Synergetic Innovation Centre in Quantum Information and Quantum Physics, University of Science and Technology of China, Shanghai 201315, China}
\affiliation{Shanghai Research Center for Quantum Sciences, Shanghai 201315, China}
\date{\today}
\maketitle
\fi

\noindent
Errors are measured throughout by half the diamond norm, $\varepsilon=\tfrac12\|\cdot\|_\diamond$, so that the distance between two channels lies in $[0,1]$.
Section~\ref{sec:setting} fixes definitions and the classes of protocols.
Section~\ref{sec:upper} proves the upper bound of Theorem~1, Sec.~\ref{sec:ranktwo} the lemmas behind its lower bound $d^2/(576\varepsilon)$ and the case $d=2$, and Sec.~\ref{sec:largerank} the lower bound $\Omega(d^2r/\varepsilon)$.
Section~\ref{sec:exact} proves Theorem~2, and Sec.~\ref{sec:ico} the bound $\Omega(d/\varepsilon)$ for protocols with indefinite causal order.
Section~\ref{sec:access} proves the statements on dilation access, Sec.~\ref{sec:petz} the absence of a finite budget for Petz recovery without the unital assumption, Sec.~\ref{sec:classical} the classical comparison, and Sec.~\ref{sec:qec} Corollary~3.

\section{Setting and definitions}\label{sec:setting}

\subsection{Channels, adjoints and Petz recovery}

Let $\A(X)=\sum_jK_jXK_j^\dagger$ be a channel (completely positive and trace preserving, CPTP) on $\mathbb C^d$.
Its Hilbert--Schmidt adjoint $\A^\dagger(Y)=\sum_jK_j^\dagger YK_j$ satisfies $\Tr[\A(X)^\dagger Y]=\Tr[X^\dagger\A^\dagger(Y)]$; it is completely positive and unital, and it is trace preserving exactly when $\A$ is unital, $\A(I)=I$.
The Kraus rank of $\A$ is the rank of its Choi matrix, equivalently the minimal number of Kraus operators or the minimal dimension of a Stinespring environment.
A rank cap $r$ means the promise that the Kraus rank is at most $r$; every rank cap contains all unitary channels.

For a full-rank prior $\sigma$ and $\tau=\A(\sigma)$, the Petz recovery map is
\begin{equation}
  \Petz^{\sigma,\A}(Y)=\sigma^{1/2}\A^\dagger\big(\tau^{-1/2}Y\tau^{-1/2}\big)\sigma^{1/2}.
  \label{eq:S-petz}
\end{equation}
It is a channel when $\tau$ has full rank. Otherwise the inverse is taken on the support of $\tau$, and Petz recovery is applied to inputs supported on $\mathrm{supp}\,\tau$. At $\sigma=I/d$ and unital $\A$ one has $\tau=I/d$ and $\Petz^{I/d,\A}=\A^\dagger$.

\subsection{The task}

A \emph{protocol} receives one data input, possibly entangled with an inaccessible reference, and calls the unknown channel $\A$ a total of $q$ times. It outputs a channel $\B_\A$ deterministically. Its error on a class $\mathsf C$ of channels is
\begin{equation}
  \varepsilon=\sup_{\A\in\mathsf C}\ \tfrac12\dnorm{\B_\A-\Petz^{\sigma,\A}} ,
\end{equation}
where the diamond norm includes an arbitrary reference system. If $\tau$ is singular, both maps are restricted to the input space $\mathrm{supp}\,\tau$ before taking the diamond norm here and throughout. The protocol is fixed before $\A$ is supplied. We write $Q(d,r,\varepsilon)$ for the least worst-case number of ordinary calls achieving error at most $\varepsilon$ at $\sigma=I/d$ over unital channels on $\mathbb C^d$ of Kraus rank at most $r$. It is nondecreasing in $r$ and nonincreasing in $\varepsilon$. A protocol that stops early can be padded with unused calls, so we always assume exactly $q$ calls.

\subsection{Classes of protocols}\label{sec:models}

\begin{enumerate}
\item \emph{Ordinary queries (combs).} Each call applies $\A\otimes\mathrm{id}$ to a register chosen by the protocol. Between calls the protocol applies arbitrary known channels, keeps quantum memory, may use the data from the start, and may measure and adapt. It has no inverse, no controlled version of the channel and no access to any environment. Parallel protocols are the special case in which all calls happen at once. Theorem~1 is stated for this class.

\item \emph{General supermaps (indefinite causal order).} A $q$-slot supermap $\mathfrak S$ is \emph{physical} if it is (L) multilinear in the slot maps, (CP) completely CP-preserving, i.e.\ its process matrix is positive semidefinite, and (N) normalized over \emph{all CPTP fillings}: $\mathfrak S(\Lambda_1,\dots,\Lambda_q)$ is CPTP for every choice of CPTP maps $\Lambda_i$ on the slot spaces, not only unital and not only identical ones. Combs, classically and quantum-controlled causal order, and the quantum switch are special cases. Theorem~2 is stated for this class.

\item \emph{Forward isometry.} Each call applies a specified Stinespring isometry $V:\mathbb C^d\to\mathbb C^d\otimes\mathbb C^{d_E}$ of the unknown channel and hands the environment output to the protocol, which may keep it coherently. As a class of protocols this is item 2 with slots of output space $\mathbb C^d\otimes\mathbb C^{d_E}$.

\item \emph{Reversible dilation.} The protocol may call a unitary $W$ on system and environment with $\A(X)=\Tr_EW(X\otimes|0\rangle\langle0|_E)W^\dagger$, and its inverse $W^\dagger$; the environment port can be prepared and measured.
\end{enumerate}

\begin{remark}[Why normalization over all CPTP fillings]\label{rem:normalization}
The proof of Theorem~2 uses normalization beyond unital fillings. In the framework of operations with indefinite time direction~\cite{ChiribellaLiu}, the one-slot Kraus transpose $\A\mapsto\A^{\rm tr}$, with Kraus operators $K_j^T$, is admissible on bistochastic channels. On channels with real Kraus operators in the transposition basis, it coincides with the adjoint. In particular it solves the uniform-prior task on the real family of Sec.~\ref{sec:exact}. The proof there uses non-unital fillings.
\end{remark}

\section{Upper bound of Theorem 1}\label{sec:upper}

\begin{proposition}\label{prop:upper}
Let $\A$ be a channel on $\mathbb C^d$ of Kraus rank at most $r$, $\sigma$ a known state, $\tau=\A(\sigma)$ with support projection $P$, and $\lambda_+$ the smallest positive eigenvalue of $\tau$. For every $n\ge1$ there is a circuit with exactly $n$ parallel calls, depending only on $d,r,\sigma,n$, whose output channel $\B$ satisfies, for inputs supported on $P$ and arbitrary references,
\begin{equation}
  \tfrac12\dnorm{\B-\Petz^{\sigma,\A}}\le\frac{2(dr+d)}{n\,\lambda_+}.
  \label{eq:S-upper}
\end{equation}
The circuit needs neither $\lambda_+$ nor $P$. For unital $\A$ and $\sigma=I/d$ one has $P=I$, $\lambda_+=1/d$ and $\Petz^{\sigma,\A}=\A^\dagger$, so $n=\lceil2d^2(r+1)/\varepsilon\rceil$ calls give error at most $\varepsilon$; this is the upper bound of Theorem~1.
\end{proposition}

\subsection{Samples and the target partial isometry}

For $d=1$ the unique channel is its own recovery and the $n$ calls can be discarded. Assume $d\ge2$ and use standard bases. One call on the first half of the known unit vector $|\sqrt\sigma\rangle=\sum_{a,j}(\sqrt\sigma)_{aj}|a\rangle|j\rangle$ yields a state $\rho$ on $B\otimes A'$ of dimension $d^2$ and rank at most $r$. If $K_e$, $e=1,\dots,r$, are Kraus operators of $\A$, padded with zeros, a purification has coefficients $\psi_{bje}=(K_e\sqrt\sigma)_{bj}$, and all purifications in $\mathbb C^{d^2}\otimes\mathbb C^r$ arise from it by a unitary on the purifying space. Define the $m\times d$ matrix $C_{(j,e),b}=\overline{\psi_{bje}}$, $m=dr$. Then $\|C\|_F=1$ and $C^\dagger C=\tau$. Its partial polar factor $U=C\tau^{-1/2}$ uses the inverse on the support and vanishes on the kernel. For every contraction $W$ the map
\begin{equation}
  T_W(X)=\Tr_E(WXW^\dagger)+\Tr[(I-W^\dagger W)X]\,|0\rangle\langle0|
\end{equation}
is CPTP. For $W=U$, tracing over the row index $e$ gives the Kraus operators $\sqrt\sigma K_e^\dagger\tau^{-1/2}$, so $T_U$ agrees with $\Petz^{\sigma,\A}$ on inputs supported on $P$, and the second term supplies a completion. A unitary on the purifying space only rotates these Kraus operators. This polar representation of Petz recovery is known~\cite{ZhaoXu,Utsumi2025}.

\subsection{The circuit}

\emph{Random purification.} Apply the random purification channel of Tang, Wright and Zhandry~\cite[Lemma~2.11]{TangWrightZhandry} to $\rho^{\otimes n}$. For every state of rank at most $r$ its output is the mixture of $(|\psi\rangle\langle\psi|)^{\otimes n}$ over a single Haar-random unitary on the purifying space $\mathbb C^r$, with no label for the unitary. We recall the construction. In the Schur--Weyl decomposition of $X^{\otimes n}$ the summands are $Q_\mu(X)\otimes S_\mu$, over partitions $\mu$ of length at most $\dim X$, with irreducible unitary and permutation representations; work in real orthonormal Young bases. For $X=B\otimes A'$ and $E=\mathbb C^r$, the vector $\psi^{\otimes n}$ is fixed by simultaneous permutations of $X$ and $E$. By irreducibility and self-duality of the permutation representations, only equal labels occur, with the two permutation factors in their normalized maximally entangled vector. Haar averaging on $E$ removes terms with different labels and replaces the $Q_\mu(E)$ factor by a normalized identity, by Schur's lemma. Tracing out $E^{\otimes n}$ gives $\rho^{\otimes n}$, which therefore determines the label probabilities and the conditional states on $Q_\mu(X)$. So one can measure the label on $X^{\otimes n}$, keep $Q_\mu(X)$, replace the permutation factor by the required entangled pair, append the normalized identity on $Q_\mu(E)$, and undo the two decompositions. A label longer than $r$ has probability zero on the intended inputs and is mapped to a fixed output otherwise.

\emph{Estimation.} Put $D=md=d^2r$ and measure the covariant POVM with density $\binom{n+D-1}{n}(|y\rangle\langle y|)^{\otimes n}dy$ on unit vectors of $\mathbb C^D$, with the normalized uniform measure; its integral is the projection onto the symmetric subspace, and a fallback is added on the complement. Given the purification $\psi$, the outcome density is proportional to $|\langle\psi,y\rangle|^{2n}$. Let $\hat Y$ be the conjugate reshape of $y$ and $\widehat U$ its partial polar factor, zero on its kernel.

\emph{Output.} Apply $T_{\widehat U}$ to the data.

The combined known operation, from the sample registers and the independent data to the output, is an integral of completely positive maps, trace preserving by completeness of the POVM and the branchwise channel formula. It is a finite-dimensional CPTP map and therefore has a finite Kraus decomposition, so the circuit is a parallel protocol with $n$ calls. Its output channel is $\B=\mathbb E\,T_{\widehat U}$.

\subsection{Distribution of the estimate}

The phase of $y$ does not change $T_{\widehat U}$. For the analysis, align it so that $\langle\psi,y\rangle\ge0$. The conjugate reshape then satisfies
\begin{equation}
  \hat Y=\sqrt p\,C+\sqrt{1-p}\,Z,\qquad p\sim\mathrm{Beta}(n+1,D-1),
\end{equation}
with $Z$ independent of $p$ and uniform on the unit sphere of $C^\perp$ in the complex Frobenius geometry. Indeed, before reweighting by $p^n$ the squared component along a fixed unit vector has law $\mathrm{Beta}(1,D-1)$, by normalizing independent complex standard Gaussians, and the remaining normalized direction is uniform. A unitary on the purifying space acts on $\hat Y$ from the left and leaves $T_{\widehat U}$ unchanged, so we may condition on it and take $C$ as above.

\subsection{The bias of the polar factor}

Let $L=\hat Y/\sqrt p$, which has the same partial polar factor, since $p>0$ almost surely. The covariance of the vectorized $Z$ is the projection onto $C^\perp$ divided by $D-1$, and $\mathbb E[(1-p)/p]=(D-1)/n$. Applying the column and row projections of ranks $m$ and $d$, for unit $x\in\mathbb C^d$ and $u\in\mathbb C^m$,
\begin{equation}
  \mathbb E\|(L-C)x\|^2=\frac{m-\|Cx\|^2}{n},\qquad\mathbb E\|(L-C)^\dagger u\|^2=\frac{d-\|C^\dagger u\|^2}{n}.
\end{equation}
Write a compact singular value decomposition $C=\sum_is_iu_ix_i^\dagger$, so that $s_i^2\ge\lambda_+$. Let $H(M)=\left(\begin{smallmatrix}0&M\\M^\dagger&0\end{smallmatrix}\right)$ and $v_i=(u_i,x_i)/\sqrt2$, so that $H(C)v_i=s_iv_i$. The sign of $H(L)$, with $\mathrm{sgn}(0)=0$, equals $H(\widehat U)$. The scalar inequality $1-\mathrm{sgn}(t)\le2(t-s_i)^2/s_i^2$ for real $t$ gives, by spectral calculus,
\begin{equation}
  1-\mathrm{Re}(u_i^\dagger\widehat Ux_i)\le\frac2{s_i^2}\|H(L-C)v_i\|^2,\qquad
  1-\mathrm{Re}(u_i^\dagger\,\mathbb E\widehat U\,x_i)\le\frac{m+d-2s_i^2}{n\,s_i^2}\le\delta:=\frac{m+d}{n\lambda_+}.
\end{equation}
In singular coordinates, the law of $L$ is invariant under equal phases on each pair of left and right singular vectors and independent phases on all unpaired vectors, acting by left and right unitary changes of basis. These transformations fix $C$ and preserve the uniform law on the sphere of $C^\perp$, and the polar factor is equivariant under them. Entrywise complex conjugation in these coordinates also preserves the law and commutes with the polar construction. Hence
\begin{equation}
  \mathbb E\widehat U=\sum_ia_iu_ix_i^\dagger,\qquad a_i\in\mathbb R,\qquad1-\delta\le a_i\le1 ,
\end{equation}
also when singular values repeat, and $\|\mathbb E\widehat U-U\|\le\delta$.

\subsection{Channel error}

Let $\omega$ be a joint state of the data and a reference, supported on $P\otimes I$, and write $\widehat U=U+F$; operators on the data are tensored with the identity on the reference. In the averaged channel difference $(\B-T_U)\otimes\mathrm{id}(\omega)$, the two cross terms containing $\mathbb EF$ have combined trace norm at most $2\delta$, by the operator bound on $\mathbb EF$, H\"older's inequality and contractivity of the partial trace. The remaining terms, $\Tr_E\mathbb E(F\omega F^\dagger)$ and the averaged replacement branch, are positive. Since the total difference has trace zero and $T_U$ has no replacement branch on the support, their combined trace is at most $2\delta$. Hence the half trace norm is at most $2\delta$, which is Eq.~\eqref{eq:S-upper}. \qed

\begin{remark}
Utsumi \textit{et al.}~\cite[Theorem 42]{Utsumi2025} implement Petz recovery from ordinary calls and prior samples with $\tilde O(d_A^2d_E/(\varepsilon\lambda_{\min}))$ calls. With $d_A=d$, $d_E=r$ and, at the uniform prior on unital channels, $\lambda_{\min}=1/d$, this is $\tilde O(d^3r/\varepsilon)$.
\end{remark}

\section{Lower bound at Kraus rank two}\label{sec:ranktwo}

The End Matter proves the explicit lower bound $d^2/(576\varepsilon)$ of Theorem~1 for $d\ge3$. This section states the result, supplies the lemmas used there, and treats $d=2$.

\begin{proposition}[Rank-two lower bound]\label{prop:ranktwo}
Let $d\ge2$ and $0<\varepsilon\le1/4$. Every comb that implements the adjoint within error $\varepsilon$ on all unital channels of Kraus rank exactly two uses $q\ge d^2/(576\,\varepsilon)$ calls. For $d\ge3$, in fact $q>m^2/(36\,\varepsilon)$ with $m=\lfloor(d-1)/2\rfloor\ge d/4$.
\end{proposition}

The key inequality, Lemma~\ref{lem:propagation}, holds after every query, adaptive or not.

\subsection{Notation}
We use the family, the purified protocol $W$ and the vectors $\gamma,\eta,y,a,b$ of the End Matter. Inner products $\langle\cdot,\cdot\rangle$ between vector-valued functions of $U$ include the Haar average over $U\in U(L)$. We write $\mathcal H_k$ for the holomorphic polynomials in the entries of $U$ of total degree at most $k$, restricted to $U(L)$, with values in the relevant registers. A holomorphic polynomial that vanishes on $U(L)$ vanishes identically, since $U(L)$ is a maximal totally real submanifold of $GL(L)$.

\subsection{The operators $D_{ij}$, $N$ and $S$}

\begin{lemma}\label{lem:adjointD}
$D_{ij}^\dagger=D_{ji}$ with respect to the Haar inner product.
\end{lemma}
\begin{proof}
For anti-Hermitian $X$, the right translation $U\mapsto Ue^{sX}$ preserves the Haar measure, so
\begin{equation*}
  \frac{d}{ds}\int f(Ue^{sX})^\dagger g(Ue^{sX})\,dU=0
\end{equation*}
gives $D_X^\dagger=-D_X$, where $D_Xg(U)=\tfrac{d}{ds}g(Ue^{sX})|_{s=0}$. On holomorphic polynomials $D_X$ is complex linear in $X$. Write $E_{ij}=A+H$ with $A=\tfrac12(E_{ij}-E_{ji})$ anti-Hermitian and $H=\tfrac12(E_{ij}+E_{ji})$ Hermitian, so that $D_H=-iD_{iH}$ is self-adjoint and $D_A$ is anti-self-adjoint. Then $D_{ij}^\dagger=-D_A+D_H=D_{-A+H}=D_{ji}$.
\end{proof}

\begin{lemma}\label{lem:Spositive}
$N=\sum_iD_{ii}$ multiplies each homogeneous polynomial by its degree, and $S=\sum_{ij}|i\rangle\langle j|_R\otimes D_{ij}\succeq0$.
\end{lemma}
\begin{proof}
Since $D_{ij}U_{ab}=(UE_{ij})_{ab}=\delta_{jb}U_{ai}$, the operator $D_{ij}$ replaces, one factor at a time, a column index $j$ by $i$. In particular $D_{ii}$ counts the factors with column index $i$, and $N$ counts all factors.
Let $\Psi$ map $|a_1\dots a_k\rangle_{\rm row}|b_1\dots b_k\rangle_{\rm col}$ to the monomial $U_{a_1b_1}\cdots U_{a_kb_k}$, acting as the identity on all remaining registers, including $R$. It is onto the homogeneous polynomials of degree $k$, and $S\Psi=\Psi\tilde S$ with $\tilde S=\sum_{l=1}^k|\Omega\rangle\langle\Omega|_{R,{\rm col}_l}\otimes I$, where $\Omega=\sum_i|i\rangle|i\rangle$; indeed $\sum_{ij}|i\rangle\langle j|\otimes|i\rangle\langle j|=|\Omega\rangle\langle\Omega|$. The operator $\tilde S$ is positive semidefinite. Each of its eigenvectors is mapped by $\Psi$ either to zero or to an eigenvector of $S$ with the same eigenvalue, and the images span. Hence $S$ is diagonalizable with nonnegative eigenvalues; by Lemma~\ref{lem:adjointD} it is self-adjoint, so $S\succeq0$.
\end{proof}

\subsection{Propagation through one query}

\begin{lemma}[Causal propagation]\label{lem:propagation}
Let $S',N'$ denote the same operators after a query, which maps $\mathcal H_k$ to $\mathcal H_{k+1}$. Then
\begin{equation}
  S'\succeq T\,S\,T^\dagger,\qquad T^\dagger N'T=N+p\,L ,
  \label{eq:S-propagation}
\end{equation}
where $L$ acts on the query input. Known isometries act trivially on $R$ and intertwine $S$ and $N$ with their output counterparts. They satisfy the first inequality and the second identity with the increment $p\,L$ replaced by zero.
\end{lemma}
\begin{proof}
Write $T=GF$, where $F\xi=\big(\sqrt{1-p}\,(L+H)\xi,\ Q\xi,\ t\,(L+H)\xi\big)$ is an isometric split, and $G$ applies $(J+J^\dagger)\otimes|0\rangle$, $I_Q\otimes|1\rangle$ and $(U+H)\otimes|1\rangle$ to the three components; their images are mutually orthogonal. With $K=|\Omega\rangle\langle\Omega|$, $\Omega=\sum_i|i\rangle_R|i\rangle_L$ (the second leg being the query input), the product rule and $D_{ij}(U+H)=(U+H)E_{ij}$ give
\begin{equation}
  S'G=G\big[S_\oplus+(0\oplus0\oplus K)\big],\qquad N'G=G\big[N_\oplus+(0\oplus0\oplus L)\big].
\end{equation}
Hence the range of $G$ and its complement are invariant under $S'$, and the restriction of $S'$ to the complement is positive; therefore $S'\succeq GS_\oplus G^\dagger$. Also $S_\oplus F=FS$ gives $S_\oplus\succeq FSF^\dagger$. Compressing the second identity to the input gives $T^\dagger N'T=N+p\,L$, since $\|t(L+H)\xi\|^2$ on $L$ equals $p\|L\xi\|^2$.
\end{proof}

\begin{lemma}[Mean degree]\label{lem:degree}
$n_\gamma=\langle\gamma,N\gamma\rangle\le qp$ and $n_\eta=\langle\eta,N\eta\rangle\le qp$, without any assumption on the correlations between query inputs.
\end{lemma}
\begin{proof}
The runs defining $\gamma$ and $\eta$ start from fixed inputs, of degree zero. By Lemma~\ref{lem:propagation}, a query maps a vector $\xi$ of norm at most one to $T\xi$ with $\langle T\xi,N'T\xi\rangle=\langle\xi,N\xi\rangle+p\|L\xi\|^2\le\langle\xi,N\xi\rangle+p$. Known operations do not change the mean degree, and the final fixed contraction $P$ does not raise it, since $N$ commutes with $P$ and $\langle P\xi,NP\xi\rangle=\langle\xi,N^{1/2}P^\dagger PN^{1/2}\xi\rangle\le\langle\xi,N\xi\rangle$.
\end{proof}

\subsection{The contractions}

\begin{lemma}\label{lem:contractions}
$\langle a,y\rangle=u$, $\langle a,Ca\rangle=u+n_\gamma/m^2$, $\langle b,Cb\rangle=n_\eta/m^2$ and $\langle b,Ca\rangle=0$, where $C=S/m$.
\end{lemma}
\begin{proof}
For fixed $U$, $(\langle(I\otimes JU)\Phi|\otimes I_E)(I\otimes WU)\Phi=\tfrac1m\sum_i(\langle u_i|J^\dagger\otimes I)W|u_i\rangle$ with $u_i=U|i\rangle$; this trace-like expression does not depend on the orthonormal basis of $L$, so it equals $\gamma$, and $\langle a,y\rangle=\langle\gamma,\gamma\rangle=u$.
For $b=\Phi\otimes\eta$, $S$ acts only on $\eta$: $\langle b,Sb\rangle=\sum_{ij}\langle\Phi|(|i\rangle\langle j|_R\otimes I)|\Phi\rangle\langle\eta,D_{ij}\eta\rangle=\tfrac1m\langle\eta,N\eta\rangle$.
For $a=[(I\otimes JU)\Phi]\otimes\gamma$, the product rule gives two terms. On the first factor, $D_{ij}JU|k\rangle=\delta_{jk}JU|i\rangle$, so $\sum_{ij}|i\rangle\langle j|_R\otimes D_{ij}$ maps $(I\otimes JU)\Phi$ to $m\,(I\otimes JU)\Phi$; this contributes $m\langle a,a\rangle=mu$. The second term contributes $\tfrac1m\sum_{ij}\delta_{ij}\langle\gamma,D_{ij}\gamma\rangle=n_\gamma/m$. Dividing by $m$ gives the stated values.
Finally, the returned legs of $Sa$ lie in $H$ (they are $JU|i\rangle$), while the returned leg of $b$ lies in $L$; $S$ does not act on returned legs, so $\langle b,Ca\rangle=0$.
\end{proof}

\subsection{The case $d=2$}

Use the qubit family $\A_\theta=\mathrm{Ad}_{U_\theta}\circ\Delta_Z$ of Sec.~\ref{sec:exact}, where $\Delta_Z$ dephases in the computational basis and $\mathrm{Ad}_{U_\theta}(X)=U_\theta XU_\theta^\dagger$. This family has Kraus rank exactly two. For $q=0$, the instances $\theta=0$ and $\theta=\pi/2$ give orthogonal ideal outputs on the same input $|0\rangle$, forcing $\varepsilon\ge1/2$. Thus $q\ge1$. Test the protocol at two instances $\theta,\varphi$ with $\Delta=\varphi-\theta$. Dilate each call by $T_\theta=\sum_bU_\theta|b\rangle\langle b|\otimes|b\rangle$. Since a rotation has equal diagonal entries, $T_\theta^\dagger T_\varphi=\cos\Delta\,I$, and peeling the calls from the last one gives $W_\theta^\dagger W_\varphi=(\cos\Delta)^qI$ for the whole purified protocol. The inputs $U_\theta|0\rangle$ and $U_\varphi|1\rangle$ have orthogonal ideal outputs $|0\rangle\langle0|$ and $|1\rangle\langle1|$, and the absolute overlap of their final purifications is $|\cos\Delta|^q|\sin\Delta|$. Splitting this overlap by the measured output label gives $|\cos\Delta|^q|\sin\Delta|\le2\sqrt\varepsilon$.
If $\varepsilon\le1/16$, choose $\sin^2\Delta=8\varepsilon$. Then $(1-8\varepsilon)^q\le1/2$, and Bernoulli's inequality gives $q\ge1/(16\varepsilon)\ge1/(144\varepsilon)$.
If $\varepsilon>1/16$, we already have $q\ge1>1/(144\varepsilon)$.
Hence $q\ge1/(144\,\varepsilon)=d^2/(576\,\varepsilon)$ for all $0<\varepsilon\le1/4$.

\section{The lower bound $\Omega(d^2r/\varepsilon)$}\label{sec:largerank}

The lower bound of Theorem~1 is assembled from two theorems. The first gives the dependence on $\varepsilon$ for small errors; the second extends the absolute constants to all $\varepsilon\le1/4$. Both are for combs, and their constants are shown to exist but are not computed.

\begin{theorem}[Small error]\label{thm:smallerror}
There are absolute constants $\varepsilon_*\in(0,1/8]$ and $c_B>0$ such that $Q(d,r,\varepsilon)\ge c_B\,d^2r/\varepsilon$ for all $d\ge2$, $2\le r\le d^2$ and $0<\varepsilon\le\varepsilon_*$.
\end{theorem}

\begin{theorem}[Fixed error]\label{thm:fixederror}
For every $0<\varepsilon_0<1/2$ there is $c(\varepsilon_0)>0$ such that $Q(d,r,\varepsilon)\ge c(\varepsilon_0)\,d^2r$ for all $d\ge2$, $1\le r\le d^2$ and $0<\varepsilon\le\varepsilon_0$.
\end{theorem}

\begin{proof}[Proof of the lower bound of Theorem~1]
Let $2\le r\le d^2$ and $0<\varepsilon\le1/4$. If $\varepsilon\le\varepsilon_*$, Theorem~\ref{thm:smallerror} applies. If $\varepsilon_*<\varepsilon\le1/4$, Theorem~\ref{thm:fixederror} with $\varepsilon_0=1/4$ gives $Q(d,r,\varepsilon)\ge c(1/4)\,d^2r\ge c(1/4)\,\varepsilon_*\,d^2r/\varepsilon$.
\end{proof}

Theorem~\ref{thm:smallerror} is proved in Sec.~\ref{sec:smallerror}. Theorem~\ref{thm:fixederror} is assembled below from Propositions~\ref{prop:fixedlow}, \ref{prop:fixedmid} and~\ref{prop:fixedhigh}, proved in Secs.~\ref{sec:fixedlow}--\ref{sec:fixedhigh}, and from the following bound for unitary channels.

\begin{lemma}\label{lem:unitarylower}
For $0<\varepsilon<1$, every comb that implements the adjoint within $\varepsilon$ on all unitary channels on $\mathbb C^d$ uses $q\ge(1-\varepsilon)d^2-1$ calls; for $\varepsilon\le\varepsilon_0<1/2$ and $d\ge2$ this is at least $d^2/4$.
\end{lemma}

\begin{proof}
Any $q$-call comb has Haar-average Choi fidelity $F\le(q+1)/d^2$ with the inverse of the unitary~\cite[Theorem 3.7]{ChenYuZhang2025}. For each unitary $U$ let $\pi$ be the pure normalized Choi state of $\mathrm{Ad}_{U^\dagger}$ and $\rho$ that of the simulated channel. Write $F_U=\Tr(\pi\rho)$, so $F=\mathbb E_U F_U$. Feeding the normalized maximally entangled state and measuring $\pi$ gives $1-F_U=\Tr[\pi(\pi-\rho)]\le\tfrac12\|\rho-\pi\|_1\le\varepsilon$. Averaging gives $1-\varepsilon\le F\le(q+1)/d^2$. For $\varepsilon\le\varepsilon_0<1/2$, $(1-\varepsilon)d^2-1\ge d^2/2-1\ge d^2/4$.
\end{proof}

\begin{proof}[Proof of Theorem~\ref{thm:fixederror}]
Fix $\varepsilon_0$; by monotonicity in $\varepsilon$ it suffices to take $\varepsilon=\varepsilon_0$. Every rank cap contains the unitary channels, so Lemma~\ref{lem:unitarylower} gives $Q\ge d^2/4$ in all cases; this settles every case in which $r$ is bounded by a constant depending only on $\varepsilon_0$.
\emph{Low ranks.} Increase $s_0(\varepsilon_0)$ in Proposition~\ref{prop:fixedlow} to at least four if necessary. For $s_0(\varepsilon_0)+4\le r\le d+4$ take $s=r-4$ in that proposition. Then $s_0(\varepsilon_0)\le s\le d$ and $s\ge r/2$, so $Q\ge c\,d^2r$.
\emph{Middle ranks.} For $d+4\le r<d^{3/2}$ and $d\ge d_0(\varepsilon_0)$ take $s=r-4\in[d,d^{3/2})$ in Proposition~\ref{prop:fixedmid}.
\emph{High ranks.} For $d^{3/2}\le r\le d^2$ and $d\ge d_1(\varepsilon_0)$, Proposition~\ref{prop:fixedhigh} applies; its condition $r\ge16d$ holds automatically, since $r\ge d^{3/2}\ge16d$ for $d\ge512^2$.
\emph{Remaining cases.} If $d<\max\{d_0(\varepsilon_0),d_1(\varepsilon_0)\}$, then $r\le d^2$ is bounded by a constant depending only on $\varepsilon_0$, and so is $r$ if $r<s_0(\varepsilon_0)+4$; Lemma~\ref{lem:unitarylower} covers both. Taking the smallest of the constants proves the theorem.
\end{proof}

\subsection{Small error: proof of Theorem~\ref{thm:smallerror}}\label{sec:smallerror}

\begin{proposition}\label{prop:loweps}
There are absolute constants $s_0,c_0,c_1,\varepsilon_*>0$ such that the following holds for all integers $d$ and $s$ with $s_0\le s\le c_0d^2$ and all $0<\varepsilon\le\varepsilon_*$. Every comb with $q$ calls that implements the adjoint within $\varepsilon$ on all unital channels on $\mathbb C^d$ of Kraus rank at most $s+4$ satisfies $q\ge c_1d^2s/\varepsilon$.
\end{proposition}

Throughout this subsection $C,c$ denote absolute constants that may change from line to line, $\|\cdot\|$ is the operator norm or the Euclidean norm, and $\|\cdot\|_F$ the Frobenius norm. Inner products are linear in the second argument.

\subsubsection{Notation}

Let $A=\mathbb C^d$ and $B=\mathbb C^d$ be the input and output of the channel, $E=\mathbb C^s$ an environment, $Y=A\otimes B$ and $N=d^2s$. For an isometry $V:A\to B\otimes E$ write $V_e=(I_B\otimes\langle e|)V$ and
\begin{equation}
  \Phi(X)=\sum_eV_eXV_e^\dagger,\qquad L=\Phi(I),\qquad z_{abe}=(V_e)_{ba}/\sqrt d,\qquad Z_{e,(ab)}=z_{abe}.
\end{equation}
We read $z$ as a unit vector in $Y\otimes E$ and $Z$ as a map $Y\to E$. The matrix $\sigma=Z^\dagger Z$ is the state obtained by applying $\Phi^\dagger$ to half of the normalized maximally entangled state on $B\otimes B$, with the returned system $A$ first and the reference second; it is positive with unit trace. We write $Z_e$ for the $d\times d$ matrix $(Z_e)_{ba}=z_{abe}$, and $Z(c)=\sum_ec_eZ_e$ for $c\in\mathbb C^s$.

Choose traceless Hermitian $d\times d$ matrices $L_u$, $u=1,\dots,d^2-1$, with $\Tr(L_uL_v)=d\,\delta_{uv}$, and let $T_0=I$ and $T_1,\dots,T_{m-1}$, $m=2d^2-1$, be the matrices $L_u$ acting on $A$ and the matrices $L_u$ acting on $B$, tensored with identities. They are orthonormal for $\Tr(\cdot\,\cdot)/N$, and $\sum_\ell T_\ell^2=mI$, because $\{I,L_u\}$ is an orthonormal basis of the $d\times d$ matrices for $\Tr/d$, whose squares sum to $d^2I$. Let
\begin{equation}
  D=[T_0z\ \cdots\ T_{m-1}z],\qquad G=D^\dagger D,\qquad P=I-DG^{-1}D^\dagger
\end{equation}
wherever $G$ is invertible. $P$ projects onto the vectors orthogonal to all $Xz$ with $X$ acting on $A$ or on $B$. We write $P=I-P_1-P_2$, where $P_1$ projects onto $\{Xz: X\text{ acts on }A\}$ and $P_2$ onto $\{(I-P_1)Xz:X\text{ acts on }B\}$. We use the Wirtinger derivatives $\partial_j=\partial/\partial z_j$, $j=(a,b,e)$, and write $(\mathrm{div}\,P)_j=\sum_i\partial_iP_{ij}$.

\subsubsection{Regularity of Haar isometries}

\begin{lemma}\label{lem:regularity}
There are absolute constants $C,c,d_0>0$ such that for $d,s\ge d_0$ and a Haar-random isometry $V$, with probability at least $1-C\mathrm e^{-cd}$,
\begin{equation}
  \|L-I\|\le\frac C{\sqrt s},\qquad\sup_{\|c\|=1}\Big\|\sum_ec_eV_e\Big\|\le C\sqrt{\frac1s+\frac1d},\qquad G\succeq\frac{1}{250}I .
  \label{eq:S-R1}
\end{equation}
\end{lemma}

\begin{proof}
\emph{Gaussian model.} Let $Y_e$, $e=1,\dots,s$, be independent $d\times d$ matrices with independent circular complex Gaussian entries of mean square $1/(ds)$, and $R=\sum_eY_e^\dagger Y_e$, $S=\sum_eY_eY_e^\dagger$. Then $V_e=Y_eR^{-1/2}$ is a Haar isometry, since left multiplication by a unitary on $\mathbb C^{ds}$ preserves the Gaussian law and commutes with the normalization. For a fixed unit vector $x$, $x^\dagger Rx$ and $x^\dagger Sx$ are averages of $ds$ independent exponential variables of mean one. For such a variable $\xi$, $\log\mathbb E\,\mathrm e^{t(\xi-1)}=-t-\log(1-t)\le t^2$ for $|t|\le1/2$, so with $t=\pm u/2$ an average of $n$ of them deviates from one by more than $u\in(0,1]$ with probability at most $2\mathrm e^{-nu^2/4}$. The unit sphere of $\mathbb C^d$ has a net of radius $1/4$ with at most $9^{2d}$ points, and the norm of a Hermitian matrix is at most twice the largest value of $|x^\dagger Hx|$ on such a net. With $u=K/(2\sqrt s)$ and $K$ large, outside an event of probability at most $4\mathrm e^{-cd}$,
\begin{equation}
  \max\{\|R-I\|,\|S-I\|\}\le K/\sqrt s=:a_0 ,
\end{equation}
and we take $d_0$ so large that $a_0\le10^{-4}$. Since $(1+a_0)^{-1}S\preceq L=\sum_eY_eR^{-1}Y_e^\dagger\preceq(1-a_0)^{-1}S$, the first bound follows, and $\delta_L:=\|L-I\|\le10^{-3}$.
For unit vectors $x,y\in\mathbb C^d$ and $c\in\mathbb C^s$, the scalar $\sum_ec_ey^\dagger Y_ex$ is complex Gaussian with mean square $1/(ds)$, so it exceeds $t$ in modulus with probability $\mathrm e^{-dst^2}$. Nets of radius $1/6$ on the three spheres have at most $13^{2(2d+s)}$ points in total, and the supremum over the spheres is at most twice the maximum over the nets. With $t=K\sqrt{(d+s)/(ds)}$ and $\|R^{-1/2}\|\le2$ the second bound follows, outside an event of probability $C\mathrm e^{-c(d+s)}$.

\emph{Cut estimate.} For orthogonal projections $P_A$ on the input and $Q_B$ on the output, of ranks $a,b\ge1$ with $a+b\le d$, we show that simultaneously for all such pairs
\begin{equation}
  w(P_A,Q_B):=\sum_e\|Q_BV_eP_A\|_F^2\le\tfrac38(a+b).
  \label{eq:S-R2}
\end{equation}
Write $w_Y(P,Q)=\sum_e\Tr(QY_ePY_e^\dagger)$ for the bilinear extension of the analogous weight with $Y_e$ in place of $V_e$. For fixed projections, $ds\,w_Y(P_A,Q_B)$ is a sum of $sab$ independent exponential variables of mean one, with mean $sab\le ds(a+b)/4$. The exponential moment bound at $t=1/8$ gives $\Pr\{w_Y>(a+b)/3\}\le\exp\{-0.0065\,ds(a+b)\}$. Take nets of radius $\eta=1/1024$ in operator norm on the isometries $\mathbb C^a\to\mathbb C^d$ and $\mathbb C^b\to\mathbb C^d$, of sizes at most $(1+2/\eta)^{2da}$ and $(1+2/\eta)^{2db}$. For $d_0$ large, a union bound and a geometric sum over $a,b$ show that all pairs of net projections satisfy $w_Y\le(a+b)/3$ outside probability $C\mathrm e^{-cds}$. Every projection is within $2\eta$ in operator norm of a net projection, so the difference has trace norm at most $4a\eta$ or $4b\eta$. For fixed $Q_B$, $w_Y(\cdot,Q_B)$ is a linear functional with positive coefficient matrix $\sum_eY_e^\dagger Q_BY_e\preceq R$, of norm at most $1+a_0$, and similarly on the other side with $S$. Hence $w_Y(P_A,Q_B)\le(a+b)[1/3+4\eta(1+a_0)]$. Finally $w(P_A,Q_B)=w_Y(R^{-1/2}P_AR^{-1/2},Q_B)$, and $\|R^{-1/2}P_AR^{-1/2}-P_A\|_1\le a\|R^{-1/2}-I\|(1+\|R^{-1/2}\|)\le6aa_0$, which adds at most $6aa_0(1+a_0)$. This proves Eq.~\eqref{eq:S-R2}.

\emph{Gram bound.} Fix orthonormal bases $(x_j)$ of the input and $(y_i)$ of the output, and consider the bipartite graph on $2d$ vertices with edge weights $w_{ij}=\sum_e|y_i^\dagger V_ex_j|^2$. Input vertices have degree $\|Vx_j\|^2=1$, output vertices degree $y_i^\dagger Ly_i\in[1-\delta_L,1+\delta_L]$. For a set $T$ of at most $d$ vertices, the weight inside $T$ is at most $3|T|/8$ by Eq.~\eqref{eq:S-R2}, so the weight leaving $T$ is at least $(1-\delta_L-3/4)|T|\ge|T|/5$.
We claim that every real function $h$ on the vertices, with mean $\bar h$, satisfies
\begin{equation}
  \sum_{\{p,l\}}w_{pl}(h_p-h_l)^2\ge\tfrac1{100}\sum_p(h_p-\bar h)^2 .
  \label{eq:S-R3}
\end{equation}
For $g\ge0$ supported on at most $d$ vertices, integrating the cut bound over the level sets $\{g^2>t\}$ gives $\sum w_{pl}|g_p^2-g_l^2|\ge\sum_pg_p^2/5$. By Cauchy--Schwarz the square of the left side is at most $\sum w_{pl}(g_p-g_l)^2\cdot\sum w_{pl}(g_p+g_l)^2$, and the second factor is at most $4\sum_pg_p^2$ since all degrees are below two. Hence $\sum w_{pl}(g_p-g_l)^2\ge\sum_pg_p^2/100$. Apply this to the positive and negative parts of $h-\mu$, with $\mu$ a median, whose supports have at most $d$ vertices each; their squared differences on each edge sum to at most the squared difference of $h$. Since the mean minimizes the squared deviation, Eq.~\eqref{eq:S-R3} follows.
Now let $t$ be real and $X_A,X_B$ traceless Hermitian, take $(x_j)$ and $(y_i)$ to be eigenbases of $X_A^T$ and $X_B$, respectively, and set $h$ equal to $t$ plus the eigenvalue of $X_A^T$ on input vertices and to minus the eigenvalue of $X_B$ on output vertices. Then $\bar h=t/2$, and Eq.~\eqref{eq:S-R3} gives
\begin{equation}
  \sum_e\big\|tZ_e+Z_eX_A^T+X_BZ_e\big\|_F^2\ge\tfrac1{100}\big(t^2/2+\tfrac1d\Tr X_A^2+\tfrac1d\Tr X_B^2\big).
\end{equation}
The left side is the quadratic form of $G$ on real coefficient vectors, so $\mathrm{Re}\,G\succeq I/200$. The input-input and input-output entries of $G$ are real, because $\sum_eV_e^\dagger V_e=I$ and the two one-sided actions commute. On output combinations $X'$ the quadratic form of $G$ differs from that of the identity by $\tfrac1d\Tr[(L-I)X'^\dagger X']$, of modulus at most $\delta_L\,\tfrac1d\Tr X'^\dagger X'$. Hence $\|\mathrm{Im}\,G\|\le\delta_L$ and $G\succeq(1/200-1/1000)I$. A union bound over the three events completes the proof.
\end{proof}

\subsubsection{A divergence identity and integration by parts}

\begin{lemma}\label{lem:divergence}
Wherever $G$ is invertible, with $H_0=G^{-1}$, $K_0=\sum_{\ell,t}(H_0)_{\ell t}T_tT_\ell$ and $e_0$ the first unit vector of $\mathbb C^m$,
\begin{equation}
  \mathrm{div}\,P=z^\dagger K_0(I-P)-N\sum_t(H_0)_{0t}\,z^\dagger T_t ,
  \label{eq:S-D3}
\end{equation}
equivalently $(\mathrm{div}\,P)^\dagger=-Nz+Nu$ with $u=D\beta$ and $\beta=N^{-1}H_0D^\dagger K_0z+(I-H_0)e_0$.
\end{lemma}

\begin{proof}
Since $\partial_iG_{\ell t}=(z^\dagger T_\ell T_t)_i$ and $\partial_iH_0=-H_0(\partial_iG)H_0$, and since $D^\dagger$ is antiholomorphic,
\begin{equation}
  \mathrm{div}\,P=-\sum_{\ell,t}\Tr(T_\ell)(H_0)_{\ell t}\,z^\dagger T_t+\sum_{\ell,t,c,l}(H_0)_{\ell c}(H_0)_{lt}\,(z^\dagger T_cT_lT_\ell z)\,z^\dagger T_t .
\end{equation}
The first term is the last term of Eq.~\eqref{eq:S-D3}, because $\Tr T_\ell=N\delta_{\ell0}$. Exchanging $T_lT_\ell$ to $T_\ell T_l$ in the second term gives $z^\dagger K_0DH_0D^\dagger=z^\dagger K_0(I-P)$. The difference vanishes: the span of the $T_\ell$ is closed under commutators, $[T_l,T_\ell]=\sum_fC_{l\ell}^fT_f$, so $\sum_{\ell,c}(H_0)_{\ell c}z^\dagger T_c[T_l,T_\ell]z=\sum_{\ell,c,f}(H_0)_{\ell c}G_{cf}C_{l\ell}^f=\sum_\ell C_{l\ell}^\ell$, and $C_{l\ell}^\ell=\Tr(T_\ell[T_l,T_\ell])/N=0$. Taking adjoints and using $De_0=z$ gives the second form.
\end{proof}

Let $\mu$ be the Haar measure on isometries, pushed to the coordinates $z$. For smooth functions $b_j$ with compact support in the set where $G$ is invertible,
\begin{equation}
  \int\sum_j(\mathrm{div}\,P)_j\,b_j\,d\mu=-\int\sum_{i,j}P_{ij}\,\partial_ib_j\,d\mu .
  \label{eq:S-D4}
\end{equation}
Indeed, the isometries are the common zeros of the real functions $F_\ell(z)=z^\dagger T_\ell z-\delta_{\ell0}$ with $T_\ell$ the identity or acting on $A$; these constraints are regular there because the vectors $T_\ell z$ are orthonormal. By the coarea formula and the transitivity of the left action of $U(ds)$, $\mu$ is the normalized flat volume times $\prod_\ell\delta(F_\ell)$. Replace the delta functions by smooth approximate identities and integrate by parts in the ambient space; every term in which a derivative falls on a kernel contains $\sum_i(\partial_iF_\ell)P_{ij}=(z^\dagger T_\ell P)_j=0$. The limit gives Eq.~\eqref{eq:S-D4}.

We need a version in which functions of $L$ are frozen. Near the support of the cutoff below, let $x_A$ be real coordinates of $V^\dagger V-I$ and $x_B$ real coordinates of $L-\tfrac{\Tr L}dI$. Their real gradients are, after an invertible linear change, the vectors $T_\ell z$; since $G$ is invertible they are linearly independent and can be completed to local real coordinates $(x_A,x_B,y)$ of $\mathbb C^N$, with flat volume $J\,dx_A\,dx_B\,dy$. By the representation of $\mu$ above, $\mu$ restricted to $x_A=0$ is proportional to $J(0,x_B,y)\,dx_B\,dy$, and since $\Tr L=d$ on isometries, fixing $x_B$ fixes $L$. The vector fields $X_{ie}=\sum_jP_{j,ie}\partial_j$ annihilate $x_A$ and $x_B$, because $z^\dagger T_\ell P=0$ for every $\ell$, so their divergence is $J^{-1}\sum_\nu\partial_{y_\nu}(J\,X_{ie}y_\nu)$. Integrating by parts in $y$ on each fibre, gluing with a smooth partition of unity and integrating over $x_B$ shows that Eq.~\eqref{eq:S-D4} holds also when the $b_j$ contain measurable functions of $L$, which are treated as constants in the contracted derivatives, provided the resulting integrands are integrable. Derivatives of a cutoff function must be kept on the right-hand side.

\subsubsection{Cutoff}

Besides Eq.~\eqref{eq:S-R1} we use
\begin{equation}
  \frac csI_E\preceq ZZ^\dagger\preceq\frac CsI_E .
  \label{eq:S-ZZ}
\end{equation}
In the Gaussian model, for a fixed unit $c\in\mathbb C^s$ the quantity $\frac sd\|\sum_ec_eY_e\|_F^2$ is an average of $d^2$ independent exponential variables of mean one, which deviates from one by more than $1/4$ with probability at most $2\mathrm e^{-d^2/64}$. A net of radius $1/4$ on the unit sphere of $\mathbb C^s$ has at most $9^{2s}$ points, so for $s\le c_0d^2$ with $c_0$ small all such quantities lie in $[1/2,3/2]$ outside probability $2\cdot9^{2s}\mathrm e^{-d^2/64}$. Since $c^\dagger ZZ^\dagger c=\frac1d\|\sum_e\bar c_eV_e\|_F^2$ and $V_e=Y_eR^{-1/2}$, Eq.~\eqref{eq:S-ZZ} follows; the factor $R^{-1/2}$ changes only constants. With $c_0$ small and $s_0$ large, Eqs.~\eqref{eq:S-R1} and~\eqref{eq:S-ZZ} hold together with probability at least $0.8$.

Let $0\le\chi\le1$ be a smooth function of $V$ that is invariant under $V\mapsto VU$ for unitaries $U$ on the input, equals one where Eqs.~\eqref{eq:S-R1} and~\eqref{eq:S-ZZ} hold, vanishes where they fail with the constants relaxed by a fixed factor, and has $\|\nabla\chi\|\le C\sqrt{ds}$, gradients being taken in the real coordinates of $z$. Such a function is a product of piecewise linear cutoffs in $\sqrt{\lambda_{\min}(L)}$, $\sqrt{\lambda_{\max}(L)}$, the supremum in Eq.~\eqref{eq:S-R1}, the smallest singular value of $D$, and the largest and smallest singular values of $Z$, whose Lipschitz constants in $z$ are at most $C\sqrt d$, smoothed by convolution with a radial kernel; all these quantities are invariant under input unitaries. We write $\mathbb E$ for the Haar average weighted by $\chi^2$ and normalized, and $\|k\|_2=(\mathbb E\|k\|^2)^{1/2}$. On the support of $\chi$ the bounds hold with relaxed constants, which we still call $c,C$.

\subsubsection{The hard instances}

On the support of $\chi$ let
\begin{equation}
  \A=\tfrac12(\Phi+\Psi_L),
\end{equation}
where $\Psi_L$ is a channel, depending only on $L$, with $\Psi_L(I)=2I-L$ and Kraus rank at most four. With $d_0$ large the eigenvalues $\lambda_i$ of $2I-L$ lie in $[1/2,3/2]$ and sum to $d$. Partition $[0,d]$ once into unit intervals and once into consecutive intervals of lengths $\lambda_i$, and join two intervals of different partitions by an edge weighted by the length of their overlap, if positive. The weights sum to one at each unit interval and to $\lambda_i$ at the $i$th interval. Every vertex has degree at most three: an interval that overlaps four intervals of the other partition is longer than the two middle ones together, which is impossible for lengths in $[1/2,3/2]$ against $1$ and for $1$ against lengths in $[1/2,3/2]$. Adding multiple edges gives a four-regular bipartite multigraph, which by Hall's theorem splits into four perfect matchings; this splits the original edges into four matchings. Each matching defines a Kraus operator that sends the $j$th input basis vector to the square root of the edge weight times the $i$th eigenvector of $L$, for each edge $(j,i)$ in the matching. These four operators satisfy $\sum K^\dagger K=I$ and $\sum KK^\dagger=2I-L$, and the choice can be made measurably. Thus $\A$ is a unital channel of Kraus rank at most $s+4$ for every $V$ in the support of $\chi$.

Give the protocol $L$ for free, which can only help it. A call to $\A$ is simulated by a coin flip and either a call to $\Phi$ or an application of the known channel $\Psi_L$ followed by a call to $\Phi$ on a fixed input; thus the protocol makes exactly $q$ calls to $\Phi$. Feed the data and a reference in the normalized maximally entangled state on $B\otimes B$, purify all known operations and the coins, and keep the $q$ environments of the Stinespring isometry $V$ of $\Phi$. The output is a unit vector $f\in Y\otimes\mathcal K$, where $\mathcal K$ collects all other registers. With the coefficients that depend on $L$ frozen, $f$ is a homogeneous holomorphic polynomial of degree $q$ in $z$, because every call inserts $V$ once; this allows arbitrary entanglement between the inputs of different calls and the memory.

Let $\rho=\Tr_{\mathcal K}|f\rangle\langle f|$, let $\tau_L$ be the state obtained by applying $\Psi_L^\dagger$ to half of the normalized maximally entangled state, and let $W_L$ be its support projection, of rank at most four. The ideal output is $(\sigma+\tau_L)/2$, so the error guarantee gives $\tfrac12\|\rho-(\sigma+\tau_L)/2\|_1\le\varepsilon$. Let $g=Zf\in E\otimes\mathcal K$. Then, for $\varepsilon\le1/8$,
\begin{equation}
  \frac b s\le\|g\|^2=\Tr(\rho\sigma)\le\frac Cs,\qquad b=\frac1{16}.
  \label{eq:S-gnorm}
\end{equation}
Indeed $\sigma$ has rank at most $s$, so its spectral projection onto eigenvalues at least $1/(4s)$ carries at least $3/4$ of its trace, the ideal state assigns this projection probability at least $3/8$, and $\rho$ assigns it at least $3/8-\varepsilon\ge1/4$; the upper bound is Eq.~\eqref{eq:S-ZZ}. Moreover, for every orthogonal projection $\Pi$ that annihilates the supports of $\sigma$ and $\tau_L$, possibly depending on the instance,
\begin{equation}
  \|\Pi f\|^2=\Tr(\Pi\rho)\le\varepsilon .
  \label{eq:S-outside}
\end{equation}

\subsubsection{Integration by parts for the output}

For a matrix $F$ on $Y\otimes E$ define $(\delta_Fg)_i=\sum_{e,j}F_{j,ie}\,\partial_jg_e$, with coefficients depending on $L$ frozen, and let
\begin{equation}
  h=\delta_{I-P_1}g,\qquad H=\|h\|_2,\qquad B_q=d^2+d\sqrt{q/s}.
\end{equation}

\begin{lemma}\label{lem:ibp}
For the test vectors $k\in Y\otimes\mathcal K$ used below,
\begin{equation}
  \mathbb E\langle k,h\rangle=N\,\mathbb E\langle Zk,g\rangle-\mathbb E\sum_{j,i,e}P_{j,ie}\,(\partial_jk_i^\dagger)\,g_e+\mathcal E(k),\qquad|\mathcal E(k)|\le C\,B_q\,\|k\|_2 .
  \label{eq:S-ibp}
\end{equation}
\end{lemma}

\begin{proof}
Write $h=\delta_Pg+\delta_{P_2}g$.

\emph{The part $\delta_Pg$.} Apply Eq.~\eqref{eq:S-D4} with $b_{ie}=\chi^2k_i^\dagger g_e$ and Lemma~\ref{lem:divergence}. The term $-N\bar z$ of the divergence gives $N\,\mathbb E\langle Zk,g\rangle$, because $\sum_{i,e}\bar z_{ie}k_i^\dagger g_e=\langle Zk,g\rangle$. The term $N\bar u$ gives $-N\,\mathbb E\langle Z_uk,g\rangle$, where $(Z_u)_{e,i}=u_{ie}$. We bound it. By Eq.~\eqref{eq:S-R1}, $\|H_0\|\le C$, and since $\|K_0\|\le m\|H_0\|$, $\|H_0D^\dagger\|^2=\|H_0\|$ and $\|(G-I)e_0\|=\|L-I\|_F/\sqrt d\le C/\sqrt s$, we have $\|\beta\|\le C/\sqrt s$. So $u=(D_A\otimes I+I\otimes D_B)z$ with $\|D_A\|_F^2+\|D_B\|_F^2=d\|\beta\|^2\le Cd/s$, and for a unit $c\in\mathbb C^s$, $\|Z_u^\dagger c\|\le(\|D_A\|_F+\|D_B\|_F)\|Z(\bar c)\|$. Since $\|Z(c)\|\le d^{-1/2}C\sqrt{1/s+1/d}$ by Eq.~\eqref{eq:S-R1}, $\|Z_u\|\le C(1/s+1/\sqrt{ds})$, and with Eq.~\eqref{eq:S-gnorm}, $N\|Z_u\|\|g\|\le Cd^2$. The derivatives of $\chi^2$ contribute at most $C\|k\|_2\sup\|\nabla\chi\|\|g\|\le C\sqrt d\,\|k\|_2$, by Cauchy--Schwarz. The remaining term of Eq.~\eqref{eq:S-D4} is the second term of Eq.~\eqref{eq:S-ibp}, since $g$ is holomorphic.

\emph{The part $\delta_{P_2}g$.} Let the $B_t$ form a basis of the traceless Hermitian matrices on $B$, orthonormal for the ordinary trace, and $v_t=(I-P_1)B_tz$, so that $P_2=\sum_{t,t'}v_t(\Gamma^{-1})_{tt'}v_{t'}^\dagger$ with $\Gamma$ the Gram matrix of the $v_t$. By the Schur complement of $G\succeq cI$, $\|\Gamma^{-1}\|\le Cd$. For every vector $k$,
\begin{equation}
  \sum_{t,e}\Big\|\sum_i(v_t)_{ie}k_i\Big\|^2\le C\|k\|^2/d .
  \label{eq:S-five}
\end{equation}
To see this, bound the sums with $v_t$ replaced by $B_tz$ and $P_1B_tz$ separately. For $B_tz$, extend the traceless basis to a full Hilbert--Schmidt orthonormal basis and change to matrix units on $B$. The resulting sum is $\|k\|^2/d$ since the marginal of $zz^\dagger$ on $A$ is $I/d$. For matrix units on $A$ the analogous sum is at most $C\|k\|^2/d$ since the other marginal is $L/d$. Thus for the orthonormal family $T_\ell z$ with $T_\ell$ acting on $A$ (including $T_0$), the sum is at most $C\|k\|^2$ by the $\sqrt d$ rescaling of the matrix basis. The coefficients of $P_1B_tz$ in this family form a matrix of norm at most $C/\sqrt d$, since the Gram matrix of the $B_tz$ has norm at most $\|L\|/d$. This gives Eq.~\eqref{eq:S-five} by the triangle inequality.
Next, $\sqrt d\,v_t$ corresponds to the perturbation $\dot V_t=(I-VV^\dagger)(B_t\otimes I_E)V$ of the isometry, with $V^\dagger\dot V_t=0$ and $\sum_t\dot V_t^\dagger\dot V_t\preceq dI$. The directional derivative $\partial_{v_t}f$ is a sum over the $q$ calls of terms in which $\dot V_t$ replaces $V$ at one call. Terms from different calls are orthogonal: in their inner product, after cancelling the common later operations, the later of the two calls contributes $V^\dagger\dot V_t$ or its adjoint. Each call acts on a normalized state, so $\sum_t\|\partial_{v_t}f\|^2\le dq$. With the product rule, Eq.~\eqref{eq:S-five} and $\|Z\|^2\le C/s$, $\sum_t\|\partial_{v_t}g\|^2\le C(1/d+dq/s)$. Expanding $P_2$ and using Cauchy--Schwarz,
\begin{equation}
  |\langle k,\delta_{P_2}g\rangle|\le Cd\,(C/d)^{1/2}\|k\|\,(C/d+Cdq/s)^{1/2}\le C(1+d\sqrt{q/s})\|k\| .
\end{equation}
Taking expectations completes the proof.
\end{proof}

\subsubsection{The size of $h$}

Let $\mathcal L_{ak}=\sum_{b,e}z_{kbe}\,\partial_{z_{abe}}$, the derivative along the input matrix unit $E_{ak}$. The vectors $E_{ka}z$ are orthogonal with norm $d^{-1/2}$, so $P_1=d\sum_{k,a}(E_{ka}z)(E_{ka}z)^\dagger$ and
\begin{equation}
  h_{ab}=\sum_e\partial_{z_{abe}}g_e-d\sum_{k,u}\bar z_{kbu}\,\mathcal L_{ak}g_u .
  \label{eq:S-hform}
\end{equation}
This holds on the isometries; we use the right-hand side as the extension of $h$ off them. The derivatives of $h^\dagger$ in Eq.~\eqref{eq:S-ibp} are along the fibres of the previous subsection, so they do not depend on the extension.

\begin{lemma}\label{lem:hsize}
$H\le C(d^2+d\sqrt{q/s})$.
\end{lemma}

\begin{proof}
Take $k=h$ in Eq.~\eqref{eq:S-ibp}. Since $g$ is holomorphic, the derivative acts only on the factors $z_{kbu}$ in the adjoint of the second term of Eq.~\eqref{eq:S-hform}. The sum in Eq.~\eqref{eq:S-ibp}, before the minus sign, equals $-S$ with
\begin{equation}
  S=d\,\mathbb E\sum_{a,k,u,e}\big\langle\mathcal L_{ak}g_u,\,(R_{ue})_{ka}\,g_e\big\rangle,\qquad(R_{ue})_{ka}=\sum_bP_{kbu,abe}.
\end{equation}
The block matrix $R=[R_{ue}]_{u,e}$ is the partial trace of $P$ over $B$, so $0\preceq R\preceq dI$. We show $0\le S\le d^2(q+1)\,\mathbb E\|g\|^2$.
Fix $V$ and average over $VU$ with $U$ Haar on $U(d)$; this changes neither $\mathbb E$ nor $L$. Write $F_e(U)=g_e(VU)$, a homogeneous holomorphic polynomial of degree $n=q+1$ in the entries of $U$ with values in $\mathcal K$, and let $\mathcal P_n$ be the space of such scalar polynomials on $U(d)$ with the Haar inner product. For a matrix $M$ let $[\mathsf T(M)F](U)=\tfrac{d}{dt}F(\mathrm e^{tM}U)|_{t=0}$, defined for anti-Hermitian $M$ and extended complex-linearly; then $\mathsf T(M)^\dagger=\mathsf T(M^\dagger)$. The map $\Gamma(M)=\mathsf T(M^T)$ is completely positive with $\Gamma(I)=nI$: the map that sends $|i_1\dots i_n\rangle|j_1\dots j_n\rangle$ to $\prod_\ell U_{i_\ell j_\ell}$ intertwines $S_0^{\otimes n}\otimes I$ with $F(U)\mapsto F(S_0^TU)$ and is onto, so its polar factor identifies $\mathcal P_n$ with an invariant subspace of the tensor representation, and $\Gamma(M)$ is the compression of $\sum_\ell M^{(\ell)}$, with $M$ acting on the $\ell$th factor.
Under $V\mapsto VU$ the coordinates transform as $z\mapsto(U^T\otimes I)z$, so $R_{ue}(VU)=U^TR_{ue}(V)\bar U$ and $(\mathcal L_{ak}g_u)(VU)=[\mathsf T(UE_{ka}U^\dagger)F_u](U)$. Hence, for fixed $u,e$,
\begin{equation}
  \sum_{a,k}\big\langle[\mathsf T(UE_{ka}U^\dagger)F_u](U),(U^TR_{ue}(V)\bar U)_{ka}F_e(U)\big\rangle=\big\langle[\mathsf T(\overline{R_{ue}(V)})F_u](U),F_e(U)\big\rangle ,
\end{equation}
because $U\,\overline{U^TR\bar U}\,U^\dagger=\bar R$. Integrating over $U$ and taking the adjoint of $\mathsf T$ gives $\langle F_u,\Gamma(R_{ue}(V))F_e\rangle$. Complete positivity and $0\preceq R\preceq dI$ give $0\preceq[\Gamma(R_{ue}(V))]_{u,e}\preceq dnI$, and multiplying by $d$ and averaging over $V$ proves the claim.
Finally $|\mathbb E\langle Zh,g\rangle|\le CH/s$ by Eqs.~\eqref{eq:S-ZZ} and~\eqref{eq:S-gnorm}, so Eq.~\eqref{eq:S-ibp} gives $H^2\le Cd^2H+CB_qH+Cd^2(q+1)/s$, hence the lemma.
\end{proof}

\subsubsection{Testing outside the ideal support}

Let $Q=I_Y-W_L$ and $M=ZQZ^\dagger$. Fix a small absolute constant $\kappa>0$ and a smooth cutoff $0\le\eta\le1$, a function of $\|ZW_L\|_F^2$, equal to one when $\|ZW_L\|_F\le\kappa/(2\sqrt s)$ and to zero when $\|ZW_L\|_F\ge\kappa/\sqrt s$; with $W_L$ frozen, $\|\nabla\eta\|\le C\sqrt s/\kappa$. Averaging over input unitaries sends $\sigma$ to $I_A/d\otimes L^T/d$, so $\mathbb E\|ZW_L\|_F^2=\mathbb E\Tr(W_L\sigma)\le4C/d^2$, and for $c_0$ small Markov's inequality gives $\mathbb E\eta^2\ge1/2$. On the support of $\eta$,
\begin{equation}
  \frac c{2s}I\preceq M\preceq\frac CsI,\qquad\|ZQf-g\|\le\kappa/\sqrt s ,
\end{equation}
and we define the orthogonal projection
\begin{equation}
  \Pi=Q-QZ^\dagger M^{-1}ZQ
\end{equation}
onto $\ker W_L\cap\ker Z$. Then $Z\Pi=0$, $\mathrm{rank}(I-\Pi)\le s+4$, and $\|\Pi f\|\le\sqrt\varepsilon$ by Eq.~\eqref{eq:S-outside}.

Take $k=\eta^2\Pi f$ in Eq.~\eqref{eq:S-ibp}, extended by zero. Then $Zk=0$ and $\|k\|_2\le\sqrt\varepsilon$, so by Lemma~\ref{lem:hsize}, $|\mathbb E\langle k,h\rangle|\le CB_q\sqrt\varepsilon$. Derivatives falling on $\eta^2$ cost at most $C\sqrt\varepsilon\sqrt s\|g\|/\kappa\le C\sqrt\varepsilon/\kappa$, since $\|P\|\le1$. With $W_L$ frozen, $\partial_j\Pi=-QZ^\dagger M^{-1}(\partial_jZ)\Pi$, and the derivative of $f^\dagger$ vanishes. The remaining part of the derivative term in Eq.~\eqref{eq:S-ibp} is therefore
\begin{equation}
  \mathbb E\,\eta^2\big\langle ZQf,\,M^{-1}R_\Pi\,g\big\rangle,\qquad R_\Pi=\Tr_Y\big[(\Pi^T\otimes I_E)P\big].
\end{equation}
For a positive operator, the partial trace weighted by a projection equals the partial trace of its compression by that projection, and is at most the unweighted partial trace. Hence
\begin{equation}
  0\preceq d^2I_E-R_\Pi\preceq(s+4)I_E+\Tr_Y(I-P),\qquad\Tr_Y(I-P)\preceq C\Tr_Y(DD^\dagger)=CmZZ^\dagger\preceq\frac{Cd^2}sI_E .
\end{equation}
Write $R_\Pi=d^2I_E-\Delta_R$. Pointwise on the support of $\eta$,
\begin{equation}
  \mathrm{Re}\,\langle ZQf,M^{-1}R_\Pi g\rangle\ge d^2\,\frac sC\|g\|^2-C\kappa d^2-C\Big(s+4+\frac{d^2}s\Big)\ge c'd^2 .
\end{equation}
Here replacing $ZQf$ by $g$ in the main term costs at most $d^2(\kappa/\sqrt s)\|M^{-1}\|\|g\|\le C\kappa d^2$, and in the remainder $\|ZQf\|\|M^{-1}\|\|g\|\le C$. We first choose $\kappa$ small to absorb the second term, then $s_0$ large and $c_0$ small so that the third term is below a quarter of the first, keeping $\mathbb E\eta^2\ge1/2$; none of these choices depends on $\varepsilon,d,s,q$.

\begin{proof}[Proof of Proposition~\ref{prop:loweps}]
By the last display the real part of the derivative term is at least $c'd^2/2$, while all other terms of Eq.~\eqref{eq:S-ibp} for $k=\eta^2\Pi f$ are at most $C\sqrt\varepsilon\,B_q+C\sqrt\varepsilon/\kappa$ in modulus. Hence $c''d^2\le C\sqrt\varepsilon\,(d^2+d\sqrt{q/s})$. For $\varepsilon\le\varepsilon_*$ with $\varepsilon_*\le1/8$ small, the term $C\sqrt\varepsilon d^2$ is at most $c''d^2/2$, and squaring gives $q\ge c_1d^2s/\varepsilon$.
\end{proof}

\begin{proof}[Proof of Theorem~\ref{thm:smallerror}]
Take $s_0\ge d_0$ and $s_0\ge c_0d_0^2$, so that $s_0\le s\le c_0d^2$ implies $d,s\ge d_0$. Let $2\le r\le d^2$ and $r_0=\max\{8,s_0+4,\lceil2s_0/c_0\rceil\}$. If $d\ge d_0$ and $r\ge r_0$, put $s=\min\{r-4,\lfloor c_0d^2\rfloor\}$. Then $s+4\le r$, $s\ge s_0$ because $c_0d^2\ge c_0r\ge2s_0$, and $s\ge c_0r/2$; Proposition~\ref{prop:loweps} gives $q\ge c_1c_0d^2r/(2\varepsilon)$. Otherwise $r\le\max\{d_0^2,r_0\}$, and Proposition~\ref{prop:ranktwo} with monotonicity in $r$ gives $q\ge d^2/(576\varepsilon)\ge d^2r/(576\max\{d_0^2,r_0\}\varepsilon)$.
\end{proof}

\subsection{Fixed error, rank at most $d+4$}\label{sec:fixedlow}

\begin{proposition}\label{prop:fixedlow}
For every $0<\varepsilon<1/2$ there are $s_0(\varepsilon)$ and $c_\varepsilon>0$ such that for all integers $d\ge s\ge s_0(\varepsilon)$, every comb with $q$ calls that implements the adjoint within $\varepsilon$ on all unital channels on $\mathbb C^d$ of Kraus rank at most $s+4$ satisfies $q\ge c_\varepsilon d^2s$.
\end{proposition}

We keep the notation of Sec.~\ref{sec:smallerror}: $A,B,E$, $Y=A\otimes B$, $N=d^2s$, $V$, $V_e$, $\Phi$, $L$, $z$, $Z$, $\sigma$, $G$ and $P=I-P_1-P_2$. Constants $C,c$ are absolute unless their dependence on $\varepsilon$ is indicated.

\subsubsection{Random channel and access}

By Lemma~\ref{lem:regularity}, and since $s\le d$, on a set of Haar probability at least $0.9$,
\begin{equation}
  \|L-I\|\le C/\sqrt s,\qquad\sup_{\|c\|=1}\Big\|\sum_ec_eV_e\Big\|\le C/\sqrt s,\qquad G\succeq cI .
  \label{eq:S-low1}
\end{equation}
Let $0\le\chi\le1$ equal one on this set, be supported where the bounds hold with relaxed constants, be invariant under input unitaries, and have $\|\nabla\chi\|\le C\sqrt{ds}$; it is obtained by smoothing, as in Sec.~\ref{sec:smallerror}, a product of piecewise linear cutoffs of $\sqrt{\lambda_{\min}(L)}$, $\sqrt{\lambda_{\max}(L)}$, the supremum in Eq.~\eqref{eq:S-low1} and the smallest singular value of the matrix with columns $T_\ell z$, whose Lipschitz constants are at most $1+2\sqrt d$. $\mathbb E$ denotes the Haar average weighted by $\chi^2$ and normalized.

Let $p=(1+\varepsilon)/2$ and
\begin{equation}
  \A=p\,\Phi+(1-p)\,\Psi_L,\qquad\Psi_L(I)=(I-pL)/(1-p) .
\end{equation}
For $s$ large the eigenvalues of $(I-pL)/(1-p)$ lie in $[1/2,3/2]$ and sum to $d$, so the construction of Sec.~\ref{sec:smallerror} gives a channel $\Psi_L$ of Kraus rank at most four that depends only on $L$. Thus $\A$ is unital of Kraus rank at most $s+4$ for every instance.

The protocol is given $L$ for free and simulated with exactly $q$ calls to $\Phi$, by coin flips and dummy calls, including all memory and the reference. For the normalized maximally entangled input, with the returned system first, the ideal output contains $\sigma=\sum_e\bar z_ez_e^T$ with weight $p$, where $z_e\in A\otimes B$ has coordinates $(z_e)_{ab}=z_{abe}$. This state has rank at most $s$ and $\|\sigma\|\le C/s$ by Eq.~\eqref{eq:S-low1}. Let $a=(p-\varepsilon)/(2p)$. The spectral projection of $\sigma$ onto eigenvalues at least $a/s$ carries probability at least $1-a$ in $\sigma$, so the actual output $\rho$ gives it probability at least $p(1-a)-\varepsilon$, and
\begin{equation}
  s\Tr(\rho\sigma)\ge a(p-\varepsilon)/2=:b_\varepsilon>0 .
  \label{eq:S-low2}
\end{equation}

\subsubsection{Coefficient tensors and two swap sums}

With $L$ fixed, purify all known operations and keep the $q$ inaccessible environments $E_1,\dots,E_q$ and a final ancilla $\mathcal K$. The actual amplitude $f$ is a unit vector in $Y\otimes\mathcal K\otimes E^{\otimes q}$. In general, for a coefficient tensor $h$ with entries $h_{i;j_1\dots j_q}$, where $i$ and the $j_v$ range over pairs of coordinates of $Y=A\otimes B$ and $\mathcal K$ is suppressed, write
\begin{equation}
  h_i(z)_{e_1\dots e_q}=\sum_{j_1,\dots,j_q}h_{i;j_1\dots j_q}\prod_{v=1}^qz_{j_ve_v},\qquad(Zh)_e=\sum_{i\in Y}z_{ie}\,h_i(z) .
\end{equation}
We use the same letter for the coefficients and for the vector obtained by substitution; the coefficients may depend on $L$. The amplitude $f$ has this form, with all factors $\sqrt d$ absorbed in the coefficients, for every adaptive protocol, because each call inserts $V$ once and the environments are never processed. Let $g=Zf$; then $\|g\|^2=\Tr(\rho\sigma)$. We call $Y_v=A_vB_v$ the leg of the coefficient tensor that belongs to the $v$th call.

Derivatives of polynomials keep the coefficients fixed. Define $w$ by
\begin{equation}
  w_i(z)=\sum_e\partial_{z_{ie}}g_e=\Big[\Big(sI+\sum_vF_{Y,Y_v}\Big)f\Big]_i(z),\qquad Zw=\Big(sI+\sum_vF_{E,E_v}\Big)g ,
  \label{eq:S-low3}
\end{equation}
where $F$ swaps the two indicated factors. The first identity comes from differentiating the extra factor $z_{ie}$ and from differentiating each call; the second holds because exchanging a full pair of coordinates together with its environment is a relabeling.

Let $J_A=\sum_vF_{A,A_v}$, acting on coefficients, and $\mathcal D=(N+d^2)I+dJ_A$. We use the following facts on the symmetric group~\cite{OkounkovVershik1996}: on $(\mathbb C^k)^{\otimes(n+1)}$, the sum of the transpositions of one fixed factor with the other $n$ factors acts on each component of Young shape $\lambda$, with $\lambda$ of length at most $k$, with eigenvalues equal to the contents $c-r$ of the boxes $(r,c)$ that can be removed from $\lambda$. Since the row of a box is at most $k$, $J_A\succeq-(d-1)I$, hence $\mathcal D\succeq NI$. The same holds for the inner product
\begin{equation}
  \langle h,k\rangle_M=\mathbb E\langle h(z),k(z)\rangle ,
\end{equation}
which equals $\mathbb E\langle h,Mk\rangle$ on coefficients, where $M=M(L)$ is the positive semidefinite Gram matrix conditional on $L$ and acts only on the legs $Y_v$. Conditioned on $L$, invariance under input unitaries makes $M$ commute with $U^{\otimes q}$ on the input legs $A_v$, hence, after differentiation, with every sum $\sum_v(|k\rangle\langle i|)_{A_v}$, and expanding $F_{A,A_v}=\sum_{i,k}|i\rangle\langle k|_A\otimes|k\rangle\langle i|_{A_v}$ shows that $J_A$ commutes with $M$. Thus $\mathcal D$ is self-adjoint for $\langle\cdot,\cdot\rangle_M$ with $\langle h,\mathcal Dh\rangle_M\ge N\|h\|_M^2$, where $\|h\|_M^2=\langle h,h\rangle_M$ is allowed to be a seminorm.

\subsubsection{Horizontal integration by parts}

\begin{lemma}\label{lem:lowibp}
For every measurable coefficient tensor $h=h(L)$ with $\|h\|_M<\infty$,
\begin{equation}
  \big|\langle h,w\rangle_M-\mathbb E\langle Z(\mathcal Dh),g\rangle\big|\le B_q\|h\|_M,\qquad B_q=C\big(d^2/\sqrt s+d\sqrt{q/s}+d\big).
  \label{eq:S-low4}
\end{equation}
\end{lemma}

\begin{proof}
Write $\langle h,w\rangle_M=\mathbb E\langle h,\delta_Ig\rangle$ with $\delta_F$ as in Sec.~\ref{sec:smallerror}, and split $I=P+P_1+P_2$.

\emph{The part $P$.} The derivatives $\sum_jP_{j,ie}\partial_j$ preserve both marginals and do not act on the antiholomorphic $\bar h$. By the fibrewise integration by parts of Sec.~\ref{sec:smallerror} and Lemma~\ref{lem:divergence}, this part equals $N\,\mathbb E\langle Zh,g\rangle-N\,\mathbb E\langle Z_uh,g\rangle$ plus the terms with derivatives of $\chi^2$. On the support of $\chi$, $\|Z_u\|\le C(1/s+1/\sqrt{ds})\le C/s$ because $s\le d$, so the second term is at most $CNs^{-3/2}\|h\|_M=Cd^2s^{-1/2}\|h\|_M$. The $\chi^2$ terms are at most $C\sqrt d\,\|h\|_M$ by Cauchy--Schwarz and $\|\nabla\chi\|\|g\|\le C\sqrt d$. On each fibre we first perform the rearrangement of Eq.~\eqref{eq:S-low5} below and then integrate over $L$; since $\|\mathcal Dh\|_M\le\|\mathcal D\|\|h\|_M$ by the commutation above, all terms are integrable.

\emph{The part $P_1$.} The input matrix units $E_{ik}=|i\rangle\langle k|$ acting on the first leg give orthogonal vectors $E_{ik}z$ of norm $d^{-1/2}$. Let $\mathcal L_{ik}$ be the holomorphic derivative along $E_{ik}z$. Under the weighted measure its adjoint is $\mathcal L_{ki}$, because the measure and $L$ are invariant under input unitaries: for anti-Hermitian $H$ on the input, substituting $\mathrm e^{tH}z$ and differentiating at $t=0$ gives an anti-self-adjoint generator, and complex linear combinations give the claim. Hence the $P_1$ part is
\begin{equation}
  d\sum_{i,b,k,e}\mathbb E\big\langle z_{kbe}h_{ib},\mathcal L_{ik}g_e\big\rangle=d\sum_{i,b,k,e}\mathbb E\big\langle\mathcal L_{ki}(z_{kbe}h_{ib}),g_e\big\rangle=d^2\,\mathbb E\langle Zh,g\rangle+d\,\mathbb E\langle Z(J_Ah),g\rangle ,
  \label{eq:S-low5}
\end{equation}
with $i,k$ input coordinates. The first term comes from $\mathcal L_{ki}z_{kbe}=z_{ibe}$ and the sum over $k$. Differentiating the $v$th call in $h$ replaces its input index $k$ by $i$; together with the prefactor $z_{kbe}$ this exchanges the input leg of the returned system with that of the $v$th call.

\emph{The part $P_2$.} Exactly as in the proof of Lemma~\ref{lem:ibp}, with $\|\sigma\|\le C/s$, this part costs at most $C(1+d\sqrt{q/s})\|h\|_M$.
Adding the three parts and $N+d^2+dJ_A=\mathcal D$ gives Eq.~\eqref{eq:S-low4}.
\end{proof}

\subsubsection{The first row of the environment and the closing}

For a fixed good instance let $\xi$ purify the input to one call together with the memory and reference. The probability that the environment of one call is found in a fixed pure state $\varphi$ is $\|\sum_e\bar\varphi_eV_e\xi\|^2\le C/s$ by Eq.~\eqref{eq:S-low1}. Hence the probability that $m$ specified calls all pass the projection onto the same pure state is at most $(C/s)^m$: the measurements can be made right after the calls, because the environments are never returned, and the bound holds conditionally on all earlier outcomes. Let $\lambda_1$ be the length of the first row of the Young diagram in the Schur decomposition of the $q$ environments. Then
\begin{equation}
  \Pr(\lambda_1\ge m)\le\binom qm\binom{m+s-1}{s-1}\Big(\frac Cs\Big)^m .
\end{equation}
Indeed, the sum over all $m$-subsets of calls of the projections onto the symmetric subspace of those calls is central in the group algebra of $S_q$, with eigenvalue $\binom qmf^{\lambda/(m)}/f^\lambda$ on shape $\lambda$, where $f^\nu$ counts standard tableaux of the (skew) shape $\nu$; this follows from the branching rule, since the dimension of the $S_m$-invariant subspace of $\lambda$ is $f^{\lambda/(m)}$. If $\lambda_1\ge m$ the eigenvalue is at least one, because a standard tableau of shape $\lambda$ is recovered from the set of entries in the first $m$ boxes of the first row and the relative order of the remaining entries. A single symmetric projection is the Haar average of the $m$-fold projection onto a pure state times $\binom{m+s-1}{s-1}$. For $m\ge s$ the second binomial is at most $4^m$ and the first at most $(\mathrm eq/m)^m$, so $\mathbb E\lambda_1\le C(s+q/s)$, where the expectation includes the outcome of the Schur measurement.

The sum of the swaps of the extra environment $E$ with the old environments is at most $\lambda_1I$ on the old shape $\lambda$, by the content formula, since a box added to $\lambda$ has content at most $\lambda_1$. The vector $g$ arises from $f$ by a linear operator on $Y$ of norm at most $C/\sqrt s$, which commutes with the projections onto the shapes of the old environments. Therefore, by Eq.~\eqref{eq:S-low3},
\begin{equation}
  \mathbb E\langle Zw,g\rangle\le C(1+q/s^2).
\end{equation}

\begin{proof}[Proof of Proposition~\ref{prop:fixedlow}]
Take $h=\mathcal D^{-1}w$ in Eq.~\eqref{eq:S-low4} and put $u=\|\mathcal D^{-1/2}w\|_M$. Then $u^2\le C(1+q/s^2)+CB_qu/\sqrt N$. Next take $h=\mathcal D^{-1}f$; since $\|f\|_M=1$,
\begin{equation}
  s\,\mathbb E\|g\|^2\le Cs\big(u/\sqrt N+B_q/N\big)\le C\Big(\frac{\sqrt s}d+\frac1{\sqrt s}+\sqrt{\frac q{d^2s}}\Big).
\end{equation}
These two tests avoid moving the swap sum on $Y$ past the moments of the calls. By Eq.~\eqref{eq:S-low2} and $s\le d$, the left side is at least $b_\varepsilon$ and the first two terms on the right are at most $2C/\sqrt s$, so for $s\ge s_0(\varepsilon)$ we get $q\ge c_\varepsilon d^2s$.
\end{proof}

\subsection{Fixed error, middle ranks}\label{sec:fixedmid}

\begin{proposition}\label{prop:fixedmid}
For every $0<\varepsilon<1/2$ there are $d_0(\varepsilon)$ and $c_\varepsilon>0$ such that for $d\ge d_0(\varepsilon)$ and integers $d\le s\le d^{3/2}$, every comb with $q$ calls that implements the adjoint within $\varepsilon$ on all unital channels on $\mathbb C^d$ of Kraus rank at most $s+4$ satisfies $q\ge c_\varepsilon d^2s$.
\end{proposition}

We use the family $\A=p\Phi+(1-p)\Psi_L$ of Sec.~\ref{sec:fixedlow}, $p=(1+\varepsilon)/2$, and its notation, but not the swap sums and the preconditioner $\mathcal D$. Only the cutoff changes. We keep $\|L-I\|\le C/\sqrt s$ and $G\succeq cI$, and require
\begin{equation}
  \sup_{\|u\|=1}\|V(u)\|^2\le C/d,\qquad\|\mathcal Z\|^2\le C/s,\qquad V(u)=\sum_e\bar u_eV_e,\quad\mathcal Z=[z_1\ \cdots\ z_s],
  \label{eq:S-C1}
\end{equation}
where $z_e$ is $V_e/\sqrt d$ vectorized in the order input, output. The first bound is Lemma~\ref{lem:regularity} with $s\ge d$. The second is Lemma~\ref{lem:envmarginal} below; note $\mathcal Z^T\bar{\mathcal Z}=\rho_E:=\Tr_{AB}(zz^\dagger)$. With relaxed constants these conditions define an input-unitary invariant cutoff $\chi$ with $\|\nabla\chi\|\le C\sqrt{ds}$ that equals one with Haar probability at least $0.8$. The Bell test of Eq.~\eqref{eq:S-low2} is unchanged:
\begin{equation}
  b_\varepsilon=(p-\varepsilon)^2/(4p)\le s\,\mathbb E\|g\|^2,\qquad\|g\|^2\le C/s .
  \label{eq:S-M1}
\end{equation}

\begin{lemma}\label{lem:envmarginal}
For $d\le s\le d^2$ and $d$ large, $\|\rho_E\|\le C/s$ with probability at least $1-\mathrm e^{-cd}$.
\end{lemma}

\begin{proof}
In the Gaussian model of Lemma~\ref{lem:regularity}, arrange the $Y_e/\sqrt d$ as the columns of a $d^2\times s$ matrix $\mathcal Y$, whose entries have mean square $1/(d^2s)$. For fixed unit vectors $u\in\mathbb C^{d^2}$ and $v\in\mathbb C^s$, $u^\dagger\mathcal Yv$ is circular complex Gaussian with mean square $1/(d^2s)$ and exceeds $t$ in modulus with probability $\mathrm e^{-d^2st^2}$. Nets of radius $1/4$ on the two spheres have at most $9^{2(d^2+s)}$ pairs. With $t=C/\sqrt s$ the union bound gives failure probability at most $\exp(2(d^2+s)\log9-C^2d^2)\le\mathrm e^{-c'd^2}$ for $C$ large, since $s\le d^2$. Replacing maximizing vectors by net points costs at most $\|\mathcal Y\|/4$ each time, so $\|\mathcal Y\|\le2t$. On the good event of Lemma~\ref{lem:regularity}, $\|R^{-1/2}\|\le2$, and the normalization multiplies each column's matrix from the right by $R^{-1/2}$, which at most doubles the Frobenius norm of any combination of columns. Hence $\|\rho_E\|=\|\mathcal Z\|^2\le4\|\mathcal Y\|^2\le C/s$. The operator norm is $1$-Lipschitz for the Frobenius norm, so a transition band of width a constant times $s^{-1/2}$ gives a cutoff with gradient at most $C\sqrt s$; input unitaries act on each column's matrix by the same right unitary and preserve it.
\end{proof}

\subsubsection{Subtracting the input normal directions}

With $\delta_F$ as in Sec.~\ref{sec:smallerror} and coefficients depending on $L$ frozen, let
\begin{equation}
  h=\delta_{I-P_1}g,\qquad h_{ab}=\sum_u\Big(\partial_{z_{abu}}g_u-d\sum_k\bar z_{kbu}\,\mathcal L_{ak}g_u\Big),\qquad H=(\mathbb E\|h\|^2)^{1/2},
  \label{eq:S-C2}
\end{equation}
with $\mathcal L_{ak}=\sum_{b,u}z_{kbu}\partial_{z_{abu}}$; the second form is Eq.~\eqref{eq:S-hform}. For $k=f$ ($\eta=0$) or $k=h$ ($\eta=1$),
\begin{equation}
  \big|\mathbb E\langle k,h\rangle-N\,\mathbb E\langle Zk,g\rangle\big|\le B\|k\|_2+\eta\,Cd^2(q+d)/s,\qquad B=C\big(d^{3/2}+d\sqrt{q/s}\big),
  \label{eq:S-M2}
\end{equation}
where $Zk$ is the pointwise product, also for vectors that contain conjugate variables. To prove it, write $h=\delta_Pg+\delta_{P_2}g$. For $\delta_Pg$ use Lemma~\ref{lem:divergence} and the fibrewise integration by parts, which have no restriction on $s$. Here $\sup_{\|c\|=1}\|\sum_ec_eZ_e\|\le C/d$, so with $\|\beta\|\le C/\sqrt s$ as before, $\|Z_u\|\le\sqrt{2d}\,\|\beta\|\,C/d\le C/\sqrt{ds}$, and $N\|Z_u\|\|g\|\le Cd^{3/2}$. The cutoff term is still $C\sqrt d\|k\|_2$. The part $\delta_{P_2}g$ costs $C(1+d\sqrt{q/s})\|k\|_2$ as in Lemma~\ref{lem:ibp}. These bounds use only pointwise norms of the test vector. For $k=f$ the derivative of $\bar k$ vanishes. For $k=h$ there is an additional term from the explicit conjugate coordinates in $\bar h$, which is bounded in Lemma~\ref{lem:antiderivative}.

\begin{lemma}\label{lem:antiderivative}
Let $S=d\,\mathbb E\sum_{a,k,b,u,e}\langle\mathcal L_{ak}g_u,P_{kbu,abe}\,g_e\rangle$, the term produced by the derivative of $\bar h$. Then
\begin{equation}
  |S|\le\frac{Cd^2}s\Big(q+1+\sqrt{(q+1)(q+d)}\Big)\le\frac{Cd^2}s(q+d).
\end{equation}
\end{lemma}

\begin{proof}
Write $P=I-(I-P)$. In the identity part put $k=a$, $u=e$; the sum over $b$ gives a factor $d$, and homogeneity, $\sum_a\mathcal L_{aa}g=(q+1)g$, gives $d^2(q+1)\mathbb E\|g\|^2$.
For the second part let $R=\Tr_B(I-P)$, unnormalized, so $R_{ku,ae}=\sum_b(I-P)_{kbu,abe}$ and $0\preceq R\preceq dI$, hence $R^2\preceq dR$. With $D$ the matrix with columns $T_\ell z$, $I-P=DG^{-1}D^\dagger\preceq c^{-1}DD^\dagger$, and $\Tr_{AB}(DD^\dagger)=\Tr_{AB}[(\sum_\ell T_\ell^2)zz^\dagger]=(2d^2-1)\rho_E$ by cyclicity of the partial trace. Therefore $\Tr_AR^2\preceq d\Tr_{AB}(I-P)\preceq c^{-1}d(2d^2-1)\rho_E\preceq Cd^2I$, using $\|\rho_E\|\le C/s$ and $s\ge d$. Since $R$ is self-adjoint,
\begin{equation}
  \sum_{a,k,u}\Big\|\sum_eR_{ku,ae}g_e\Big\|^2=\langle g,[(\Tr_AR^2)\otimes I]g\rangle\le Cd^2\|g\|^2 .
\end{equation}
On the other hand let $n=q+1$, the degree of $g$. Conditioned on $L$, let $x$ be the unsymmetrized coefficient vector of $g$ and $M_L$ the conditional weighted Gram matrix, so that $\mathbb E(\|g\|^2|L)=\langle x,M_Lx\rangle$. On coefficients, $\mathcal L_{ak}$ acts as $D_{ak}=\sum_{v=1}^n(|k\rangle\langle a|)_v$ on the input factors. Input unitaries fix $L$ and act on coefficients by tensor powers, so $M_L$ commutes with them, hence with every $D_{ak}$, and $D_{ak}^\dagger=D_{ka}$; thus the adjoint of $\mathcal L_{ak}$ under the weighted expectation is $\mathcal L_{ka}$. Moreover $K=\sum_{a,k}D_{ka}D_{ak}=nd\,I+\sum_{v\ne w}F_{vw}\preceq n(d+n-1)I$, where $F_{vw}$ swaps the inputs of factors $v,w$. Hence $\sum_{a,k}\langle D_{ak}x,M_LD_{ak}x\rangle=\langle M_L^{1/2}x,KM_L^{1/2}x\rangle\le n(d+n-1)\langle x,M_Lx\rangle$, and averaging over $L$, $\mathbb E\sum_{a,k}\|\mathcal L_{ak}g\|^2\le n(d+n-1)\,\mathbb E\|g\|^2$.
By Cauchy--Schwarz over $a,k,u$ and the expectation, $|S-d^2n\,\mathbb E\|g\|^2|\le d\sqrt{n(d+n-1)\mathbb E\|g\|^2}\sqrt{Cd^2\mathbb E\|g\|^2}$. With $\mathbb E\|g\|^2\le C/s$, $d+n-1=q+d$ and $n\le q+d$ the claim follows.
\end{proof}

\subsubsection{The centered environment estimate}

\begin{lemma}\label{lem:centered}
For $d\le s\le d^2$, $|\mathbb E\langle g,Zh\rangle|\le C(1+\sqrt{q/(ds)})$.
\end{lemma}

\begin{proof}
\emph{Two commuting group actions.} Fix blocks $V_e$ satisfying Eq.~\eqref{eq:S-C1} and multiply from the right by an independent Haar unitary $U$; $g(U)$ is computed with $V_eU$. This leaves $L$, hence the coefficients, unchanged, and all function spaces carry the Haar $L^2$ inner product. For an $s\times s$ matrix $B$ let $\mathcal N(B)$ be the sum of $B$ acting on each of the $q$ old environments, and for a $d\times d$ matrix $M$ let $\mathsf T(M)F(U)=\tfrac{d}{dv}F(\mathrm e^{vM}U)|_{v=0}$ on holomorphic homogeneous polynomials $F$ of degree $q+1$. For Hermitian arguments both operators are self-adjoint, and the two actions commute. Since left substitution reverses the order of multiplication, $R\mapsto[F(U)\mapsto F(R^TU)]$ is a unitary representation of $U(d)$ with derived action $M\mapsto\mathsf T(M^T)$. Its irreducible components are polynomial representations, being sums or quotients of the $(q+1)$st tensor power; a holomorphic polynomial is determined by its restriction to the unitary group, by analytic continuation along $\exp(\mathrm itH)U$ and the polar decomposition.
On the extra environment coordinates define the operator matrix
\begin{equation}
  \mathcal D_{eu}=\mathcal N(|u\rangle\langle e|)-\mathsf T(V_u^\dagger V_e).
\end{equation}
By the product rule, $Zh=s\,g+\mathcal Dg$. Indeed $\sum_{ab}z_{abe}\partial_{z_{abu}}$ replaces a factor $z_{abu}$ from an old call by $z_{abe}$, while differentiating the extra factor and summing over $u$ gives $s\,g_e$; and the coefficient $d\sum_bz_{abe}\bar z_{kbu}$ of the second term of Eq.~\eqref{eq:S-C2} is $(U^\dagger V_u^\dagger V_eU)_{ka}$, so it perturbs every block $V_j$ in the direction $V_jV_u^\dagger V_eU$, which is $\mathsf T$. For a unit vector $v\in\mathbb C^s$ let $B=|v\rangle\langle v|$ and $M=V(v)^\dagger V(v)$; then
\begin{equation}
  v^\dagger\mathcal Dv=\mathcal N(B)-\mathsf T(M),\qquad0\preceq M\preceq CI/d .
  \label{eq:S-C4}
\end{equation}

\emph{Two estimates from flag integrals.} Let $\pi_\lambda$ be a polynomial irreducible representation of $U(k)$ with highest weight $\lambda_1\ge\dots\ge\lambda_k\ge0$, $\lambda_{k+1}=0$, and $d\pi_\lambda(H)$ its derivative along $\mathrm e^{tH}$. For a complete flag $x$, given by orthonormal columns $u_1,\dots,u_k$, let $A_x=\sum_j\lambda_ju_ju_j^\dagger$, and let $|x\rangle$ be the normalized vector $\bigotimes_{j=1}^k(u_1\wedge\dots\wedge u_j)^{\otimes(\lambda_j-\lambda_{j+1})}$ in the usual highest-weight model; from the standard basis it is a highest-weight vector of weight $\lambda$, and its orbit spans the representation. With $dx$ the uniform probability measure and $D_\lambda$ the dimension, $P(dx)=D_\lambda|x\rangle\langle x|\,dx$ integrates to the identity, by Schur's lemma. For positive semidefinite $H$ with $b=\|H\|$ there is a real function $j_x(H)$, linear in $H$, with
\begin{equation}
  d\pi_\lambda(H)=\int\big[\Tr(HA_x)+j_x(H)\big]P(dx),\qquad|j_x(H)|\le Ck\Tr H,
  \label{eq:S-C5}
\end{equation}
and for $|t|b\le1$,
\begin{equation}
  \mathrm e^{t\,d\pi_\lambda(H)}\succeq\mathrm e^{-Ck|t|\Tr H}\int\exp\{(t-Ct^2b)\Tr(HA_x)\}\,P(dx).
  \label{eq:S-C6}
\end{equation}
To prove these, put $\pi_\lambda(\mathrm e^{tH/2})$ on both sides of the resolution of the identity and change the variable to the image of the flag under $\mathrm e^{tH/2}$. The exact integral has weight $J_t(x)\,\|\pi_\lambda(\mathrm e^{-tH/2})|x\rangle\|^{-2}$, where $J_t$ is the Jacobian of the inverse map. Write $\mathrm e^{-tH/2}[u_1\ \cdots\ u_k]=QR$ with $Q$ unitary and $R$ upper triangular with positive diagonal. In unitary coordinates the complex tangent space of the flag manifold is the space of all matrices modulo upper-triangular ones, and the differential acts as $X\mapsto RXR^{-1}$ on the quotient, with complex determinant $\prod_{i>j}R_{ii}/R_{jj}$; the real Jacobian is its squared modulus, since the uniform volume is the same in unitary coordinates. For $t\ge0$ all $R_{ii}\le1$, by Gram--Schmidt; for $t\le0$ all $R_{ii}\ge1$, by the norm of the inverse. With $\sum_i\log R_{ii}=-t\Tr H/2$ this gives $|\log J_t|\le(k-1)|t|\Tr H$. The squared norm of the vector is the product over $j$ of the determinants of the compressions of $\mathrm e^{-tH}$ to the span of the first $j$ columns, raised to the powers $\lambda_j-\lambda_{j+1}$. Using $\log\det X\le\Tr(X-I)$ and $\mathrm e^{-tH}\preceq I-tH+Ct^2bH$ gives Eq.~\eqref{eq:S-C6}. Differentiating the exact formula at $t=0$, the vector factor contributes $\Tr(HA_x)$ and $j_x(H)=\partial_t\log J_t(x)|_{t=0}$, which gives Eq.~\eqref{eq:S-C5}. For reducible representations, use this measurement in each irreducible block, the identity on multiplicity spaces, and include the block label in $x$.

\emph{All environment directions at once.} Perform the product measurement of the previous paragraph for $\mathcal N$ and for $\mathsf T(\cdot^T)$, with flags and block labels $x$ and $y$, keeping the quantum state of the extra environment. This gives a positive-matrix-valued measure $\rho(dx,dy)$ with trace measure $\nu$, of total mass $\|g\|_{L^2}^2\le C/s$. Define Hermitian $s\times s$ matrices $D_{xy}$ by $v^\dagger D_{xy}v=\Tr(BA_x)-\Tr(M^TA_y)$, with $B,M$ as in Eq.~\eqref{eq:S-C4}. By Eq.~\eqref{eq:S-C5} and polarization,
\begin{equation}
  |\langle g,\mathcal Dg\rangle_{L^2}|\le\int\big(\|D_{xy}\|+C(s+d)\big)\,d\nu ,
  \label{eq:S-C7}
\end{equation}
since $d\Tr M\le Cd$; the Jacobian terms are bounded for all $v$ simultaneously at each fixed flag, so no dimension factor arises even when the extra environment is entangled with the rest.
For $|t|\le c_1$, with $c_1$ a small absolute constant, apply Eq.~\eqref{eq:S-C6} to the two groups with $t_1=t+Kt^2$ and $t_2=-t+Kt^2/d$; with $K$ large and $c_1$ correspondingly small, the linear coefficients are at least $t$ and $-t$. Hence
\begin{equation}
  \int\mathrm e^{t\,v^\dagger D_{xy}v}\,d\nu\le\mathrm e^{C(s+d)|t|}\,\big\|\mathrm e^{(t_1\mathcal N(B)+t_2\mathsf T(M))/2}g\big\|_{L^2}^2 .
\end{equation}
The vector on the right corresponds to filling every old call with $\widetilde V=(I\otimes\mathrm e^{t_1B/2})V\mathrm e^{t_2M/2}U$, while the extra factor $Z$ is only multiplied from the right by $(\mathrm e^{t_2M/2}U)\otimes I_B$, so its norm remains at most $C/\sqrt s$; the coefficients of the known operations stay fixed. Since
\begin{equation}
  \widetilde V^\dagger\widetilde V=U^\dagger\mathrm e^{t_2M/2}\big[I+(\mathrm e^{t_1}-1)M\big]\mathrm e^{t_2M/2}U\preceq\mathrm e^{Ct^2/d}I ,
\end{equation}
the norm of the amplitude of any adaptive circuit grows by at most $\mathrm e^{Cqt^2/d}$, and the moment generating function is at most $(C/s)\exp(Cs|t|+Cqt^2/d)$.
Take a net of radius $1/4$ on the unit sphere of $\mathbb C^s$, with at most $9^{2s}$ points; the norm of a Hermitian matrix is at most twice the largest absolute value of its quadratic form on the net. With both signs and $t=\min(c_1,\sqrt{ds/(q+1)})$, the exponential Markov inequality shows that the mass of $\nu$ where $\|D_{xy}\|$ exceeds $C'(s/t+s+qt/d)+u$ is at most $(C/s)\mathrm e^{-tu/2}$ for $u\ge0$. Integrating,
\begin{equation}
  \int\|D_{xy}\|\,d\nu\le\frac Cs\Big(s+\sqrt{qs/d}\Big).
\end{equation}
Inserting this in Eq.~\eqref{eq:S-C7}, adding $s\|g\|_{L^2}^2\le C$ and integrating over the initial $V$, by input-unitary invariance, proves the lemma.
\end{proof}

\begin{proof}[Proof of Proposition~\ref{prop:fixedmid}]
First take $k=h$ in Eq.~\eqref{eq:S-M2}. By Lemma~\ref{lem:centered},
\begin{equation}
  H^2\le CN\big(1+\sqrt{q/(ds)}\big)+BH+Cd^2(q+d)/s .
\end{equation}
Next take $k=f$, for which $Zk=g$ and $\|f\|_2=1$; then $s\,\mathbb E\|g\|^2\le(H+B)/d^2$. Let $x=q/(d^2s)$. Dividing the first inequality by $d^4$ and using $BH\le(B^2+H^2)/2$,
\begin{equation}
  \frac{H^2+B^2}{d^4}\le C\Big[\frac s{d^2}\big(1+\sqrt{dx}\big)+\frac1d+x+\frac1{ds}\Big]\le C\big(d^{-1/2}+\sqrt x+x\big),
\end{equation}
where the last step uses $s\le d^{3/2}$. By Eq.~\eqref{eq:S-M1}, $b_\varepsilon^2\le C(d^{-1/2}+\sqrt x+x)$, so for $d\ge d_0(\varepsilon)$ the ratio $x$ has a positive lower bound depending only on $\varepsilon$.
\end{proof}

\subsection{Fixed error, high ranks}\label{sec:fixedhigh}

\begin{proposition}\label{prop:fixedhigh}
For every $0<\varepsilon<1/2$ there are $d_1(\varepsilon)\ge512^2$ and $c_\varepsilon>0$ such that for $d\ge d_1(\varepsilon)$ and $d^{3/2}\le r\le d^2$, every comb with $q$ calls that implements the adjoint within $\varepsilon$ on all unital channels on $\mathbb C^d$ of Kraus rank at most $r$ satisfies $q\ge c_\varepsilon d^2r$.
\end{proposition}

In this subsection $\Tr$ is the ordinary trace, $\tr_X$ the partial trace over $X$ divided by $\dim X$, and $\|\cdot\|$ the operator norm. Constants do not depend on dimensions or ranks.

\subsubsection{A rectangular causal swap lemma}

\begin{lemma}\label{lem:causalswap}
Let $A,A_i$ have dimension $m$ and $B,B_i$ dimension $t$, with $2\le t\le m\le t^3$. Consider $n$ pairs of registers $A_iB_i$ in temporal order, and a state $\omega$ on $Y\otimes A_1B_1\cdots A_nB_n$, $Y=AB$, such that for every $i$ the marginal on the first $i$ pairs is the marginal up to $A_i$ tensored with $I_{B_i}/t$. With $F$ denoting swaps, let
\begin{equation}
  X_i=F_{AA_i}\big(F_{BB_i}-I/t\big),\qquad H_j=h\sum_{i=1}^jX_i,\qquad h=(\max\{n,t^2\})^{-1/2}.
\end{equation}
Then $|\Tr\omega H_n|\le C$ with $C$ absolute. The same holds, with $C$ replaced by $4C$, if $H_n$ is multiplied on the left and on the right by contractions acting on $Y$.
\end{lemma}

\begin{proof}
Logarithms are natural, $C$ may change from line to line, identity factors are omitted, and $H_0=0$.

\emph{Information on prefixes.} Let $D_i=A_1B_1\cdots A_{i-1}B_{i-1}A_i$. The hypothesis is
\begin{equation}
  \omega_{D_iB_i}=\omega_{D_i}\otimes I_{B_i}/t .
  \label{eq:S-R6}
\end{equation}
For an extra register $K$ and a fixed extension of $\omega$ to $K$, let $\rho_i=\omega_{KD_iB_i}$ and $\tau_i=\omega_{KD_i}\otimes I_{B_i}/t$. By Eq.~\eqref{eq:S-R6} the conditional entropy of $B_i$ given $D_i$ is $\log t$, so $D(\rho_i\|\tau_i)=I(K:B_i|D_i)$, where $D$ is the quantum relative entropy and $I$ the conditional mutual information. The chain rule over $A_1,B_1,\dots,A_j,B_j$, dropping the nonnegative terms of the $A$'s, gives
\begin{equation}
  \sum_{i\le j}D(\rho_i\|\tau_i)=\sum_{i\le j}I(K:B_i|D_i)\le I(K:A_1B_1\cdots A_jB_j)\le2\log\dim K .
  \label{eq:S-R8}
\end{equation}
If $V_i$ acts on $KD_iB_i$ with $\tr_{B_i}V_i=0$, then $\Tr\tau_iV_i=0$, and the quantum Pinsker inequality $\|\rho_i-\tau_i\|_1^2\le2D(\rho_i\|\tau_i)$ and Cauchy--Schwarz give
\begin{equation}
  \sum_{i\le j}|\Tr\rho_iV_i|\le2\sqrt{j\log\dim K}\,\max_{i\le j}\|V_i\| .
  \label{eq:S-R9}
\end{equation}
For $K=A$ or $K=Y$, $\log\dim K$ is at most $3\log t$ or $4\log t$.

\emph{Resolvents and partial traces.} For nonreal $z$ let $\eta=|\mathrm{Im}\,z|$, $R_j=(zI-H_j)^{-1}$ and $G_j=\tr_BR_j$; primes denote derivatives in $z$. At step $i$ write $R=R_{i-1}$ and $G=G_{i-1}$. Subscripts $(0),(1)$ denote two copies that share the first $i-1$ pairs and have their own auxiliary pair; pair $(0)$ is $AB$ and pair $(1)$ may be taken to be $A_iB_i$. Thus $H_{(a)}$ is $H_{i-1}$ with the $a$th auxiliary pair, and $G^{[i]}$ is $G$ with $A$ replaced by $A_i$.
Let first $\eta\ge1$. We show
\begin{equation}
  \|[R_{(0)},R_{(1)}]\|\le C/t,\qquad\|\tr_B(RX_iR)\|\le C/t .
  \label{eq:S-R10}
\end{equation}
Let $F_{(a),v}$ swap the $a$th auxiliary pair with the $v$th old pair and $F_{(0),(1)}$ swap the two auxiliary pairs. Terms at different old positions commute, and at the same position $[F_{(0),v},F_{(1),v}]=F_{(0),(1)}(F_{(0),v}-F_{(1),v})$. Each centering correction has norm $1/t$. Expanding the commutator, and replacing the full-pair swaps of the main term by the centered sums, costs at most $Ch^2(i-1)/t$ in each step, so
\begin{equation}
  [H_{(0)},H_{(1)}]=h\,F_{(0),(1)}\big(H_{(0)}-H_{(1)}\big)+O(1/t),
\end{equation}
where here and below remainders are in operator norm; directly, the left side has norm at most $8h^2(i-1)\le8$ since $\|X_i\|\le2$. Use $[U^{-1},V^{-1}]=U^{-1}V^{-1}[U,V]V^{-1}U^{-1}$ for the two resolvents, with $\|R_{(a)}\|\le1/\eta$. In $(H_{(0)}-H_{(1)})R_{(1)}R_{(0)}$ subtract $zI$ from each term; moving $H_{(0)}$ past $R_{(1)}$ costs a commutator of norm at most $8/\eta^2$, so the product has norm at most $2/\eta+8/\eta^3$. Multiplying by the two resolvents on the left and using $h\le1/t$ gives the first bound of Eq.~\eqref{eq:S-R10}, and for $0<\eta\le1$ the bound $C/(t\eta^6)$.
For the second bound, full-pair swaps satisfy $R_{(0)}F_{(0),(1)}R_{(0)}=R_{(0)}R_{(1)}F_{(0),(1)}$. Exchange the two resolvents with the first bound and take $R_{(1)}$ out of $\tr_B$. Expanding $F_{BB_i}=\sum_{a,b}|a\rangle\langle b|\otimes|b\rangle\langle a|$ gives $\tr_B(R_{(0)}F_{(0),(1)})=t^{-1}R_{AB_i}F_{AA_i}$, where $R_{AB_i}$ is $R$ with the auxiliary $B$ replaced by $B_i$. The centering term also contributes at most $1/t$.
For $T$ acting on the old registers and $AB$,
\begin{equation}
  \tr_{B_i}(X_iTX_i)=(\tr_BT)^{[i]}-t^{-2}F_{AA_i}TF_{AA_i} ,
  \label{eq:S-R11}
\end{equation}
because the two factors $F_{BB_i}$ move $B$ to $B_i$ before the trace, while the two cross terms and the constant term contribute $-2/t^2+1/t^2$ since $\tr_{B_i}F_{BB_i}=I_B/t$.
Let $V_i=\tr_B(RX_iR)$, $T_i=\tr_B(RX_iRX_iR)$ and $W_i=T_i-(\tr_{B_i}T_i)\otimes I_{B_i}$. Both $V_i$ and $W_i$ have vanishing partial trace over $B_i$, with norms at most $C/t$ and $8$. Iterating $R_i=R+hRX_iR_i$ to second order leaves a remainder of norm at most $8h^3$. By Eq.~\eqref{eq:S-R11}, $\tr_{B_i}T_i=\tr_B(RG^{[i]}R)+O(t^{-2})$. Taking the normalized trace over the output of copy $(1)$ in Eq.~\eqref{eq:S-R10} gives $\|[R,G^{[i]}]\|\le C/t$, and $\tr_BR^2=-G'$. Hence
\begin{equation}
  G_i-G_{i-1}=hV_i+h^2W_i-h^2G'G^{[i]}+O(h^2/t+h^3).
  \label{eq:S-R12}
\end{equation}

\emph{Mean-square estimate for any extension.} For $s\in[0,1]$ let $g(s,z)=\int(z-x)^{-1}d\mu_s(x)$, where $\mu_0$ is the unit mass at zero and, for $s>0$, $\mu_s$ has density $\sqrt{4s-x^2}/(2\pi s)$ on $[-2\sqrt s,2\sqrt s]$. Then
\begin{equation}
  zg=1+sg^2,\qquad\partial_sg=-g\,\partial_zg .
\end{equation}
Indeed, with $x=2\sqrt s\cos\theta$ and beta integrals, the odd moments vanish and the $2k$th moment is $s^k\binom{2k}k/(k+1)$; summing the expansion at infinity with the binomial series gives the first identity, and differentiating it in $s$ and $z$ gives the second, also at $s=0$ by continuity. For $\eta\ge1$ the integral gives $|g|,|g'|\le1$ and $|g''|\le2$, so $\partial_s^2g$ is uniformly bounded.
Let $E_j=G_j-g(jh^2,z)I$, and let $e_j(z)^2$ be the supremum of $\Tr\omega E_j^\dagger E_j$ over states that satisfy Eq.~\eqref{eq:S-R6} for the first $j$ pairs and over all extensions by an $m$-dimensional register $A$. For $a\ge1$ let $F_j(a)=\sup_{|\mathrm{Im}\,z|\ge a}e_j(z)^2$. We show that for an absolute constant $a_*$ and all $j\le n$,
\begin{equation}
  F_j(a_*)\le Ct^{-1/2}.
  \label{eq:S-R13}
\end{equation}
Fix an extension up to pair $j$ and telescope the expectations of $E_i^\dagger E_i$ over the prefixes of the same state. Write $E=E_{i-1}$, $g=g((i-1)h^2,z)$ and $E^{[i]}=G^{[i]}-gI$. By Eq.~\eqref{eq:S-R12} and the scalar equation,
\begin{equation}
  \Delta_i:=E_i-E=hV_i+h^2W_i-h^2\big(E'G^{[i]}+g'E^{[i]}\big)+O(h^2/t+h^3).
\end{equation}
Moving $G^{[i]}$ to the left of $E'$ costs $O(1/t)$ inside the bracket, since $[R^2,G^{[i]}]=R[R,G^{[i]}]+[R,G^{[i]}]R$. Each increment has norm $O(h/t+h^2)$, so $\sum_{i\le j}\|\Delta_i\|^2=O(t^{-2})$. In the linear term $2\,\mathrm{Re}\Tr\omega E^\dagger\Delta_i$, $E^\dagger$ does not act on $B_i$ and has norm at most two, so by Eq.~\eqref{eq:S-R9} with $K=A$ the two centered terms contribute at most $C(h/t+h^2)\sqrt{j\log t}\le C\sqrt{\log t}/t$ in total. The remainders contribute $O(1/t)$.
The marginals of the old pairs with $A_i$ and of the old pairs with $A$ are both extensions allowed in $e_{i-1}$, so by Cauchy--Schwarz the cross term with $g'E^{[i]}$ is at most $Ch^2e_{i-1}(z)^2$. For $1\le a'<a$ and $\eta\ge a$, Cauchy's formula for the derivative on the circle of radius $a-a'$ around $z$, applied to $E$ acting on a purification of the fixed state, gives $(\Tr\omega(E')^\dagger E')^{1/2}\le F_{i-1}(a')^{1/2}/(a-a')$. With the exchange above and $\|G^{[i]}\|\le1$, the cross term with $E'$ is at most $Ch^2F_{i-1}(a')/(a-a')$. Since $E_0=0$, summing and taking suprema over extensions and spectral parameters gives absolute constants $C_0,C_1$ with
\begin{equation}
  F_j(a)\le C_0\sqrt{\log t}/t+C_1\big(1+1/(a-a')\big)h^2\sum_{\ell<j}F_\ell(a').
  \label{eq:S-R14}
\end{equation}
Let $k=\lceil4\log t+4\rceil$, start from $a_*=1+L$, and decrease the parameter by $L/k$ in each round. At depth $r$ there are $\binom jr$ strictly decreasing sequences of prefix indices, and $h^{2r}\binom jr\le1/r!$. So the coefficients at depths below $k$ sum to at most $\exp(C_1(1+k/L))$, and the last layer has coefficient at most $[\mathrm eC_1(1/k+1/L)]^k$. Fix an absolute $L$ with $4C_1/L<1/4$ and $\mathrm eC_1/L<1/4$. The coefficients at depths below $k$ times the first term of Eq.~\eqref{eq:S-R14} are $O(t^{-1/2})$, and for large $t$ the last layer is at most $2^{-k}$ times $F_\ell(1)\le4$. For bounded $t$ the crude bound suffices.

\emph{Spectral tail under the normalized output trace.} There are absolute constants $b_0>2$ and $\gamma>0$ such that for every $j$ and every extension by $A$,
\begin{equation}
  \Tr\omega\,\tr_B\mathbf1_{\{|H_j|\ge b_0\}}\le Ct^{-\gamma},
  \label{eq:S-R15}
\end{equation}
where $\mathbf1$ denotes a spectral projection. Let $\nu$ be the distribution of $H_j$ measured in $\omega\otimes I_B/t$. Its Stieltjes transform is $\Tr\omega G_j$, which by Eq.~\eqref{eq:S-R13} and Cauchy--Schwarz differs from $g(jh^2,z)$ by at most $Ct^{-1/4}$ on the lines $\mathrm{Im}\,z=\pm a_*$. Let $L'=2a_*+4$, $w(z)=z^2/(z^2+L'^2)$ and $k=\lceil\log t\rceil$. On the two lines $|z^2+L'^2|^2-|z|^4=L'^2(2(\mathrm{Re}\,z)^2-2a_*^2+L'^2)>0$, so $|w|\le1$, $|1-w^k|\le k|1-w|$, and the integral of the latter along each line is $O(k)$. Apply Cauchy's formula to $w^k-1$ on the rectangle between the lines, integrate against $\nu$ and $\mu_{jh^2}$ and subtract; for a fixed finite matrix both distributions have compact support, and the vertical sides vanish as the real part tends to $\pm\infty$. Since the two distributions have the same total mass,
\begin{equation}
  w(b_0)^k\,\nu(\{|x|\ge b_0\})\le\int w^k\,d\nu\le w(2)^k+Ckt^{-1/4}.
\end{equation}
Choosing $b_0>2$ so large that $-\log w(b_0)<1/8$ and dividing by $w(b_0)^k$, both terms decay as negative powers of $t$.

\emph{Smooth cutoff and a one-sided estimate.} Fix real smooth functions $b,p$ with $b$ compactly supported, $b(x)=x$ for $|x|\le b_0+2$, $0\le p\le1$, $p(x)=0$ for $|x|\le b_0$ and $p(x)=1$ for $|x|\ge b_0+1$, and let $f(x)=x-b(x)$. At step $i$ write $H=H_{i-1}$, $P=p(H)$ and $Z=Df_H(X_i)$, the derivative of $f(H+sX_i)$ at $s=0$. From here on we take $K=Y$ in Eq.~\eqref{eq:S-R8}, with the corresponding $\rho_i,\tau_i$. We claim
\begin{equation}
  f(H_i)-f(H)=hZ+O(h^2),\qquad\|Z\|\le C,\qquad\tr_{B_i}Z=0,\qquad Z=W+W^\dagger,\quad W=(I-P/2)ZP .
  \label{eq:S-R16}
\end{equation}
To see that the constants do not depend on the size of the matrices, for a fixed compactly supported smooth $v$ take a smooth $\chi_0$ supported in $(-1,1)$ and equal to one near zero, and put
\begin{equation}
  \tilde v(x+\mathrm iy)=\chi_0(y)\sum_{k=0}^{12}\frac{(\mathrm iy)^k}{k!}v^{(k)}(x),\qquad d\beta_v(z)=-\pi^{-1}\partial_{\bar z}\tilde v(z)\,dx\,dy .
\end{equation}
Adjacent terms cancel in $\partial_{\bar z}\tilde v$, which is compactly supported and $O(|y|^{12})$. By the Cauchy--Green formula, $v(\lambda)=\int(z-\lambda)^{-1}d\beta_v(z)$ for real $\lambda$, so with $R(z)=(zI-H)^{-1}$,
\begin{equation}
  v(H)=\int R(z)\,d\beta_v(z),\qquad Dv_H(X)=\int R(z)XR(z)\,d\beta_v(z).
\end{equation}
For Hermitian $X$ the remainder after the linear term is $h^2R(z)XR(z)X(zI-H-hX)^{-1}$, whose integral has norm at most $h^2\|X\|^2\int|y|^{-3}d|\beta_v|(z)$. Applying this to $v=b$, and since $X_i$ is centered on $B_i$ while $R(z)$ does not act on $B_i$, gives the first three claims of Eq.~\eqref{eq:S-R16}. In the eigenbasis of $H$, each matrix element of $Z$ is that of $X_i$ times the divided difference $(f(\lambda)-f(\mu))/(\lambda-\mu)$, or $f'(\lambda)$ for equal eigenvalues, which vanishes if both eigenvalues have modulus at most $b_0+1$. Hence $(I-P)Z(I-P)=0$, and expanding with $Z=Z^\dagger$ gives the decomposition $Z=W+W^\dagger$.
We now show that for an absolute constant $\gamma_1>0$
\begin{equation}
  \Tr\tau_iWW^\dagger\le Ct^{-\gamma_1}.
  \label{eq:S-R17}
\end{equation}
Let $Q=(\tr_BP^2)^{[i]}$, a positive contraction on the old pairs and $A_i$. Since $P^2\preceq\mathbf1_{\{|H|\ge b_0\}}$, Eq.~\eqref{eq:S-R15} applied to the marginal of the old pairs with $A_i$ gives $\Tr\tau_iQ\le Ct^{-\gamma}$. On the compact support of the extensions above, for $0<\eta\le1$,
\begin{equation}
  \|[R(z),Q]\|\le Ct^{-1}\eta^{-3},\qquad\|[P,Q]\|\le C/t .
  \label{eq:S-R18}
\end{equation}
Indeed, for $0<\xi=|\mathrm{Im}\,w|\le1$, the commutator formula of Eq.~\eqref{eq:S-R10} with different spectral parameters, after subtracting $zI$ and $wI$ in $(H_{(0)}-H_{(1)})R_{(1)}(w)R_{(0)}(z)$, gives the bound $\xi^{-1}+\eta^{-1}+8\xi^{-2}\eta^{-1}+|z-w|\xi^{-1}\eta^{-1}$; since $|z-w|$ is bounded on the supports used, together with the two resolvents on the left and the $O(1/t)$ remainder, $\|[R_{(0)}(z),R_{(1)}(w)]\|\le Ct^{-1}\eta^{-3}\xi^{-3}$. Integrating in the second copy with $v=p^2-1$ and taking the normalized trace over its output, then integrating in the first copy with $v=p-1$, gives the two bounds.
Write $W$ as a sum and an integral of terms $UX_iVP$. The identity function contributes $U=I-P/2$, $V=I$, for which we put $\eta=1$; subtracting the derivative of $b$ contributes $U=(I-P/2)R(z)$, $V=R(z)$ with measure $-d\beta_b(z)$. None of these $U,V$ acts on $B_i$. Since $V$ commutes with $P$, $VP^2V^\dagger\preceq\|V\|^2P^2$. Using Eq.~\eqref{eq:S-R11} for the fresh factor $I_{B_i}/t$ of $\tau_i$ and dropping a negative semidefinite term,
\begin{equation}
  \Tr\tau_i(UX_iVP)(UX_iVP)^\dagger\le\|V\|^2\Tr\tau_iUQU^\dagger\le C\eta^{-4}(\Tr\tau_iQ)^{1/2}+Ct^{-1}\eta^{-7}.
  \label{eq:S-R19}
\end{equation}
For the second inequality write $UQU^\dagger=QUU^\dagger+[U,Q]U^\dagger$; the first term is controlled by Cauchy--Schwarz and $Q^2\preceq Q$, the second by Eq.~\eqref{eq:S-R18}, with $\|U\|,\|V\|\le\eta^{-1}$. The powers $\eta^{-2}$ and $\eta^{-7/2}$ are integrable against $|\beta_b|$ since $\partial_{\bar z}\tilde b(z)=O(\eta^{12})$. Taking square roots and using the triangle inequality for the Hilbert--Schmidt norm of $\tau_i^{1/2}W$ thus bounds this norm by $C(t^{-\gamma/4}+t^{-1/2})$, which gives Eq.~\eqref{eq:S-R17}.

\emph{Information controls the tail on any extension.} For $\tau=\tau_i$ let $\mathcal V_\tau(Z)=\int_0^1\Tr\tau^sZ\tau^{1-s}Z\,ds$. In the eigenbasis of $\tau$, with eigenvalues $\lambda_a$, H\"older's inequality gives for $0<s<1$
\begin{equation}
  \|\tau^{s/2}W\tau^{(1-s)/2}\|_{\rm HS}^2=\sum_{a,b}\lambda_a^s\lambda_b^{1-s}|W_{ab}|^2\le(\Tr\tau WW^\dagger)^s(\Tr\tau W^\dagger W)^{1-s},
\end{equation}
and the second trace is bounded by a constant; for $W^\dagger$ the two exponents are exchanged. With Eqs.~\eqref{eq:S-R16} and~\eqref{eq:S-R17} and $\int_0^1t^{-\gamma_1s}ds\le1/(\gamma_1\log t)$,
\begin{equation}
  \mathcal V_{\tau_i}(Z)\le C/\log t .
  \label{eq:S-R20}
\end{equation}
If $Z$ is self-adjoint with $\Tr\tau Z=0$ and $\|Z\|\le C$, and the support of a state $\rho$ lies in that of $\tau$, then for $0<u\le1$
\begin{equation}
  u\,|\Tr\rho Z|\le D(\rho\|\tau)+\tfrac12u^2\mathcal V_\tau(Z)+Cu^3 .
  \label{eq:S-R21}
\end{equation}
We may compress $Z$ to the support of $\tau$, which leaves the integral unchanged for $0<s<1$; here the support condition holds because $\rho_i$ has the marginal of $\tau_i$ on $KD_i$ and $I_{B_i}/t$ has full rank. On the support put $L=\log\tau$ and $M=\pm uZ$. Nonnegativity of the relative entropy of $\rho$ with respect to $\mathrm e^{L+M}/\Tr\mathrm e^{L+M}$ gives $\Tr\rho M\le D(\rho\|\tau)+\log\Tr\mathrm e^{L+M}$. Iterate $\mathrm e^{s(L+M)}=\mathrm e^{sL}+\int_0^s\mathrm e^{(s-v)L}M\mathrm e^{v(L+M)}dv$ and take the trace at $s=1$. The term of order $r$ is an integral over an ordered simplex of volume $1/r!$ of traces with $r$ factors $M$ separated by nonnegative powers of $\tau$ whose exponents sum to one; by H\"older's inequality for Schatten norms, with $\|\tau^a\|_{1/a}=1$, its integrand is at most $\|M\|^r$, so the terms of order three and higher total $O(u^3)$. The first-order term vanishes by centering, and the second-order term, integrated over the distance $s$ between the two insertions, is $u^2\int_0^1(1-s)\Tr\tau^sZ\tau^{1-s}Z\,ds=u^2\mathcal V_\tau(Z)/2$ by the symmetry $s\leftrightarrow1-s$. With $\log x\le x-1$ and a choice of sign, Eq.~\eqref{eq:S-R21} follows.
Take $u=h\log t\le1$. By Eq.~\eqref{eq:S-R16}, $\Tr\tau_iZ=0$. Applying Eqs.~\eqref{eq:S-R21} and~\eqref{eq:S-R20} to each increment of $f(H_i)$, with $f(0)=0$ and Eq.~\eqref{eq:S-R8} for $K=Y$,
\begin{equation}
  |\Tr\omega f(H_n)|\le\frac{8h\log t}u+Cnhu/\log t+Cnhu^2+Cnh^2\le C,
\end{equation}
since $nh^2\le1$ and $h\log^2t\le(\log t)^2/t$ is bounded. Adding the bounded $b(H_n)$ proves $|\Tr\omega H_n|\le C$.

\emph{Two-sided compressions.} For a contraction $T$ on $Y$, complete $T(\cdot)T^\dagger$ to a channel that, on failure, discards $Y$ and outputs $I_Y/(mt)$. This local channel preserves the marginals of all pairs, and $\tr_YH_n=0$, so the failure branch contributes nothing. Applying the bound to the full output and scaling by homogeneity gives $|a(T)|\le C\|T\|^2$ for every $T$, where $a(T)=\Tr\omega T^\dagger H_nT$. For contractions $L,M$ on $Y$, polarization gives $\Tr\omega LH_nM=\frac14\sum_{k=0}^3\mathrm i^{-k}a(L^\dagger+\mathrm i^kM)$, and each combination has norm at most two, so the modulus is at most $4C$.
\end{proof}

\subsubsection{The hard instances}

Let $m=2\lfloor d/2\rfloor$ and $t=2\lfloor r/(8d)\rfloor$, and assume $r\ge16d$ and $d\ge512^2$. Since $r/(8d)\ge2$, $r/(8d)\le t\le r/(4d)\le d/4<m$, and since $r\ge d^{3/2}$, $t^3\ge(\sqrt d/8)^3=d^{3/2}/512\ge d\ge m$; so the dimensions satisfy the hypothesis of Lemma~\ref{lem:causalswap}.

Work first in dimension $m$. The input $A$ is the whole space and the active output $B$ is a $t$-dimensional coordinate subspace. Split each into two halves of equal dimension and pair the blocks
\begin{equation}
  (E_1,F_1)=(A_0B_0,A_1B_1),\qquad(E_2,F_2)=(A_0B_1,A_1B_0),
\end{equation}
each of dimension $\ell=mt/4$. Take independent Haar unitaries $U_j:E_j\to F_j$, extended by zero, and $P=\sum_{j=1}^2(U_j+U_j^\dagger)$. Both partial traces of $P$ vanish and $P^2=I_{AB}$. Let $z=(1+2\varepsilon)/2$ and $p=1-z$. In the unnormalized Choi convention with the input leg first, the active part of the channel has Choi operator
\begin{equation}
  J_{\rm act}=(I_{AB}+zP)/m ,
\end{equation}
which is positive, with input marginal $(t/m)I_A$ and output marginal $I_B$. The full channel also has a fixed component with output in the orthogonal complement of $B$. Let $\beta=t/m$ and let $\Xi$ be a channel from dimension $m$ to $m-t$ with $\Xi(I_m)=mI_{m-t}/(m-t)$; for example, split an interval of length $m$ into $m$ unit segments and into $m-t$ segments of equal length, and give every positive overlap $w_{ba}$ the Kraus operator $\sqrt{w_{ba}}|b\rangle\langle a|$, at most $2m$ of them. In the output decomposition the full Choi operator is
\begin{equation}
  J=J_{\rm act}\oplus(1-\beta)J_\Xi ,
\end{equation}
a unital channel of Kraus rank at most $mt+2m$. If $d$ is odd, add the remaining dimension as an identity component, dephased from the block, which adds at most one to the rank; then $mt+2m+1\le r$. The odd case reduces to the even block: the extension is unital and is implemented with one call, sending a dummy input through the call and discarding the result when the data lie outside the block; its adjoint on the block is the adjoint of the block channel; and encoding into the block and decoding by a trace-preserving map that fixes the block and replaces leakage by a fixed state preserve the target on all block inputs without increasing trace distances.

Feed half of a normalized $t$-dimensional maximally entangled pair on the active output to the adjoint. With the returned system first and the reference second, the ideal output is $(I+zP^T)/(mt)$; this is the whole normalized state, since the other output block does not contribute on this input. The actual output $\rho$ therefore satisfies, by the error guarantee,
\begin{equation}
  \Tr(P^T\rho)\ge z-2\varepsilon>0 .
  \label{eq:S-high6}
\end{equation}
A call enters the active block with probability $\beta$ independently of its input, but the signal of the adjoint test is not multiplied by $\beta$.

\subsubsection{Causal estimate and the number of calls}

Expand the $q$ calls independently into three trace-preserving fillings: with probability $\beta p$ the Choi operator $J_0=I_{AB}/t$, with probability $\beta z$ the operator $J_1=(I_{AB}+P)/t$, and otherwise $J_\Xi$. This is only a multilinear expansion; the unknown unitaries are the same in all calls.

\emph{Slot representation.} After padding to $q$ calls, there is a positive operator $\mathsf H$ on $Y$ and $q$ input-output pairs $A_iB_i$ such that the output on independent fillings with Choi operators $J_i$ is
\begin{equation}
  \rho(J_1,\dots,J_q)=\Tr_{\rm slots}\Big[\mathsf H\Big(I_Y\otimes\bigotimes_iJ_i^T\Big)\Big].
\end{equation}
Indeed, expose each input $A_i$ as an output of the known circuit, replace the missing output of the call by one leg of an unnormalized maximally entangled pair, and keep its other leg $B_i$; run all operations on the memory and sum over classical histories. The resulting positive operator is $\mathsf H$, and contracting with $J_i^T$ restores the channel at that call, by expansion in matrix units. Given the types of all calls and the two unitaries, putting the square roots of the transposed Choi operators of the calls on both sides of $\mathsf H$ gives a state $\Omega$ of unit trace. Keep only the $n$ calls of type $J_0$ and $Y$. Discarding the outputs of later operations one at a time amounts to filling back complete trace-preserving channels. At a call of type $J_0$, the retained leg of the exposed pair, normalized by $J_0$, is $I_B/t$, independent of the input of that call and of the history. Hence this marginal satisfies the hypothesis of Lemma~\ref{lem:causalswap}, whatever memory and adaptivity the protocol uses.

\emph{Haar derivative.} For one Haar block $U:E\to F$ of dimension $\ell$ and a polynomial $\phi$ in the entries of $U$ and their conjugates, treated as independent variables,
\begin{equation}
  \mathbb E\,U_{fe}\,\phi=\frac1\ell\,\mathbb E\Big[\partial_{\bar U_{fe}}\phi-\sum_{g\in F,\,h\in E}U_{fh}U_{ge}\,\partial_{U_{gh}}\phi\Big].
  \label{eq:S-haarderiv}
\end{equation}
To prove it, let $T_k$ be a Hermitian orthonormal basis of the operators on $F$ and $D_k$ the derivative of left multiplication by $\exp(\mathrm i\theta T_k)$ at $\theta=0$. Completeness, $\sum_k(T_k)_{ab}(T_k)_{cd}=\delta_{ad}\delta_{bc}$, gives $\sum_kD_k^2U_{fe}=-\ell\,U_{fe}$, and summing $\mathbb E\,D_k[(D_kU_{fe})\phi]=0$, by Haar invariance, gives the formula, since two derivatives on two entries produce $-U_{fh}U_{ge}$ and on an entry and a conjugate entry produce $\delta_{fg}\delta_{eh}$ by unitarity.
For a block pair let $P_{E_j},P_{F_j}$ be the projections onto $E_j,F_j$, $F_{Y,i}$ the swap of $Y$ with the $i$th pair, and
\begin{equation}
  S_{ji}=(P_{E_j}\otimes I)F_{Y,i}(P_{F_j}\otimes I),\qquad R_{ji}=(U_j^T\otimes I)F_{Y,i}(U_j^T\otimes I),\qquad Z_i=\sum_j\big(S_{ji}+S_{ji}^\dagger-R_{ji}-R_{ji}^\dagger\big).
\end{equation}
Differentiating the repeated channel at each call with Eq.~\eqref{eq:S-haarderiv}, and only then expanding the remaining calls, gives
\begin{equation}
  \mathbb E\Tr(P^T\rho)=\frac z{\ell p}\,\mathbb E\sum_{i\text{ of type }J_0}\Tr(\Omega Z_i).
\end{equation}
In detail, a term of the left side is $U_{fe}\rho_{fe}$; the Haar derivative gives the factor $1/\ell$, the differentiated call gives $z/m$, the two square roots of $J_0$ at that call give $1/t$, and restricting the call to type $J_0$ costs the probability $\beta p$, so the ratio is $(z/m)/[(1/t)\beta p]=z/p$. The two slot derivatives produce $S_{ji}$ and $R_{ji}$, and including the conjugate terms gives $Z_i$. Every block pair connects opposite halves of both legs, so replacing the full-pair swap by $X_i$ of Lemma~\ref{lem:causalswap} does not change any term. Thus $\Tr(\Omega Z_i)$ is a bounded number of terms $\Tr\Omega\,LX_iM$ with contractions $L,M$ on $Y$.

\begin{proof}[Proof of Proposition~\ref{prop:fixedhigh}]
By Lemma~\ref{lem:causalswap}, for fixed types, $|\sum_i\Tr\Omega Z_i|\le C\max\{\sqrt n,t\}$, and $\mathbb E\sqrt n\le\sqrt{\beta pq}$. With Eq.~\eqref{eq:S-high6},
\begin{equation}
  z-2\varepsilon\le\frac{Cz}{\ell p}\big(\sqrt{\beta pq}+t\big).
\end{equation}
Since $t/\ell=4/m$, for all sufficiently large $d$ the term with $t$ is at most half the left side, so $q\ge c_\varepsilon\ell^2/\beta=c_\varepsilon m^3t/16$, which is of order $d^2r$.
\end{proof}

\section{Proof of Theorem 2}\label{sec:exact}

\begin{theorem}[Theorem 2 of the main text]\label{thm:sm-exact}
Let $d\ge2$, $q\ge0$, and let $\sigma$ be a full-rank prior on $\mathbb C^d$. Every physical $q$-slot supermap (Sec.~\ref{sec:models}) that implements $\A\mapsto\Petz^{\sigma,\A}$ on all unital channels on $\mathbb C^d$ has error
\begin{equation}
  \varepsilon\ \ge\ \frac{1}{4\mathrm e\,(q+1)} .
  \label{eq:S-exact}
\end{equation}
At the uniform prior the bound holds already on unital channels of Kraus rank exactly two, and it holds also when every slot is filled by the same minimal Stinespring isometry of the channel, the protocol keeps the environment outputs, and it must work for every such isometry.
\end{theorem}

Throughout, $J=\left(\begin{smallmatrix}0&-1\\1&0\end{smallmatrix}\right)$ acts on the plane $P=\mathrm{span}\{|0\rangle,|1\rangle\}$, $\psi_\theta=\cos\theta|0\rangle+\sin\theta|1\rangle$, and $U_\theta$ is the rotation of $P$ with columns $\psi_\theta$ and $J\psi_\theta$, extended by the identity on $P^\perp$. Thus $U_\theta|b\rangle=J^b\psi_\theta$ for $b=0,1$. A \emph{program} is a qubit state $\rho$, which we place on $P$.

\subsection{A reduction to programs}

\begin{lemma}\label{lem:program}
Let $G$ be a fixed channel from data $\mathbb C^d$ and a program qubit to an output space, and set $\A_\rho=G(\,\cdot\otimes\rho)$ and $\A_\theta=\A_{\psi_\theta\psi_\theta^T}$. Let $\T_\theta$ be the target channel for $\A_\theta$, and suppose
\begin{equation}
  \T_\theta(\psi_\theta\psi_\theta^T)=|0\rangle\langle0|,\qquad \T_0(|1\rangle\langle1|)=|1\rangle\langle1| .
  \label{eq:S-targets}
\end{equation}
Then every physical $q$-slot supermap whose slots accept the output space of $G$ implements $\A_\theta\mapsto\T_\theta$ on $\{\A_\theta\}$ only with error at least $1/[4\mathrm e(q+1)]$.
\end{lemma}

\begin{proof}
Let $\mathfrak S$ be the supermap. Since $\rho\mapsto\A_\rho$ is linear, $(\rho_1,\dots,\rho_q)\mapsto\mathfrak S(\A_{\rho_1},\dots,\A_{\rho_q})$ is multilinear, so
\begin{equation}
  \Lambda(\rho_1\otimes\cdots\otimes\rho_q\otimes\omega)=\mathfrak S(\A_{\rho_1},\dots,\A_{\rho_q})(\omega)
\end{equation}
defines a linear map $\Lambda$ from $q$ program qubits and the data to the output. Its Choi operator is the link product of the positive process matrix of $\mathfrak S$ with the Choi operators of $q$ copies of $G$, each with its program input left open, so $\Lambda$ is completely positive~\cite{CDP2009}. For density operators $\rho_i$ every $\A_{\rho_i}$ is a channel, so by (N) $\Lambda$ preserves the trace of every product $\rho_1\otimes\cdots\otimes\rho_q\otimes\omega$ of density operators. These products span the whole operator space, so $\Lambda$ is CPTP. This is the only place in this proof where normalization over all CPTP fillings is used; the fillings $\A_\rho$ with complex $\rho$ are in general not unital.

Feed $\Lambda$ the pure states $\Psi=\psi_\theta^{\otimes q}\otimes\psi_\theta$ and $\Psi'=\psi_0^{\otimes q}\otimes J\psi_0$, where $J\psi_0=|1\rangle$. By Eq.~\eqref{eq:S-targets} their ideal outputs are $|0\rangle\langle0|$ and $|1\rangle\langle1|$. For $q=0$, taking $\theta=\pi/2$ gives identical inputs with orthogonal targets, so $\varepsilon\ge1/2$ by the triangle inequality. Assume $q\ge1$. If the error is $\varepsilon<1/2$, measuring $\{|0\rangle\langle0|,I-|0\rangle\langle0|\}$ on the actual outputs errs with probabilities $a,b\le\varepsilon$, so the root fidelity of the two outcome distributions is $\sqrt{(1-a)b}+\sqrt{a(1-b)}\le2\sqrt{\varepsilon(1-\varepsilon)}$, the maximum being attained at $a=b=\varepsilon$. Root fidelity does not decrease under channels, hence
\begin{equation}
  s^2:=|\langle\Psi,\Psi'\rangle|^2=\cos^{2q}\theta\,\sin^2\theta\le4\varepsilon(1-\varepsilon)\le4\varepsilon .
\end{equation}
With $\sin^2\theta=1/(q+1)$ we get $s^2=\frac1{q+1}\big(\frac{q}{q+1}\big)^{q}\ge\frac1{\mathrm e(q+1)}$, so $\varepsilon\ge1/[4\mathrm e(q+1)]$. If $\varepsilon\ge1/2$ the bound holds trivially.
\end{proof}

\subsection{Uniform prior: a family of Kraus rank two}

Let $G$ be the unitary from $\mathbb C^d\otimes\mathbb C^2$ to $\mathbb C^d\otimes E$, $E=\mathbb C^2$, defined by
\begin{equation}
  G|b\rangle|\varphi\rangle=J^b\varphi\otimes|b\rangle_E\quad(b=0,1),\qquad G|k\rangle|\varphi\rangle=|k\rangle\otimes|\varphi\rangle_E\quad(k\ge2).
\end{equation}
It is unitary because the three families of images span the orthogonal subspaces $P\otimes|0\rangle$, $P\otimes|1\rangle$ and $P^\perp\otimes E$ isometrically. For the program $\psi_\theta$ the map $V_\theta=G(\,\cdot\otimes\psi_\theta)$ is an isometry. The reduced channel $\A_\theta=\Tr_E[V_\theta(\cdot)V_\theta^\dagger]$ has Kraus operators $(I\otimes\langle e|)V_\theta$,
\begin{equation}
  K_0=\psi_\theta\langle0|\oplus\cos\theta\,I_{P^\perp},\qquad K_1=J\psi_\theta\langle1|\oplus\sin\theta\,I_{P^\perp}.
\end{equation}
They are linearly independent, and $K_0^\dagger K_0+K_1^\dagger K_1=I=K_0K_0^\dagger+K_1K_1^\dagger$; so $\A_\theta$ is unital of Kraus rank exactly two, and $V_\theta$ is a minimal Stinespring isometry. At the uniform prior the target is $\A_\theta^\dagger$. Since $K_0^\dagger\psi_\theta=|0\rangle$, $K_1^\dagger\psi_\theta=0$, $K_0^\dagger J\psi_\theta=0$ and $K_1^\dagger J\psi_\theta=|1\rangle$,
\begin{equation}
  \A_\theta^\dagger(\psi_\theta\psi_\theta^T)=|0\rangle\langle0|,\qquad\A_\theta^\dagger(J\psi_\theta\psi_\theta^TJ^T)=|1\rangle\langle1|,
\end{equation}
and Eq.~\eqref{eq:S-targets} holds. Lemma~\ref{lem:program} applies with $\A_\rho=\Tr_E G(\cdot\otimes\rho)G^\dagger$ for ordinary slots, and with $\A_\rho=G(\cdot\otimes\rho)G^\dagger$, environment kept, for slots filled by the forward isometry: in both cases one program copy simulates one call exactly, also on inputs entangled with other systems.

\subsection{Any full-rank prior}

Choose the computational basis as an eigenbasis of $\sigma$, let $\Delta$ be complete dephasing in this basis, and let
\begin{equation}
  \A_\theta=\mathrm{Ad}_{U_\theta}\circ\Delta .
\end{equation}
$\A_\theta$ is unital. Since $\sigma$ is diagonal, $\Delta(\sigma)=\sigma$ and $\tau=\A_\theta(\sigma)=U_\theta\sigma U_\theta^\dagger$ has full rank. With $\A_\theta^\dagger(Z)=\Delta(U_\theta^\dagger ZU_\theta)$ and $\Delta(DMD')=D\Delta(M)D'$ for diagonal $D,D'$,
\begin{equation}
  \Petz^{\sigma,\A_\theta}(Y)=\sigma^{1/2}\Delta\big(\sigma^{-1/2}U_\theta^\dagger YU_\theta\sigma^{-1/2}\big)\sigma^{1/2}=\Delta(U_\theta^\dagger YU_\theta)=\A_\theta^\dagger(Y).
\end{equation}
Hence $\Petz^{\sigma,\A_\theta}(\psi_\theta\psi_\theta^T)=\Delta(|0\rangle\langle0|)=|0\rangle\langle0|$ and $\Petz^{\sigma,\A_0}(|1\rangle\langle1|)=|1\rangle\langle1|$, which is Eq.~\eqref{eq:S-targets}. The channel
\begin{equation}
  G(X\otimes\rho)=\sum_{b=0,1}\langle b|X|b\rangle\,J^b\rho J^{b\dagger}+\sum_{k\ge2}\langle k|X|k\rangle\Tr(\rho)\,|k\rangle\langle k|
\end{equation}
measures the data in the computational basis, outputs the program rotated by $J^b$ on the outcomes $b=0,1$, and discards it otherwise. It is CPTP, and $G(\cdot\otimes\psi_\theta\psi_\theta^T)=\A_\theta$ because $U_\theta|b\rangle=J^b\psi_\theta$. Lemma~\ref{lem:program} gives Eq.~\eqref{eq:S-exact}. \qed

\section{A quantitative bound for indefinite causal order}\label{sec:ico}

Theorem~2 rules out exact implementation for physical supermaps. The following gives a quantitative lower bound that grows with the dimension.

\begin{proposition}\label{prop:icod}
Let $d\ge2$, $k=\lfloor d/2\rfloor$ and $0<\varepsilon<1/16$. Every physical $q$-slot supermap that implements the adjoint within $\varepsilon$ on all unital channels on $\mathbb C^d$ has $q\ge k/(32\,\varepsilon)$.
\end{proposition}

\begin{proof}
\emph{Family.} Let $d\ge3$; the case $d=2$ is treated at the end. Fix the plane $P=\mathrm{span}\{|0\rangle,|1\rangle\}$ and an orthonormal basis $u=\{u_0,u_1\}$ of $P$. Split the computational labels into disjoint groups $G_0,G_1$ of $k$ labels each, plus one further label $g$ if $d$ is odd. Put $p=1/k$, $\tau_\perp=(I-\Pi_P)/(d-2)$, and
\begin{equation}
  \rho_j=p\,|u_b\rangle\langle u_b|+(1-p)\,\tau_\perp\ \ (j\in G_b),\qquad\rho_g=\tau_\perp,\qquad\A_u(X)=\sum_j\langle j|X|j\rangle\,\rho_j .
\end{equation}
$\A_u$ measures and prepares, so it is CPTP, and it is unital: $\sum_j\rho_j=kp\,\Pi_P+(d-2)\tau_\perp=I$. Its adjoint is $\A_u^\dagger(Y)=\sum_j\Tr(\rho_jY)|j\rangle\langle j|$, so for $Y$ supported on $P$,
\begin{equation}
  \A_u^\dagger(Y)=\sum_{b=0,1}\langle u_b|Y|u_b\rangle\,\omega_b,\qquad\omega_b=\Pi_{G_b}/k ,
\end{equation}
a measurement in the basis $u$ with orthogonal outputs $\omega_0\perp\omega_1$.

\emph{Programs.} One call of $\A_u$ is simulated exactly by a fixed channel acting on the data and one copy of the program
\begin{equation}
  \pi_u=\sqrt{1-p}\,|0\rangle_C|\xi\rangle+\sqrt p\,|1\rangle_C|u_0\rangle|u_1\rangle ,
\end{equation}
where $\xi$ is a fixed state of two copies of $\mathbb C^d$. The channel measures the data in the computational basis, with outcome $j$, and $C$, with outcome $c$. If $j\in G_b$ and $c=1$ it outputs the register that holds $u_b$; if $c=0$ or $j=g$ it outputs $\tau_\perp$. It is a channel for every program state and outputs $\rho_j$ on the program $\pi_u$. As in Lemma~\ref{lem:program}, replacing every slot by this channel with its own program register turns the supermap into a CPTP map $\Lambda$ on $q$ programs and the data.

\emph{Two inputs.} Let $u'$ be the basis $u$ rotated by an angle $\theta\in[0,\pi/2]$ in $P$, and $x=\sin^2\theta$. Then $\langle\pi_u,\pi_{u'}\rangle=1-p+p\cos^2\theta=1-px$ and $|\langle u_0,u_1'\rangle|=\sin\theta$. For $q=0$, taking $\theta=\pi/2$ makes the input states identical while the ideal outputs $\omega_0,\omega_1$ are orthogonal, forcing $\varepsilon\ge1/2$. Thus $q\ge1$. The inputs $\Psi=|u_0\rangle\otimes\pi_u^{\otimes q}$ and $\Psi'=|u_1'\rangle\otimes\pi_{u'}^{\otimes q}$ have squared fidelity $F=x(1-px)^{2q}$, while their ideal outputs $\omega_0$ and $\omega_1$ are separated perfectly by the projector $\Pi_{G_0}$. Each actual output is within trace distance $\varepsilon$ of its ideal, so this test errs with average probability at most $\varepsilon$ on the pair. The Helstrom bound for the pure inputs, which applies to every test after the channel $\Lambda$, gives average error at least $(1-\sqrt{1-F})/2\ge F/4$. Hence $\varepsilon\ge F/4$.

Choose $x=\min\{1/2,\,k/(4q)\}$. Then $px\le1/(4q)$ and $(1-px)^{2q}\ge1/2$, so $\varepsilon\ge x/8$. If $x=1/2$ this says $\varepsilon\ge1/16$, which is excluded. So $x=k/(4q)$ and $q\ge k/(32\,\varepsilon)$.

For $d=2$ take $k=1$, $p=1$, $\A_u(X)=\sum_{b}\langle b|X|b\rangle|u_b\rangle\langle u_b|$, and let the channel output $I/2$ on $c=0$, a branch that the program never takes. The same computation applies.
\end{proof}

\section{Access to a reversible dilation}\label{sec:access}

Let $W$ be a unitary on $\mathbb C^d\otimes E$, $E=\mathbb C^{d_E}$, with $\A(X)=\Tr_EW(X\otimes|0\rangle\langle0|_E)W^\dagger$ unital. Then
\begin{equation}
  \A^\dagger(X)=(I\otimes\langle0|_E)\,W^\dagger(X\otimes I_E)\,W\,(I\otimes|0\rangle_E).
\end{equation}

\begin{proposition}\label{prop:oaa}
The adjoint of $\A$ can be implemented exactly and deterministically with $2k+1$ calls to $W$ and $W^\dagger$, where $k$ is the least nonnegative integer with $\sin^2(\pi/(4k+2))\le1/d_E$; in particular $2k+1=O(\sqrt{d_E})$. The protocol is the same for every dilation $W$ with the given ports.
\end{proposition}

\begin{proof}
For $d_E=1$ we have $k=0$ and one call to $W^\dagger$ suffices. Assume $d_E\ge2$. Let $F_e=(I\otimes\langle e|)W(I\otimes|0\rangle)$ be the Kraus operators defined by $W$, so that $\sum_eF_e^\dagger F_e=I$ and, by unitality, $\sum_eF_eF_e^\dagger=I$. Introduce a register $R=\mathbb C^{d_E}$ and a qubit $B$. Let $\mathcal U$ be the unitary on data, $E$, $R$ and $B$ that prepares $E,R$ in the normalized maximally entangled state $d_E^{-1/2}\sum_e|e\rangle_E|e\rangle_R$, applies $W^\dagger$ to the data and $E$, and rotates $B$ from $|0\rangle$ to $\cos\alpha|0\rangle+\sin\alpha|1\rangle$ with $\alpha\in[0,\pi/2]$. On inputs $|\phi\rangle$ with the ancillas in $|0\rangle$,
\begin{equation}
  (\langle0|_E\langle0|_B)\,\mathcal U|\phi,0\rangle=\frac{\cos\alpha}{\sqrt{d_E}}\sum_eF_e^\dagger|\phi\rangle\otimes|e\rangle_R=\frac{\cos\alpha}{\sqrt{d_E}}\,V|\phi\rangle ,
\end{equation}
where $V=\sum_eF_e^\dagger\otimes|e\rangle_R$ is an isometry because $V^\dagger V=\sum_eF_eF_e^\dagger=I$, and $\Tr_R(V\cdot V^\dagger)=\A^\dagger$.

The rest is exact oblivious amplitude amplification~\cite{BerryOAA}; we give the argument because the good branch is an isometry rather than a unitary. Let $\Pi_0$ project onto the inputs with all ancillas in $|0\rangle$, $\Pi_g=|0\rangle\langle0|_E\otimes|0\rangle\langle0|_B$ onto the good outputs, and let $\theta\in[0,\pi/2)$ satisfy $\sin\theta=\cos\alpha/\sqrt{d_E}$. The display says $\Pi_g\mathcal U\Pi_0=\sin\theta\,\mathcal V$ with $\mathcal V=|0\rangle_E|0\rangle_B\otimes V$ an isometry on the range of $\Pi_0$. For an orthonormal basis $\{\phi_i\}$ of that range put $g_i=\mathcal V\phi_i$ and $b_i=(I-\Pi_g)\mathcal U\phi_i/\cos\theta$. Both families are orthonormal, since $\langle\phi_i,\mathcal U^\dagger\Pi_g\mathcal U\phi_j\rangle=\sin^2\theta\,\delta_{ij}$, and $\mathcal U\phi_i=\sin\theta\,g_i+\cos\theta\,b_i$. Moreover $\mathcal U\Pi_0\mathcal U^\dagger g_i=\sin\theta\,\mathcal U\phi_i$ and $\mathcal U\Pi_0\mathcal U^\dagger b_i=\cos\theta\,\mathcal U\phi_i$, because $\langle\mathcal U\phi_j,g_i\rangle=\sin\theta\,\delta_{ij}$ and $\langle\mathcal U\phi_j,b_i\rangle=\cos\theta\,\delta_{ij}$. So on each plane $\mathrm{span}\{g_i,b_i\}$ the operators $\mathcal U\Pi_0\mathcal U^\dagger$ and $\Pi_g$ act as the projectors onto $\mathcal U\phi_i$ and $g_i$, and
\begin{equation}
  Q=-\mathcal U(2\Pi_0-I)\mathcal U^\dagger(2\Pi_g-I)
\end{equation}
acts as the rotation by $2\theta$ from $b_i$ towards $g_i$. Hence $Q^k\mathcal U\phi_i=\sin((2k+1)\theta)\,g_i+\cos((2k+1)\theta)\,b_i$, and by linearity $Q^k\mathcal U\phi=\mathcal V\phi$ for every $\phi$ in the range of $\Pi_0$ if $(2k+1)\theta=\pi/2$. This holds equally on inputs entangled with a reference, which is a spectator.
Choose $k$ as in the statement and $\cos^2\alpha=d_E\sin^2(\pi/(4k+2))\le1$, so that $\theta=\pi/(4k+2)$. The circuit $Q^k\mathcal U$, followed by tracing out $R$ and discarding the reset registers $E$ and $B$, implements $\A^\dagger$ exactly. It uses $W^\dagger$ once in $\mathcal U$ and $W$ and $W^\dagger$ once each in every factor $Q$. Since $\sin x\le x$, every $k\ge(\pi\sqrt{d_E}-2)/4$ is admissible, so the least admissible $k$ satisfies $2k+1\le\pi\sqrt{d_E}/2+2$.
\end{proof}

\begin{proposition}\label{prop:search}
Let $3\le r\le d$. Any ordinary query circuit that implements the adjoint within $\varepsilon\le1/4$ on all unital channels on $\mathbb C^d$ of Kraus rank $r$, using calls to a unitary dilation $W$ and its inverse $W^\dagger$ and required to succeed for every compatible $W$ with environment dimension $d_E=r$, makes $\Omega(\sqrt r)$ calls in the worst case.
\end{proposition}

\begin{proof}
We embed unstructured search over $r$ items. Use the system labels $0,\dots,d-1$ and environment labels modulo $r$. For $k=0,\dots,r-1$ put
\begin{equation}
  v_k=(r-1)^{-1/2}\sum_{s=1}^{r-1}|s\rangle|s+k\rangle_E,\qquad w_k=|0\rangle|k\rangle_E .
\end{equation}
These $2r$ vectors are orthonormal: the $v_k$ have disjoint supports, and the $w_k$ have system label $0$, which no $v_k$ contains. Let $W_{\mathrm{base}}$ be a fixed unitary with $W_{\mathrm{base}}|k,0\rangle=v_k$ for $k<r$ and $W_{\mathrm{base}}|j,0\rangle=|j,0\rangle$ for $r\le j<d$. For an unknown marked item $x\in\{0,\dots,r-1\}$, let $S_x=I-2|a_x\rangle\langle a_x|$ with $a_k=(v_k-w_k)/\sqrt2$ for $0\le k<r$; it exchanges $v_x$ and $w_x$ and acts as the identity on their orthogonal complement. Put $W_x=S_xW_{\mathrm{base}}$. The vectors $a_k$ are orthonormal, so a fixed unitary $B$ maps $a_k$ to $|k\rangle|0\rangle_E$ for every $k<r$, and $S_x=B^\dagger(I-2|x\rangle\langle x|\otimes|0\rangle\langle0|_E)B$. The middle factor is one call of the search oracle $|k\rangle|c\rangle\mapsto|k\rangle|c\oplus[k=x]\rangle$ on an auxiliary qubit $c$ prepared in $|-\rangle$ when $E$ is in $|0\rangle$ and the system label is below $r$, and in $|+\rangle$ otherwise. For system labels outside the search domain use a fixed valid address. Uncompute the address and qubit preparation after the call. Since $S_x^2=I$, each call to $W_x$ or $W_x^\dagger=W_{\mathrm{base}}^\dagger S_x$ costs one oracle call.

For the channel $\A_x$ induced by $W_x$, the Kraus operators $F_e=(I\otimes\langle e|)W_x(I\otimes|0\rangle)$ act as follows, with $e-k$ taken modulo $r$. We have $F_e|k\rangle=(r-1)^{-1/2}|e-k\rangle$ for $k<r$, $k\ne x$, $e\ne k$; $F_e|k\rangle=0$ for $e=k\ne x$; $F_e|x\rangle=\delta_{ex}|0\rangle$; and $F_e|j\rangle=\delta_{e0}|j\rangle$ for $j\ge r$. Hence $\sum_eF_eF_e^\dagger=\sum_{0\le k<r,\,k\ne x}\frac1{r-1}\sum_{s=1}^{r-1}|s\rangle\langle s|+|0\rangle\langle0|+\sum_{j\ge r}|j\rangle\langle j|=I$, so $\A_x$ is unital. On the columns $k<r$, $k\ne x$, the nonzero entries of $F_e$ sit at the positions $(e-k,k)$ with $e-k\ne0$, which are disjoint for different $e$; since $r\ge3$, every $F_e$ has such an entry, so the $F_e$ are linearly independent and the Kraus rank is $r$. Finally $F_e^\dagger|0\rangle=\delta_{ex}|x\rangle$, so $\A_x^\dagger(|0\rangle\langle0|)=|x\rangle\langle x|$.
A protocol with error $\varepsilon\le1/4$, run on the input $|0\rangle\langle0|$ and followed by a measurement in the computational basis, therefore outputs $x$ with probability at least $3/4$. Every algorithm that finds a marked item among $r$ with probability $3/4$ makes $\Omega(\sqrt r)$ oracle calls~\cite{BBBV1997}.
\end{proof}

Propositions~\ref{prop:oaa} and~\ref{prop:search} give $\Theta(\sqrt r)$ calls for ordinary circuits with access to both directions of minimal dilations with $3\le r\le d$. With $W$ alone, each call to $W^\dagger$ can be replaced by an exact implementation of the inverse of the unitary $W$ from finitely many calls to $W$~\cite{ChenMo2024}, so the adjoint is again implemented exactly.

\section{No finite budget without the unital assumption}\label{sec:petz}

\begin{proposition}\label{prop:nobudget}
Let $d\ge2$ and consider Petz recovery at the uniform prior over all channels on $\mathbb C^d$ whose posterior $\tau=\A(I/d)$ has full rank. For every $q$, every physical $q$-slot supermap, in particular every $q$-call comb, has error at least $1-1/[d(d-1)]$ in the supremum over these channels.
\end{proposition}

\begin{proof}
Write $\mathbb C^d=\mathbb C^m\oplus\mathbb C|f\rangle$ with $m=d-1$ and a flag vector $f$. For $0<p<1$ and an isometry $V:\mathbb C^m\to\mathbb C^d$ let
\begin{equation}
  \A_V(X)=p\,V^\dagger XV\ \oplus\ \Tr\big[(I-pVV^\dagger)X\big]\,|f\rangle\langle f| .
\end{equation}
It is CPTP, with Kraus operators $\sqrt p\,V^\dagger$ embedded in the first output block and $|f\rangle\langle j|\,(I-pVV^\dagger)^{1/2}$ for $j=0,\ldots,d-1$. Its posterior is $\tau=\frac pdI_m\oplus\frac{d-pm}{d}|f\rangle\langle f|$, of full rank. Since $\A_V^\dagger(Z)=p\,VZ_mV^\dagger+\langle f|Z|f\rangle(I-pVV^\dagger)$, with $Z_m$ the block of $Z$ on $\mathbb C^m$, for $Y$ supported on $\mathbb C^m$
\begin{equation}
  \Petz^{I/d,\A_V}(Y)=\tfrac1d\A_V^\dagger\big(\tfrac dpY\big)=VYV^\dagger .
\end{equation}
Moreover $\A_V=p\,\B_V+(1-p)\,\mathcal F$, where $\mathcal F(X)=\Tr(X)|f\rangle\langle f|$ does not depend on $V$ and $\B_V(X)=V^\dagger XV\oplus\Tr[(I-VV^\dagger)X]|f\rangle\langle f|$ is a channel. By multilinearity the output channel of a $q$-slot supermap $\mathfrak S$ is
\begin{equation}
  \mathfrak S(\A_V,\dots,\A_V)=(1-p)^q\,\mathfrak S(\mathcal F,\dots,\mathcal F)+\big(1-(1-p)^q\big)\,\mathcal C_V ,
\end{equation}
where for $q\ge1$, $\mathcal C_V$ is a convex combination of the channels obtained by filling at least one slot with $\B_V$, hence a channel. For $q=0$ the second term is omitted. Feed the data and a reference $\mathbb C^m$ in the maximally entangled state $\Phi_m$ on $\mathbb C^m\otimes\mathbb C^m$. The ideal output is the pure state $\Omega_V=(V\otimes I)\Phi_m(V\otimes I)^\dagger$, and the actual output $\rho_V$ satisfies $\tfrac12\|\rho_V-\Omega_V\|_1\ge1-\Tr(\Omega_V\rho_V)$. For a Haar-random isometry $V$, $\mathbb E\,VXV^\dagger=\Tr(X)\,I_d/d$, so $\mathbb E\,\Omega_V=I_d/d\otimes I_m/m$, whose largest eigenvalue is $1/(dm)$. Hence
\begin{equation}
  \mathbb E_V\Tr(\Omega_V\rho_V)\le(1-p)^q\,\frac1{dm}+1-(1-p)^q ,
\end{equation}
and some $V$ has error at least $(1-p)^q\big(1-1/[d(d-1)]\big)$. Letting $p\to0$ proves the claim.
\end{proof}

The obstruction is that a posterior close to singular makes some outputs rare, and rare outputs take many calls to observe. Classical Bayesian inversion has the same obstruction (Proposition~\ref{prop:classicalnobudget}).

\section{Classical Bayesian inversion}\label{sec:classical}

This section supports the classical comparison in the main text. A classical channel is a stochastic matrix $A(y|x)$ on $d$ symbols; a query inputs a symbol $x$ and returns a sample $y'\sim A(\cdot|x)$. For a known prior $\sigma$ with posterior $\tau(y)=\sum_xA(y|x)\sigma(x)$, the Bayesian inverse is $P(x|y)=\sigma(x)A(y|x)/\tau(y)$ for $\tau(y)>0$. For classical channels the half-diamond distance equals the largest total-variation distance over input symbols: if $\Phi-\Psi=(\Phi-\Psi)\circ\Delta$ with $\Delta$ the dephasing, then $[(\Phi-\Psi)\otimes\mathrm{id}](\rho)=\sum_x(\Phi-\Psi)(|x\rangle\langle x|)\otimes\rho_x$ with $\rho_x\succeq0$ and $\sum_x\Tr\rho_x=1$. All statements below are therefore in total variation.

\begin{proposition}[Posterior with a floor]\label{prop:classicalflat}
Let $0<\alpha\le1$ and $0<\varepsilon<1$. If $\tau(y)\ge\alpha/d$ for all $y$, then $q=\lceil(d/\alpha)\ln(1/\varepsilon)\rceil$ queries implement the Bayesian inverse within $\varepsilon$, for every known prior. At a flat posterior ($\alpha=1$), for instance a doubly stochastic $A$ at the uniform prior, this is $O(d\log(1/\varepsilon))$ as $\varepsilon\to0$.
\end{proposition}
\begin{proof}
Rejection sampling. Keep a copy of the data $y$. Repeat up to $q$ times: draw $x\sim\sigma$, query $A$ on $x$, and accept if the output equals $y$, outputting $x$. If no trial is accepted, output a fixed symbol $x_0$. A trial is accepted with probability $\sum_x\sigma(x)A(y|x)=\tau(y)\ge\alpha/d$, and an accepted $x$ is distributed as $\sigma(x)A(y|x)/\tau(y)=P(x|y)$, exactly. The output distribution is therefore $[1-(1-\tau(y))^q]\,P(\cdot|y)+(1-\tau(y))^q\delta_{x_0}$, whose total-variation distance from $P(\cdot|y)$ is at most $(1-\alpha/d)^q\le\mathrm e^{-q\alpha/d}\le\varepsilon$.
\end{proof}

The protocol uses only the rate at which the data symbol occurs among query outputs. It compares the data with the outputs, which is possible because classical data can be copied, and it never needs an amplitude. At a flat posterior the cost grows at most logarithmically in $1/\varepsilon$.

\begin{proposition}[No uniform budget without a floor]\label{prop:classicalnobudget}
At the uniform prior on two symbols, every protocol with $q$ queries has error at least $1/2$ in the supremum over channels with full-support posteriors.
\end{proposition}
\begin{proof}
For $0<p<1$ let instance $a$ have $A_a(1|0)=p$, $A_a(1|1)=0$, and instance $b$ have $A_b(1|0)=0$, $A_b(1|1)=p$. Both posteriors are $(1-p/2,\,p/2)$, with full support, and the Bayesian inverses on $y=1$ are $\delta_0$ and $\delta_1$. Fix the protocol's internal randomness $\omega$. Along the transcript in which every query returns $0$, the query inputs are the same in both instances, and in each instance this transcript has probability at least $(1-p)^q$. Averaging over $\omega$, both output distributions on $y=1$ therefore dominate $(1-p)^qO_0$, where $O_0$ is the output distribution obtained by always returning $0$ to the protocol, and their total-variation distance is at most $1-(1-p)^q$. By the triangle inequality one of the two errors is at least $(1-p)^q/2$, which tends to $1/2$ as $p\to0$.
\end{proof}

Proposition~\ref{prop:nobudget} is the quantum counterpart: a posterior close to singular means that some outputs are rare, and rare outputs take many queries to observe. For unital channels of Kraus rank at most $r$ at the uniform prior, the ordinary quantum query cost $\Theta(d^2r/\varepsilon)$ for $2\le r\le d^2$ and $0<\varepsilon\le1/4$ (Theorem~1) has no classical counterpart.

\section{Proof of Corollary 3}\label{sec:qec}

For $k\ge1$, let $E:\mathbb C^{2^k}\to(\mathbb C^2)^{\otimes n}$ be the encoding isometry, $\Pi=EE^\dagger$, and consider the noise
\begin{equation}
  \N(X)=E\,\A(E^\dagger XE)\,E^\dagger+(I-\Pi)X(I-\Pi)
  \label{eq:S-logicalnoise}
\end{equation}
with $\A$ a unital channel on $k$ qubits. $\N$ is CPTP and unital, $\N(I)=E\A(I)E^\dagger+I-\Pi=I$, and its Kraus rank is that of $\A$ plus one when $\Pi\ne I$.

\emph{The decoder.} The transpose channel~\cite{BarnumKnill2002,NgMandayam2010} is the Petz recovery of the encoded noise $\N_E=\N(E\,\cdot\,E^\dagger)$ at the uniform logical prior $\sigma=I/2^k$. The posterior is $\tau=\N(\Pi)/2^k=\Pi/2^k$, so on its support
\begin{equation}
  \R(Y)=\sigma^{1/2}\N_E^\dagger(\tau^{-1/2}Y\tau^{-1/2})\sigma^{1/2}=\N_E^\dagger(\Pi Y\Pi)=\A^\dagger(E^\dagger YE),
  \label{eq:S-decoder}
\end{equation}
using $\N^\dagger(Z)=E\A^\dagger(E^\dagger ZE)E^\dagger+(I-\Pi)Z(I-\Pi)$. Its inputs are states supported on the code space, the support of $\tau$ (Sec.~\ref{sec:setting}). On encoded inputs, $\R(EXE^\dagger)=\A^\dagger(X)$.

\emph{Simulating a query.} One query to $\N$ is simulated exactly by one query to $\A$ between two fixed channels. $D_1$ measures $\{\Pi,I-\Pi\}$ and records the outcome in a flag. On $\Pi$ it applies $E^\dagger$ and sends the result to the slot; on $I-\Pi$ it keeps the data in a memory register and sends a fixed state to the slot. $D_2$ reads the flag: on $\Pi$ it applies $E$ to the slot output; on $I-\Pi$ it discards the slot output and returns the stored data. Then $D_2\circ(\Lambda\otimes\mathrm{id})\circ D_1$ equals $\N$ when $\Lambda=\A$, and is CPTP for every CPTP $\Lambda$. Since $\N$ dephases the code space against its complement, nothing is lost by the measurement.

\begin{proof}[Proof of Corollary 3]
Let $\mathfrak S$ be a $q$-query protocol (a comb, or a physical supermap) that implements $\R$ within $\varepsilon$ for all noise of the form~\eqref{eq:S-logicalnoise}. Insert $D_1,D_2$ around each slot and precompose with $E$. The result is a $q$-query protocol of the same kind for $\A$: inserting fixed channels keeps a comb a comb, and keeps the process matrix of a supermap positive and normalized, because a CPTP filling $\Lambda$ of the new slot gives the CPTP filling $D_2\circ(\Lambda\otimes\mathrm{id})\circ D_1$ of the old one. By Eq.~\eqref{eq:S-decoder} it implements $\A^\dagger$ within $\varepsilon$ on all unital $\A$ on $\mathbb C^{2^k}$. Theorem~2 with $d=2^k$ rules out $\varepsilon=0$ in both models. For ordinary combs and $0<\varepsilon\le1/4$, Theorem~1 gives $q\ge4^k/(576\,\varepsilon)$. Under the same conditions, if the logical noise is restricted to Kraus rank at most $r$, with $2\le r\le4^k$, the same reduction and Theorem~1 give $q=\Omega(4^kr/\varepsilon)$.
\end{proof}

\begin{remark}
For the noise in Eq.~\eqref{eq:S-logicalnoise}, the posterior is flat on the code space, and the hardness comes only from the unknown logical channel. Noise that leaves the code space can introduce the posterior obstructions of Sec.~\ref{sec:petz}.
\end{remark}

\ifdefined\IncludeSupplement\else
\bibliography{Refs}

@article{Petz1986,
  author  = {D. Petz},
  title   = {Sufficient subalgebras and the relative entropy of states of a von {N}eumann algebra},
  journal = {Commun. Math. Phys.},
  volume  = {105},
  pages   = {123},
  year    = {1986},
  doi     = {10.1007/BF01212345}
}

@article{LeiferSpekkens2013,
  author  = {M. S. Leifer and R. W. Spekkens},
  title   = {Towards a formulation of quantum theory as a causally neutral theory of {B}ayesian inference},
  journal = {Phys. Rev. A},
  volume  = {88},
  pages   = {052130},
  year    = {2013},
  doi     = {10.1103/PhysRevA.88.052130}
}

@article{BuscemiScarani2021,
  author  = {F. Buscemi and V. Scarani},
  title   = {Fluctuation theorems from {B}ayesian retrodiction},
  journal = {Phys. Rev. E},
  volume  = {103},
  pages   = {052111},
  year    = {2021},
  doi     = {10.1103/PhysRevE.103.052111}
}

@article{BarnumKnill2002,
  author  = {H. Barnum and E. Knill},
  title   = {Reversing quantum dynamics with near-optimal quantum and classical fidelity},
  journal = {J. Math. Phys.},
  volume  = {43},
  pages   = {2097},
  year    = {2002},
  doi     = {10.1063/1.1459754}
}

@article{BarnumKnill2002Erratum,
  author  = {H. Barnum and E. Knill},
  title   = {Erratum: ``{R}eversing quantum dynamics with near-optimal quantum and classical fidelity''},
  journal = {J. Math. Phys.},
  volume  = {67},
  pages   = {059901},
  year    = {2026},
  doi     = {10.1063/5.0325563}
}

@article{CDP2009,
  author  = {G. Chiribella and G. M. D'Ariano and P. Perinotti},
  title   = {Theoretical framework for quantum networks},
  journal = {Phys. Rev. A},
  volume  = {80},
  pages   = {022339},
  year    = {2009},
  doi     = {10.1103/PhysRevA.80.022339}
}

@article{Gilyen2022,
  author  = {A. Gily{\'e}n and S. Lloyd and I. Marvian and Y. Quek and M. M. Wilde},
  title   = {Quantum algorithm for {P}etz recovery channels and pretty good measurements},
  journal = {Phys. Rev. Lett.},
  volume  = {128},
  pages   = {220502},
  year    = {2022},
  doi     = {10.1103/PhysRevLett.128.220502}
}

@misc{ChenMo2024,
  author        = {Y.-A. Chen and Y. Mo and Y. Liu and L. Zhang and X. Wang},
  title         = {Quantum algorithm for reversing unknown unitary evolutions},
  year          = {2024},
  eprint        = {2403.04704},
  archivePrefix = {arXiv},
  primaryClass  = {quant-ph},
  note          = {v3}
}

@article{OdakeYoshidaMurao2025,
  author  = {T. Odake and S. Yoshida and M. Murao},
  title   = {Analytical lower bound on query complexity for transformations of unknown unitary operations},
  journal = {Phys. Rev. Lett.},
  volume  = {135},
  pages   = {230603},
  year    = {2025},
  doi     = {10.1103/drp2-rzzw}
}

@inproceedings{ChenYuZhang2025,
  author        = {K. Chen and N. Yu and Z. Zhang},
  title         = {Approximation does not help in quantum unitary time-reversal},
  booktitle     = {Proceedings of the 58th Annual ACM Symposium on Theory of Computing (STOC '26)},
  pages         = {1376--1387},
  year          = {2026},
  doi           = {10.1145/3798129.3800847},
  eprint        = {2507.05736},
  archivePrefix = {arXiv},
  note          = {Theorem numbers refer to arXiv:2507.05736v4}
}

@misc{Zhu2026,
  author        = {C. Zhu and Z. Tang and G. Zhen and Y. Li and G. Bai and X. Wang},
  title         = {Simulation of adjoints and {P}etz recovery maps for unknown quantum channels},
  year          = {2026},
  eprint        = {2602.05828},
  archivePrefix = {arXiv},
  primaryClass  = {quant-ph}
}

@misc{Cheng2026,
  author        = {C. Cheng},
  title         = {Simulating the quantum switch and {S}tinespring dilation with quantum circuits is too inefficient to be possible},
  year          = {2026},
  eprint        = {2611.10615},
  archivePrefix = {arXiv},
  primaryClass  = {quant-ph}
}

@article{NgMandayam2010,
  author  = {H. K. Ng and P. Mandayam},
  title   = {Simple approach to approximate quantum error correction based on the transpose channel},
  journal = {Phys. Rev. A},
  volume  = {81},
  pages   = {062342},
  year    = {2010},
  doi     = {10.1103/PhysRevA.81.062342}
}

@article{Biswas2024,
  author  = {D. Biswas and G. M. Vaidya and P. Mandayam},
  title   = {Noise-adapted recovery circuits for quantum error correction},
  journal = {Phys. Rev. Research},
  volume  = {6},
  pages   = {043034},
  year    = {2024},
  doi     = {10.1103/PhysRevResearch.6.043034}
}

@misc{Agrawal2026,
  author        = {G. Agrawal and P. Halder and A. {Sen(De)}},
  title         = {Activation of {H}eisenberg scaling in noisy metrology precludes finite-query simulation of the quantum time-flip},
  year          = {2026},
  eprint        = {2609.01175},
  archivePrefix = {arXiv},
  primaryClass  = {quant-ph}
}

@misc{YoshidaMurao2026,
  author        = {S. Yoshida and M. Murao},
  title         = {Optimal complex conjugation of unknown isometry channels},
  year          = {2026},
  eprint        = {2607.29054},
  archivePrefix = {arXiv},
  primaryClass  = {quant-ph}
}

@misc{Utsumi2025,
  author        = {T. Utsumi and Y. Nakata and Q. Wang and R. Takagi},
  title         = {Quantum algorithms for {U}hlmann transformation},
  year          = {2025},
  eprint        = {2509.03619},
  archivePrefix = {arXiv},
  primaryClass  = {quant-ph},
  note          = {v4, Theorem 42}
}

@misc{SuraceLiBuscemi2026,
  author        = {J. Surace and C. Li and F. Buscemi},
  title         = {Inevitability of the {P}etz transpose map},
  year          = {2026},
  eprint        = {2610.40158},
  archivePrefix = {arXiv},
  primaryClass  = {quant-ph}
}

@article{ChiribellaLiu,
  author  = {G. Chiribella and Z. Liu},
  title   = {Quantum operations with indefinite time direction},
  journal = {Commun. Phys.},
  volume  = {5},
  pages   = {190},
  year    = {2022},
  doi     = {10.1038/s42005-022-00967-3}
}

@misc{TangWrightZhandry,
  author        = {E. Tang and J. Wright and M. Zhandry},
  title         = {Conjugate queries can help},
  year          = {2025},
  eprint        = {2510.07622},
  archivePrefix = {arXiv},
  primaryClass  = {quant-ph}
}

@misc{ZhaoXu,
  author        = {H. Zhao and S. Xu},
  title         = {Petz recovery through a single polar transformation for approximate quantum error correction},
  year          = {2026},
  eprint        = {2610.20515},
  archivePrefix = {arXiv},
  primaryClass  = {quant-ph}
}

@inproceedings{BerryOAA,
  author    = {D. W. Berry and A. M. Childs and R. Cleve and R. Kothari and R. D. Somma},
  title     = {Exponential improvement in precision for simulating sparse {H}amiltonians},
  booktitle = {Proceedings of the 46th Annual ACM Symposium on Theory of Computing (STOC '14)},
  pages     = {283--292},
  year      = {2014},
  doi       = {10.1145/2591796.2591854}
}

@misc{SM,
  note = {See Supplemental Material at [URL will be inserted by publisher] for full proofs, the conversion of constants, and further results, which includes Refs.~\cite{ChiribellaLiu,TangWrightZhandry,ZhaoXu,BerryOAA,BBBV1997,OkounkovVershik1996}.}
}

@article{BBBV1997,
  author  = {C. H. Bennett and E. Bernstein and G. Brassard and U. Vazirani},
  title   = {Strengths and weaknesses of quantum computing},
  journal = {SIAM J. Comput.},
  volume  = {26},
  pages   = {1510--1523},
  year    = {1997},
  doi     = {10.1137/S0097539796300933}
}

@article{OkounkovVershik1996,
  author  = {A. Okounkov and A. Vershik},
  title   = {A new approach to representation theory of symmetric groups},
  journal = {Selecta Math. (N.S.)},
  volume  = {2},
  pages   = {581--605},
  year    = {1996},
  doi     = {10.1007/BF02433451}
}
\def\FinishStandaloneSM{\end{document}}
\fi
\ifdefined\FinishStandaloneSM\expandafter\FinishStandaloneSM\fi

\par
\endgroup

\end{document}